\documentclass[a4paper,11pt]{article}
\usepackage{jheppub} % for details on the use of the package, please see the JINST-author-manual
\usepackage{lineno}
\usepackage{braket}
\usepackage{hyperref}
\usepackage{nicematrix}

\usepackage[normalem]{ulem}
\usepackage{tikz}
\usepackage{cancel}
\usetikzlibrary{decorations.pathmorphing}
\tikzset{snake it/.style={decorate, decoration=snake}}
\usetikzlibrary{arrows.meta}
\graphicspath{{figure/}}
\makeatletter
\newlength\lrvec@height
\newlength\lrvec@width
\newif\iflrvec@same@height
\def\lrvec{\@ifstar\slrvec@\lrvec@}
\newcommand{\slrvec@}[2][.4ex]{
  \lrvec@same@heighttrue
  \mathpalette\lrvec@@{{#1}{#2}}
}
\newcommand{\lrvec@}[2][.4ex]{
  \lrvec@same@heightfalse
  \mathpalette\lrvec@@{{#1}{#2}}
}
\newcommand{\overtilde}[1]{\mkern 7.5mu\widetilde{\mkern-7.5mu#1\mkern-1.5mu}\mkern 1.5mu}
\newcommand{\mc}[1]{\mathcal{#1}}
\def\lrvec@@#1#2{\lrvec@@@#1#2}
\def\lrvec@@@#1#2#3{%
  \iflrvec@same@height
    \settoheight{\lrvec@height}{$\m@th#1 \mathbf{T}#3$}
  \else
    \settoheight{\lrvec@height}{$\m@th#1#3$}
  \fi
  \settowidth{\lrvec@width}{$\m@th#1#3$}
  \kern.08em
  \raisebox{#2}{\raisebox{\lrvec@height}{\rlap{%
    \kern-.05em
    \begin{tikzpicture}[<-> /.tip={To[width=.4em, length=.2em]}]
      \draw [<->] (-.05em,0)--(\lrvec@width+.05em,0);
    \end{tikzpicture}%
  }}}%
  #3
  \kern.08em
}
\makeatother

\newcommand{\overbar}[1]{\mkern 3.5mu\overline{\mkern-3.5mu#1\mkern-1.5mu}\mkern 1.5mu}
\newcommand{\overbarUp}[1]{\mkern 1.5mu\overline{\mkern-1.5mu#1\mkern-2mu}\mkern 2mu}

\newcommand{\Lb}[1]{\ensuremath{\overbar{\CL}_{#1}}}
\newcommand{\Pb}{\ensuremath{\overbar{P}}}

\newcommand{\Qb}{\overbar{Q}}
\usepackage{simpler-wick}
\usepackage{enumitem}

\definecolor{teal}{rgb}{0.0, 0.5, 0.5}

\definecolor{fuschia}{rgb}{1.0, 0.0, 1.0}
\newcommand{\SU}{\mathrm{SU}}

\definecolor{prple}{rgb}{0.40, 0.2, 0.8}

\usepackage{tikz}
\usetikzlibrary{matrix}
\usepackage{color}
\usepackage{graphicx}
\usepackage{xcolor}
\usepackage{tikz}
\usetikzlibrary{shapes.misc, positioning,decorations.pathreplacing,angles,quotes}
\usetikzlibrary{decorations.pathmorphing}
 \definecolor{themecolor}{RGB}{0, 64, 168}
\definecolor{myRed}{RGB}{150,22,22}
\definecolor{myRedL}{RGB}{255,239,237}
\definecolor{myGrayL}{RGB}{220,220,220}
\definecolor{blul}{RGB}{51, 153,255}
\definecolor{greenl}{RGB}{76,153,0}
\usepackage{float}

\newcommand{\zb}{\bar{z}}
\newcommand{\CD}{\mathcal{D}}

\newcommand{\CH}{\mathcal{H}}

\newcommand{\CJ}{\mathcal{J}}
\newcommand{\CK}{\mathcal{K}}
\newcommand{\CL}{\mathcal{L}}
\newcommand{\CM}{\mathcal{M}}
\newcommand{\CN}{\mathcal{N}}
\newcommand{\CO}{\mathcal{O}}

\newcommand{\CP}{\mathcal{P}}
\newcommand{\CQ}{\mathcal{Q}}

\newcommand{\CS}{\mathcal{S}}
\newcommand{\CT}{\mathcal{T}}

\usepackage{titlesec}
\usepackage{mleftright}

\def\vecsign{\mathchar"017E}
\def\dvecsign{\smash{\stackon[-1.95pt]{\vecsign}{\rotatebox{180}{$\vecsign$}}}}
\def\dvec#1{\def\useanchorwidth{T}\stackon[-4.2pt]{#1}{\,\dvecsign}}
\usepackage{stackengine}
\stackMath

\NewDocumentCommand\eqn{mo}{%
  \IfNoValueTF{#2}
     {\[ #1 \]}
     {\begin{equation}\label{#2} #1 \end{equation} \expandafter\newcommand\csname #2\endcsname{\eqref{#2}\xspace}\ignorespaces}
}
\NewDocumentCommand\eqna{mo}{%
  \IfNoValueTF{#2}
    {\begin{align*} #1 \end{align*}}
    {\begin{equation}\label{#2}\begin{aligned} #1 \end{aligned}\end{equation} \expandafter\def\csname #2\endcsname{\eqref{#2}\xspace}\ignorespaces}
}

\NewDocumentCommand\twoseqn{momoo}{%
    \IfNoValueTF{#5}
       {\begin{subequations}\begin{align} #1\label{#2} \\ #3 \label{#4}  \end{align}\end{subequations} \expandafter\def\csname #2\endcsname{\eqref{#2}\xspace}\ignorespaces \expandafter\def\csname #4\endcsname{\eqref{#4}\xspace}\ignorespaces}
       {\begin{subequations}\label{#5}\begin{align} #1\label{#2} \\ #3 \label{#4}  \end{align}\end{subequations} \expandafter\def\csname #5\endcsname{\eqref{#5}\xspace}\ignorespaces \expandafter\def\csname #2\endcsname{\eqref{#2}\xspace}\ignorespaces \expandafter\def\csname #4\endcsname{\eqref{#4}\xspace}\ignorespaces}
}
\NewDocumentCommand\threeseqn{momomoo}{%
   \IfNoValueTF{#7}
     {\begin{subequations}\begin{align} #1\label{#2} \\ #3 \label{#4} \\ #5 \label{#6} \end{align}\end{subequations} \expandafter\def\csname #2\endcsname{\eqref{#2}\xspace}\ignorespaces \expandafter\def\csname #4\endcsname{\eqref{#4}\xspace}\ignorespaces \expandafter\def\csname #6\endcsname{\eqref{#6}\xspace}\ignorespaces}
     {\begin{subequations}\label{#7}\begin{align} #1\label{#2} \\ #3 \label{#4} \\ #5 \label{#6} \end{align}\end{subequations} \expandafter\def\csname #7\endcsname{\eqref{#7}\xspace}\ignorespaces \expandafter\def\csname #2\endcsname{\eqref{#2}\xspace}\ignorespaces \expandafter\def\csname #4\endcsname{\eqref{#4}\xspace}\ignorespaces \expandafter\def\csname #6\endcsname{\eqref{#6}\xspace}\ignorespaces}
}
\NewDocumentCommand\fourseqn{momomomoo}{%
   \IfNoValueTF{#9}
     {\begin{subequations}\begin{align} #1\label{#2} \\ #3 \label{#4} \\ #5 \label{#6} \\ #7\label{#8} \end{align}\end{subequations} \expandafter\def\csname #2\endcsname{\eqref{#2}\xspace}\ignorespaces \expandafter\def\csname #4\endcsname{\eqref{#4}\xspace}\ignorespaces \expandafter\def\csname #6\endcsname{\eqref{#6}\xspace}\ignorespaces \expandafter\def\csname #8\endcsname{\eqref{#8}\xspace}\ignorespaces}
     {\begin{subequations}\label{#9}\begin{align} #1\label{#2} \\ #3 \label{#4} \\ #5 \label{#6} \\ #7\label{#8} \end{align}\end{subequations} \expandafter\def\csname #9\endcsname{\eqref{#9}\xspace}\ignorespaces \expandafter\def\csname #2\endcsname{\eqref{#2}\xspace}\ignorespaces \expandafter\def\csname #4\endcsname{\eqref{#4}\xspace}\ignorespaces \expandafter\def\csname #6\endcsname{\eqref{#6}\xspace}\ignorespaces \expandafter\def\csname #8\endcsname{\eqref{#8}\xspace}\ignorespaces}
}
\newcommand{\lsp}{\hspace{1pt}}

\newcommand{\lnsp}{\hspace{-0.8pt}}
\newcommand{\numberthis}{\addtocounter{equation}{1}\tag{\theequation}}
\NewDocumentCommand\eqnal{mo}{%
  \IfNoValueTF{#2}
    {\begin{align*} #1 \end{align*}}
    {\begin{align*}\label{#2} #1 \numberthis\end{align*} \expandafter\def\csname #2\endcsname{\eqref{#2}\xspace}\ignorespaces}
}

\newcommand{\MLs}[4]{\CM^{\CL}_{#1}\big|_{[#2,#3,#4]}}

\allowdisplaybreaks

\title{\boldmath How to Succeed at Multi-Trace Anomalous Dimensions Without Really Trying}

\author[a,b]{Giulia Fardelli,}
\author[a]{A. Liam Fitzpatrick,}
\author[a]{Wei Li,}
\author[c]{Anna Mei,}
\author[a]{Anastasiia Novikova}
\affiliation[a]{Department of Physics, Boston University, Boston, MA 02215, USA}
\affiliation[b]{Fields and Strings Laboratory, Institute of Physics, École Polytechnique Fédéral de Lausanne
(EPFL), Route de la Sorge, CH-1015 Lausanne, Switzerland}
\affiliation[c]{Jefferson Physical Laboratory, Harvard University, Cambridge, MA 02138 USA}

\emailAdd{giulia.fardelli@epfl.ch,\{fitzpatr,weili17,anasta\}@bu.edu, amei@g.harvard.edu}

\abstract{ 
We develop an AdS Hamiltonian approach to  study energies of multi-particle states in $\CN=4$ Super Yang-Mills at large $N$ and strong coupling.  We construct a many-body 
AdS Effective Hamiltonian for the Lagrangian operators that reproduces the known unmixed anomalous dimensions for double-trace operators at order $1/N^2$ and predicts those for triple-trace operators at both leading and subleading twist, highlighting several interesting features of this spectrum. Moreover, we show that the hidden $10d$ symmetry observed in the double-trace spectrum does not extend to the higher-trace sectors we consider.
 }

\begin{document}
\maketitle
\flushbottom

\section{Introduction and General Overview} \label{section:overview}
Understanding a conformal field theory (CFT) requires determining the spectrum of its local operators and the interactions encoded in their operator product expansion (OPE).  While this is in general a very difficult problem, certain subsectors are more tractable because they admit a semiclassical description.  A particularly interesting limit, which exists in any unitary CFT in $d>2$, is one where the low-energy spectrum can be described in terms of multi-particle states built from a set of elementary constituents carrying a large relative angular momentum $J$. These states can be interpreted in the dual Anti-de Sitter description as particles orbiting around the center at a separation $\propto R_{\rm AdS} \log J$ such that their large angular momentum keeps them far apart, thereby suppressing their interactions.  This separation of scales provides a useful way to organize the dynamics,  
as developed in the context of large-spin AdS EFT in~\cite{Fardelli:2024heb, Fardelli:2025eun, Fardelli:2025fkn}.
Importantly, such a holographic description can arise even in the absence of a CFT with a large number of degrees of freedom $N$, as first demonstrated for two-particle states in~\cite{Fitzpatrick:2012yx, Komargodski:2012ek, Fitzpatrick:2014vua}. 
At large $N$, operators can be naturally described as states in an AdS Fock space; the magic of large $J$ is that even theories without a large $N$ parameter have the same structure in the states at large angular momentum.  On this space of states, the dilatation operator of the CFT can then be represented by a many-body Hamiltonian in global AdS such that its energy eigenvalues give the CFT spectrum. For any finite $N$ (or $J$),  this Fock space description breaks down at large enough energies (e.g.~at the Planck scale), and in the spirit of effective field theory, the many-body Hamiltonian has a cutoff $\Lambda_\tau$, here on the twist rather than the energy. This cutoff  separates interactions into two classes. Short-distance physics is encoded in local interactions, whose Wilson coefficients  depend on $\Lambda_\tau$. Long-distance effects, which are power-law suppressed at large $J$, are instead captured by non-local contributions associated with the exchange of bulk fields whose dimensions lie below the EFT cutoff. 

Although the large-$J$ AdS EFT applies more broadly, it is useful nonetheless to work in controlled holographic models in order to formulate it systematically, identify the allowed interactions, and determine the scaling of Wilson coefficients with $J$. In~\cite{Fardelli:2025eun},  we pursued this by studying  a complex scalar field in AdS$_5$ with a perturbative quartic interaction, including effects at two loops. In that setup, we showed that the Wilson coefficients associated with short-distance effects scale with $J$ as  expected from dimensional analysis. Moreover, we demonstrated how, even if the original Hamiltonian contains only pairwise interactions, its action on states with three or more constituents can require in general new terms in the effective Hamiltonian that are invisible in the two-particle sector.

In this work, we further develop this framework to what is probably  the best-understood examples of holography, $\CN=4$ Super Yang-Mills theory with SU($N$) gauge group at large $N$ and large 't Hooft coupling. In this limit, the theory is dual to type IIB supergravity on AdS$_5\times$S$^5$. This model is far  richer than the scalar theory, including many interacting fields, spinning exchanges and operator mixing, but its large symmetry and the number of correlators known at this order make it still tractable.
Although in this case, a proper supergravity Lagrangian exists, we do not  derive the AdS Hamiltonian from it, but rather we construct it directly from CFT data, making this procedure easily adaptable to more generic theories. In particular, we choose as  elementary constituents the superconformal descendants $\CL_p$ at the top of the half-BPS multiplets and we extract the two-body Hamiltonian matrix elements (including those for higher-twist states), which are the only one appearing at the order $1/N^2$ we are working,  directly from their tree-level four-point functions. 

It is important to emphasize that although our construction is motivated in part by the large-spin picture described above, it does not require taking a large-spin limit, being a fully-fledged holographic theory. The Hamiltonian matrix elements we compute are exact in spin at the order considered here. The large-spin description instead provides a useful physical perspective for interpreting the resulting interactions and suggests a natural direction for extending our approach.
In fact, since it is defined entirely in terms of CFT data, this construction can be adapted to settings in which no conventional bulk Lagrangian exists and it can be used to describe multi-particle dynamics, a necessary step towards understanding the full low-energy spectrum of any CFTs.

Before turning to the details, we give an extended summary of the paper, starting with a brief review of $\CN=4$ SYM and then outlining our construction of the Hamiltonian.
\subsection{Lightning Review of \texorpdfstring{$\CN = 4$}{N=4} SYM}

Four-dimensional $\CN=4$ Super Yang-Mills with SU$(N)$ gauge group is the prototypical example of a holographic conformal field theory, being dual to type IIB string theory on AdS$_5\times$S$^5$. In this paper, we  focus on the strong 't Hooft coupling regime, $\lambda=g_{\rm YM}^2 N\to\infty$, and on the leading corrections around large central charge $c=\frac{N^2-1}{4}$, where the dual theory reduces to tree-level supergravity. Although much is known about the theory in this regime, most studies have focused on half-BPS $\CO_p$ operators, dual to single-particle states in AdS  (the graviton and its Kaluza-Klein modes) and on  their correlation functions. Half-BPS operators are annihilated by half of the supercharges and  have protected dimension $\Delta=p$, where $p$ labels the $[0,p,0]$ representation of the SU(4)$_R$ R-symmetry group under which they transform. In terms of the  $\CN=4$ scalar fields $\phi^m$, they can be schematically written as single-trace operators of the form
\eqna{
\CO_p(x, y)\propto \text{tr}( y\cdot \phi (x))^p+\cdots 
}
where we have contracted the SU($4)_R \simeq \text{SO}(6)_R$ index with an auxiliary null vector $y^m$, $m=1, \ldots, 6$ and the $\cdots$ stand for possible multi-trace operators, which are $1/c$ suppressed. Four-point functions of such operators can be written as 
\eqna{
\langle \CO_{p_1} \CO_{p_2} \CO_{p_3} \CO_{p_4} \rangle=\langle \CO_{p_1} \CO_{p_2} \CO_{p_3} \CO_{p_4}\rangle_{\rm free}+\CP_{\{p_i\},\{p_i\}} \times R \times \CH^{\CO}\, ,
}[treelevel]
where $\CP$ and $R$ are  kinematic prefactors defined in~\eqref{eq:kinpref}. Here ``free'' denotes the correlator computed at $g_{\rm YM}=0$,\footnote{In the correct supergravity basis where the single-particle operators $\CO_p$ are orthogonal to all multi-trace operators \cite{Aprile:2020uxk}.}, while $\CH^{\CO}$ denotes the interacting part, which encodes all dependence on the coupling constant. In particular, $\CH^{\CO}$ contains information about unprotected multi-trace operators. The simplest ones are double-trace operators of the schematic form
\eqna{
[\CO_{p_1} \CO_{p_2}]_{n, \ell}=\CO_{p_1}(x,y) \partial_{\mu_1} \cdots \partial_{\mu_\ell} \square^n \CO_{p_2} (x, y)
}
which at  order $1/c$  acquire an anomalous dimension $\gamma_{n, \ell}$
\eqna{
\Delta_{[\CO_{p_1} \CO_{p_2}]_{n, \ell}}=p_1+p_2+2n+\ell+\frac{\gamma_{n, \ell}}{c}\, .
}[dtDim]
Much of the literature has focused on  these correlators and on extracting the double-trace spectrum \cite{Arutyunov:2000py, Arutyunov:2000ku, Dolan:2003hv, Aprile:2017xsp,Alday:2017xua}. By contrast, much less is known about triple-trace or higher multi-particle operators. Existing results have mostly been obtained indirectly, either by studying four-point functions with external protected double-trace  operators \cite{bissi2024compositeoperatorsmathcaln4super, aprile2025holographiccorrelatorsbpsbound, aprile2025fourpointcorrelatorsbpsbound, aprile2025formulablockexpansionfree}, or from higher-loop four-point functions of the single trace operators $\CO_p$~\cite{Bissi_2021, Drummond_2022, Huang:2021xws}, the main obstruction being the $1/c$ suppression of the  OPE coefficients between triple-trace operators and  single-trace operators.

In this paper, we present an alternative approach to determine the spectrum of multi-trace operators based on explicitly constructing the dilatation operator or equivalently the AdS Hamiltonian.\footnote{See \cite{Belitsky:2003ys} for an early implementation of anomalous dimensions of multiparticle states from a bulk Hamiltonian as a sum over smaller many-body terms, emphasizing the connection between spin $J$ and distance between the particles.} To validate the method, we will first reproduce known results for double-trace anomalous dimensions. Then we will present new results for a subset of triple-trace operators, although the methods extend straightforwardly to any number of particles. 

A key advantage of working in $\CN=4$ SYM is that all correlation functions of the form~\eqref{treelevel} are explicitly known at order $1/c$ in the $\lambda\to \infty$ limit. In particular, their Mellin amplitudes were computed in~\cite{Rastelli:2016nze,Rastelli:2017udc} and we use these explicit expressions to construct the Hamiltonian. 

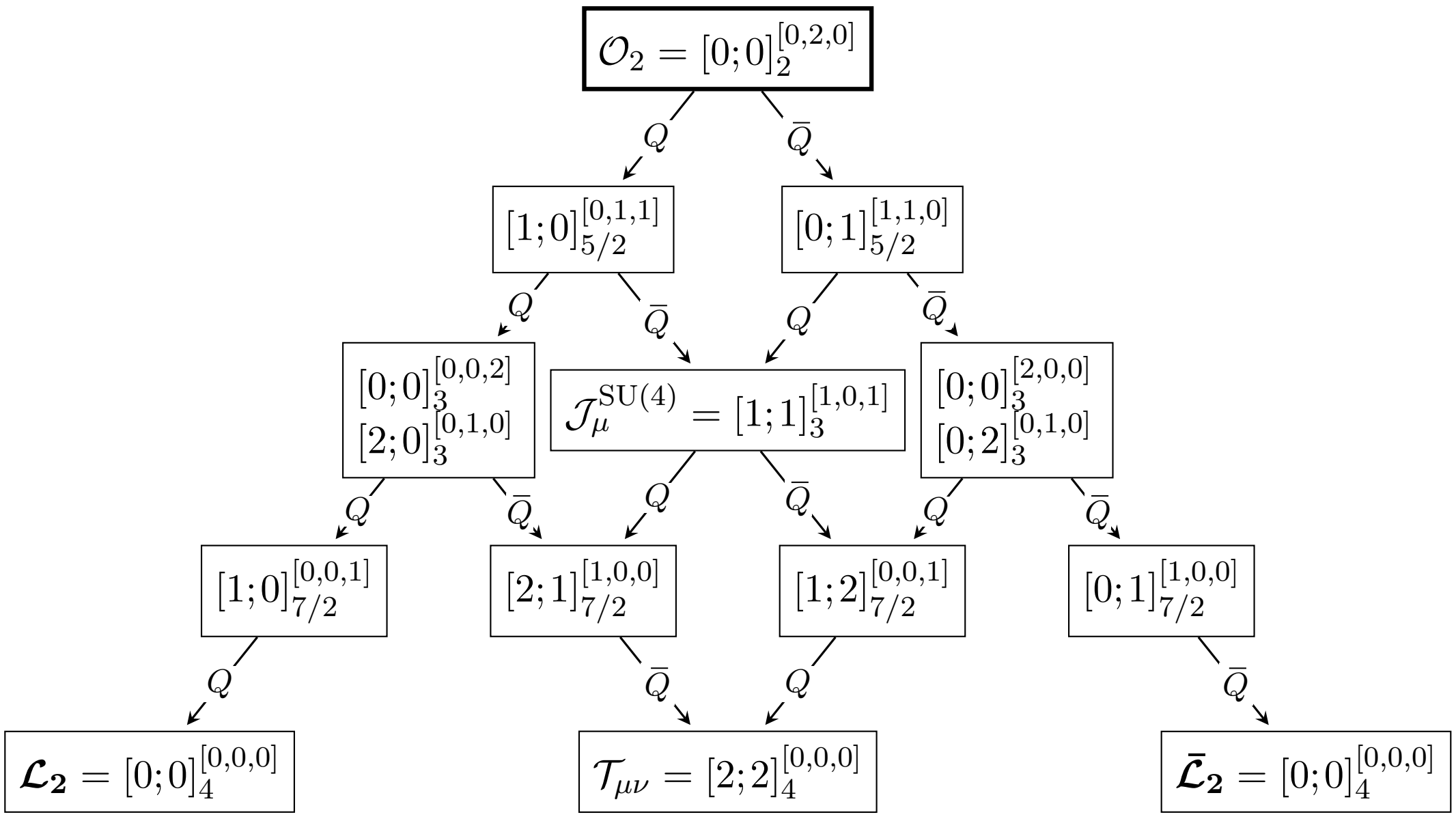
\begin{figure}[t]
\centering
\begin{tikzpicture}
\node[rectangle, draw=black, very thick] (prim) at (0,0) {$\CO_2=[0;\lnsp0]^{[0,2,0]}_{2}$};

\node[rectangle, draw=black,inner sep=3pt] (glu) at (-1.4,-1.75) {$[1;\lnsp0]^{[0,1,1]}_{5/2}$};
\node[rectangle, draw=black,inner sep=3pt] (glub) at (1.4,-1.75) {$[0;\lnsp1]^{[1,1,0]}_{5/2}$};
\draw [->,>=stealth, semithick, shorten >=2pt] (prim) -- (glu) node[midway, fill=white, inner sep=1pt] {\footnotesize{$Q$}};
\draw [->,>=stealth, semithick, shorten >=2pt] (prim) -- (glub) node[midway, fill=white, inner sep=1pt] {\footnotesize{$\Qb$}};

\node[rectangle, draw=black] (W) at (-2.8,-3.5) {\parbox{1.6cm}{$[0;\lnsp0]^{[0,0,2]}_3$\\$[2;\lnsp0]^{[0,1,0]}_3$}};
\node[rectangle, draw=black] (Wb) at (2.8,-3.5) {\parbox{1.6cm}{$[0;\lnsp0]^{[2,0,0]}_3$\\$[0;\lnsp2]^{[0,1,0]}_3$}};
\draw [->,>=stealth, semithick, shorten >=2pt] (glu) -- (W) node[midway, fill=white, inner sep=1pt] {\footnotesize{$Q$}};
\draw [->,>=stealth, semithick, shorten >=2pt] (glub) -- (Wb) node[midway, fill=white, inner sep=1pt] {\footnotesize{$\Qb$}};

\node[rectangle, draw=black] (J) at (0,-3.5) {$\CJ_\mu^{\SU(4)}=[1;\lnsp1]^{[1,0,1]}_3$};
\draw [->,>=stealth, semithick, shorten >=2pt] (glub) -- (J) node[midway, fill=white, inner sep=1pt] {\footnotesize{$Q$}};
\draw [->,>=stealth, semithick, shorten >=2pt] (glu) -- (J) node[midway, fill=white, inner sep=1pt] {\footnotesize{$\Qb$}};

\node[rectangle, draw=black] (P) at (-4.2,-5.25) {$[1;\lnsp0]^{[0,0,1]}_{7/2}$};
\node[rectangle, draw=black] (Pb) at (4.2,-5.25) {$[0;\lnsp1]^{[1,0,0]}_{7/2}$};
\draw [->,>=stealth, semithick, shorten >=2pt] (W) -- (P) node[midway, fill=white, inner sep=.2pt] {\footnotesize{$Q$}};
\draw [->,>=stealth, semithick, shorten >=2pt] (Wb) -- (Pb) node[midway, fill=white, inner sep=0pt] {\footnotesize{$\Qb$}};

\node[rectangle, draw=black] (M) at (-1.4,-5.25) {$[2;\lnsp1]^{[1,0,0]}_{7/2}$};
\node[rectangle, draw=black] (Mb) at (1.4,-5.25) {$[1;\lnsp2]^{[0,0,1]}_{7/2}$};
\draw [->,>=stealth, semithick, shorten >=2pt] (W) -- (M) node[midway, fill=white, inner sep=.1pt] {\footnotesize{$\Qb$}};
\draw [->,>=stealth, semithick, shorten >=2pt] (Wb) -- (Mb) node[midway, fill=white, inner sep=.1pt] {\footnotesize{$Q$}};
\draw [->,>=stealth, semithick, shorten >=2pt] (J) -- (M) node[midway, fill=white, inner sep=.1pt] {\footnotesize{$Q$}};
\draw [->,>=stealth, semithick, shorten >=2pt] (J) -- (Mb) node[midway, fill=white, inner sep=.1pt] {\footnotesize{$\Qb$}};

\node[rectangle, draw=black] (L) at (-5.6,-7) {$\boldsymbol{\CL_2}=[0;\lnsp0]^{[0,0,0]}_{4}$};
\node[rectangle, draw=black] (Lb) at (5.6,-7) {$\boldsymbol{\bar{\CL}_2}=[0;\lnsp0]^{[0,0,0]}_{4}$};
\draw [->,>=stealth, semithick, shorten >=2pt] (P) -- (L) node[midway, fill=white, inner sep=1pt] {\footnotesize{$Q$}};
\draw [->,>=stealth, semithick, shorten >=2pt] (Pb) -- (Lb) node[midway, fill=white, inner sep=1pt] {\footnotesize{$\Qb$}};

\node[rectangle, draw=black] (T) at (0,-7) {$\CT_{\mu\nu}=[2;\lnsp2]^{[0,0,0]}_4$};
\draw [->,>=stealth, semithick, shorten >=2pt] (Mb) -- (T) node[midway, fill=white, inner sep=1pt] {\footnotesize{$Q$}};
\draw [->,>=stealth, semithick, shorten >=2pt] (M) -- (T) node[midway, fill=white, inner sep=1pt] {\footnotesize{$\Qb$}};

\end{tikzpicture} 
\caption{The \textit{supergraviton} multiplet. We are denoting the operators as $[\ell, \bar{\ell}\lsp]^{[p_1,p_2,p_3]}_\Delta$, where $[\ell, \bar{\ell}\lsp]$ stands for the Lorentz representation, $[p_1,p_2,p_3]$ are the SU(4)$_R$ Dynkin labels and  $\Delta$ represents the conformal dimension.}\label{Fig:Tmultiplet}
\end{figure}

Superconformal symmetry allows a further simplification: rather than working directly with the superprimary operators $\CO_p$ and multi-particle states built from them, we instead work with their superconformal descendants $Q^4 \CO_p=\CL_p$ (or $\overbar{Q}^4 \CO_p=\Lb{p}$). 
In Fig.~\ref{Fig:Tmultiplet} and~\ref{fig:pMultiplet} we depict the full supermultiplets of $\CO_p$ and boldface these operators. They are conformal primaries with dimension $\Delta=p+2$ and SU(4)$_R$ Dynkin labels $[0, p-2, 0]$. In the case $p=2$, 
they sit at the top of the stress-tensor supermultiplet and correspond to the chiral (anti-chiral) Lagrangian density, while for $p>2$ they correspond to its Kaluza-Klein modes. 

Working with $\CL_p$'s offers several advantages. First, they carry charge $\pm 4$ under the bonus U(1)$_Y$ symmetry~\cite{Intriligator:1998ig,Intriligator:1999ff}, which is preserved by tree-level supergravity, and this prevents mixing with a large number of other operators. While this simplification is not strictly necessary for our approach, it significantly reduces the amount of work required. Second, $\CL_p$'s four-point function is simpler than that of the superprimaries, yet contains the same dynamical information. This can be understood intuitively by considering the OPE $\CL_{p_1}\times \CL_{p_2} \sim Q^8 \CO$, which simply vanishes whenever $\CO$ is a short (protected) operator. Consequently, the $\langle \CL\CL \bar{\CL} \bar{\CL}\rangle$  receives contributions only from unprotected operators. 

Conveniently, the four-point functions of Lagrangian insertions are easily obtained from those of the superprimaries via  an eighth-order differential operator~\cite{Drummond_2007, Belitsky:2014zha, Korchemsky:2015ssa},
\eqna{
\langle \CL_{p_1}\CL_{p_2} \Lb{p_3} \Lb{p_4}\rangle \sim \Delta^{(8)} \langle \CO_{p_1}\CO_{p_2}\CO_{p_3}\CO_{p_4}\rangle \, .
}[lagrangiansSchematic]
Moreover, for double-trace operators, a description in terms of $\CL_{p}$ is actually completely equivalent to the conventional one based on the superprimaries $\CO_p$. Indeed, the operators $[\CL_{p_1}\CL_{p_2}]_{n, \ell}$ belong to the same long multiplets as $[\CO_{p_1}\CO_{p_2}]_{n,\ell}$ and therefore have identical anomalous dimensions. At the same time, working in the $\CL_p$ basis makes explicit the appearance of a ``hidden'' $10d$ symmetry,  which was first proposed in~\cite{Caron-Huot:2018kta} to explain the simplicity of the anomalous dimensions of double-trace operators. In Section~\ref{sec:hidden10d} we show how this SO(10,2) symmetry organizes the double-trace spectrum, much as the $\mathrm{SO}(4,2)$ dynamical symmetry organizes the spectrum of the hydrogen atom.  As we will see, this simple organization principle does not extend straightforwardly to the triple-trace sector.

Unlike in the double-trace case, the anomalous dimensions of the triple-trace operators $[\CL_{p_1}\CL_{p_2}\CL_{p_3}]$ are not related to the anomalous dimensions of $[\CO_{p_1} \CO_{p_2} \CO_{p_3}]$ since they carry a $\pm 12$ U(1)$_Y$ charge and therefore cannot be descendants of the neutral triple-trace operators. Nevertheless, they define a distinguished sector with a much simpler mixing structure and they are a natural starting point for extending our Hamiltonian approach to higher-particle states in the context of $\CN=4$ SYM. 

We now briefly outline the construction of the CFT dilatation operator/AdS Hamiltonian at $O(1/c)$.
\subsection{Overview of Hamiltonian calculation}
At $N\to\infty$, the Hamiltonian acting on any of the low-twist sectors we consider is that of a free theory in AdS and is therefore diagonal in the Fock basis.  The leading interactions arise at $O(1/c)$.  Consequently, at this order, we only need to consider the mixing among states that are degenerate with each other at infinite $N$. In $\CN=4$ SYM, since the single-trace operators $\CO_p$ have integer dimensions, this means considering multi-particle states built from different combinations of constituents. Consider for example~\eqref{dtDim}: at infinite $c$ all operators with a given twist $\tau=\Delta-\ell$ are degenerate and must be diagonalised together, but the same twist can be realized by many different combinations of $p_1$, $p_2$ and $n$. For instance, twist $\tau=4$ is realized only by  $[\CO_2 \CO_2]_{0, \ell}$, while at twist $6$ both $[\CO_2 \CO_2]_{1, \ell}$ and $[\CO_3 \CO_3]_{0, \ell}$ contribute, with the number of degenerate operators growing further as the twist increases. This is commonly known as the operator ``mixing problem'', and addressing it  requires  knowledge of the interactions among all possible combinations of constituent operators. 

One way to construct the dilatation operator would be to write down the supergravity Lagrangian and use it to construct the Hamiltonian in terms of the creation/annihilation operators of the modes of bulk supergravity fields in global AdS. Such an approach is feasible for simple supergravity Lagrangians, see e.g.~\cite{Fitzpatrick:2011hh}, but quickly becomes hard for more complicated theories.  Moreover, the Lagrangian approach obscures simplifications that become transparent in the physical boundary correlators.  Instead, we  take as our starting point the Mellin amplitudes for boundary correlators, and use them directly to extract the Hamiltonian written as a sum over creation and annihilation operators for the bulk modes.  

Given the ``mixing'' between double-trace operators, to construct the Hamiltonian we  need correlation functions with different external operators and we explain how to obtain them in Section~\ref{section:construction}. For the purpose of illustrating our strategy, however,  we focus here  on  the correlator of four graviton superprimaries $\CO_2$. 

The four-point function of $\CO_2$'s takes the form~\eqref{treelevel}, where the ``reduced'' correlator $\CH^{\CO}$ transforms in the singlet representation of SU(4)$_R$. Its Mellin transform reads 
\twoseqn{
\CH^{\CO}_{2222}(U,V)&=\int ds\lsp dt \, U^{\frac{s}{2}}V^{\frac{t-4}{2}}\lsp  \Gamma\mleft( \frac{4-s}{2} \mright)^2 \Gamma\mleft( \frac{4-t}{2} \mright)^2 \Gamma\mleft( \frac{4-\tilde{u}}{2} \mright)^2 \overtilde{\CM}^\CO_{2222}(s, t)\,,
}[]
{
 \overtilde{\CM}^\CO_{2222}(s, t)&=\frac{1}{c}\frac{8}{(s-2)(t-2)(\tilde{u}-2)}\, ,
}[eq: mell2222][]
 where $U$ and $V$ are conformal cross-ratios and $s$, $t$ and $\tilde{u}$ are Mellin variables satisfying $s+t+\tilde{u}=4$.

We want to convert the Mellin amplitude into a set of Hamiltonian matrix elements. As anticipated, rather than working directly with this reduced Mellin amplitude $\overtilde{\CM}^\CO$, we obtain from it the correlator of the $\CL_2$ superdescendants in~\eqref{lagrangiansSchematic}:
\eqna{
\langle \CL_2 (x_1)\CL_2 (x_2)\bar{\CL}_2 (x_3) \bar{\CL}_2 (x_4)\rangle=\frac{1}{(x_{12}^2 x_{34}^2)^4}\Delta^{(8)}_{00} \left[ U^2 \CH^{\CO}_{2222} \right],
}[eq: LLLL]
 where the index 00 is there to emphasize that the $\Delta^{(8)}$ differential operator acts on an SU(4)$_R$-singlet correlator. In this case,  it takes the form \cite{Drummond_2007}\footnote{Compared to \cite{Drummond_2007}, we exchange the insertion points $2\leftrightarrow 3$.}
\eqna{
\Delta^{(8)}_{00}&=-2 \left(\Delta^{(2)}\right)^2 \frac{V^2}{U^4} \left(\Delta^{(2)}\right)^2 \, , \\
\Delta^{(2)}&=U^3 \partial_U^2+U^2 V\lsp  \partial_V^2+U^2 (U+V-1)\partial_U \partial_V+U(U-V+1)\partial_V\,.
}[]
It is straightforward to translate this differential operator from position space to a difference operator in Mellin space~\cite{Fitzpatrick:2011ia}, allowing us to directly relate $\overtilde{\CM}_{2222}$ to the Mellin amplitude of the superdescendants. In the $\CL_2$ case this gives
\twoseqn{
\langle \CL_2 \CL_2 \bar{\CL}_2 \bar{\CL}_2 \rangle &= \frac{1}{(x_{12}^2 x_{34}^2)^4}\int\!\lsp  ds\lsp dt \, U^{\frac{s}{2}} V^{\frac{t-8}{2}}\lsp \Gamma\mleft(\frac{8-s}{2} \mright)^2\Gamma\mleft(\frac{8-t}{2} \mright)^2 \Gamma\mleft(\frac{8-u}{2} \mright)^2 \CM^{\CL}_{2222}(s,t)\, ,
}[]
{
\CM^{\CL}_{2222}(s,t)&=\frac{24}{c} \left(\frac{2 \left(3 s^2-42 s+148\right)}{t-2}+\frac{8 (s-6)^2}{t-4}+\frac{(s-4) (s-6)}{t-6} + t \leftrightarrow u\right)\,,
}[eq: mell2222][]
with $s+t+u=16$. Mellin amplitudes for the generic $\langle \CL_{p_1} \CL_{p_2} \bar{\CL}_{p_3} \bar{\CL}_{p_4}\rangle$ correlators can be obtained analogously.

Once the correlation functions are known, the next step is to construct the conformal primary multi-twist operators built from the $\CL_p$'s. 
In practice, this means that  we impose that the operators are annihilated by the special conformal generators $\CK_\mu$.\footnote{It is conceptually straightforward, but computationally much more intensive (because multiple different kinds of fields are involved), to instead construct superconformal primary multi-twist operators by imposing that the operators are annihilated by the fermionic generators $\CS_\alpha, \bar{\CS}_{\dot{\alpha}}$.  }
Generically, a double-twist operator built from conformal primaries $O_1$ and $O_2$ 
can be written as
\eqna{
[O_1 O_2]_{n, \ell}&=\sum_{u_i, m}\sum_{k=0}^\ell a_{k, \ell-k}^{ (u_1, u_2)}  \CP_{\alpha_1} \cdots \CP_{\alpha_k} \CP_{\mu_1}\cdots \CP_{\mu_m} \left(\CP^2\right)^{u_1} O_1 \times \\
&\qquad\, \times \CP_{\alpha_{k+1}}\cdots \CP_{\alpha_\ell} \CP^{\mu_1}\cdots \CP^{\mu_m} \left(\CP^2\right)^{u_2} O_2\, ,
}[eq:MakeDT]
where $\CP_\alpha$ is the generator of translations. For double-twist operators, the total twist parameter $n=m+u_1+u_2$ and spin $\ell$ fix the total number of contracted and uncontracted indices on the $\CP_\alpha$'s, respectively, and the coefficients $a_{k, \ell-k}^{(u_1, u_2)}$ are then fixed by the condition that the operator is annihilated by $\CK_\mu$ and the state is normalized.  These coefficients are derived in detail in Section~\ref{section:doubletrace}, following the procedures of~\cite{Fitzpatrick:2011dm}.

With the double-twist states defined in~\eqref{eq:MakeDT}, we now explain how to compute the Hamiltonian matrix elements between them:\footnote{The spin $\ell$ of the bra and ket states must be the same by symmetry, and the twist parameters $n$ and $n'$ should be chosen so that the bra and ket states are degenerate at infinite $N$.  } 
\begin{equation}
    \langle [ \CL_{p_1} \CL_{p_2}]_{n, \ell}^{[q,p,q]} | H |  [ \bar{\CL}_{p_3} \bar{\CL}_{p_4}]_{n', \ell}^{[q,p,q]} \rangle  \, ,
\end{equation}
where to evaluate this expression we use the Fock space description of the bulk theory, such that each Hamiltonian matrix elements can be converted in terms of creation and annihilation operators acting on $Q$-particle states denoted as $\ket{\ell_1, \cdots, \ell_Q}$.

The interactions we have to deal with at $O(1/c)$  are all two-body terms, i.e.  Hamiltonian matrix elements built from four $\mc{L}_p$ fields. The simplest such terms are contact terms $\sim \left(\mc{L}_p\right)^4$ in the bulk action, but they can also be non-local terms that arise from tree-level exchange diagrams. We emphasize that at no point do we actually need to identify which diagrams contribute to the Mellin amplitudes we obtain for the $\CL_p$ correlators with our procedure. However, this identification is possible and we show it in Section \ref{subsection:interactions}. 
The Hamiltonian is block diagonal in the different SU(4)$_R$ sectors labeled by their representation $[q,p,q]$, so we can treat each of these blocks $H^{[q,p,q]}$ separately.  In particular, the different sectors can be read off directly from the decomposition of the correlator in SU(4)$_R$ blocks.

The Hamiltonian is an integral over a spatial slice of AdS$_{d+1}$ at constant time in global AdS coordinates: 
\begin{equation}
    H^{[q,p,q]} = \int d^d x \sqrt{g} V^{[q,p,q]}_{\rm int}(x) = \int d\rho d^{d-1} \Omega \frac{\sin^{d-1}\rho}{\cos^{d+1}\rho} V^{[q,p,q]}_{\rm int}(\rho, \Omega).  
    \label{eq: H}
\end{equation}
Consequently, inserting the representation (\ref{eq:MakeDT}) of the double-trace operators and using the state-operator correspondence reduces the computation of these Hamiltonian matrix elements to (a sum over derivatives of) standard Witten diagram integrals, with the modification that the integral is done only over a fixed global AdS spatial slice rather than over all of AdS, and the only bulk-to-boundary propagators used are for boundary points at 0 (for the ket states) and at conformal infinity (for the bra states).
For comparison, the Witten diagram for the tree-level correction to the four-point function $\langle \CL_{p_1}  \CL_{p_2}  \bar{\CL}_{p_3}  \bar{\CL}_{p_4} \rangle$ is
\begin{equation}
     \Big\langle \CL_{p_1}(x_1,y_1) \CL_{p_2}(x_2,y_2)  \bar{\CL}_{p_3}(x_3,y_3) \bar{\CL}_{p_4}(x_4,y_4) \int dt d\rho d \Omega \frac{\sin^{d-1}\rho}{\cos^{d+1}\rho} V^{[q,p,q]}_{\rm int}(x)\Big\rangle. 
\end{equation}

However, in practice we  simplify our computation even further by directly converting the Mellin amplitudes  of four $\CL_p$ operators into (sums over) integrals over AdS, written in terms of the standard $D_{\Delta_1\Delta_2\Delta_3 \Delta_4}$ functions \cite{Freedman:1998tz}. Then, as explained above, we simply drop the $dt$ integral, take sums over derivatives of this expression according to (\ref{eq:MakeDT}), set $x_1=x_2=\infty$ and $x_3 =x_4$=0,\footnote{More precisely, we perform a conformal inversion on $x_1$ and $x_2$, then take the derivatives with respect to them from (\ref{eq:MakeDT}), and finally set them to 0.} and finally integrate over space.
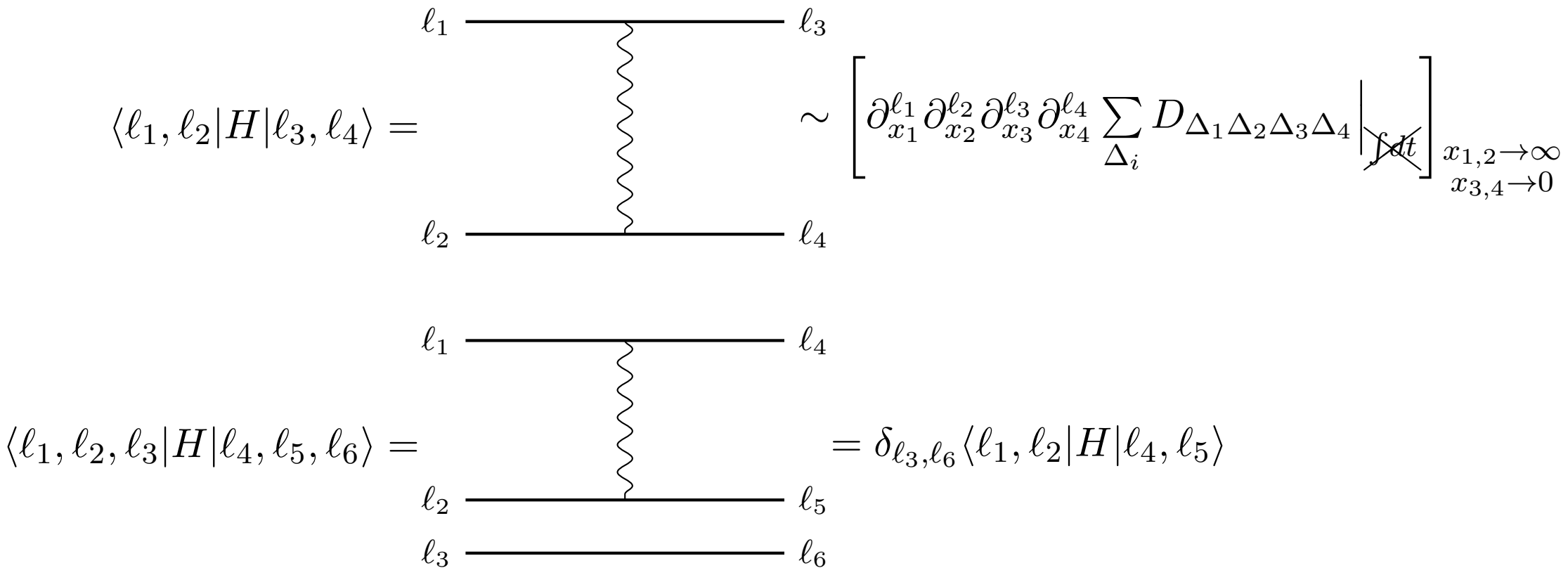
\begin{figure}[tp]
\centering
    \usetikzlibrary{decorations.pathmorphing}
\begin{tikzpicture}
    \node[left=0cm] at (-1.8,0) {$\langle \ell_1, \ell_2| H| \ell_3, \ell_4\rangle=$};
    \draw[thick] (-1.5,1)--(1.5,1);
    \draw[thick] (-1.5,-1)--(1.5,-1);
    \node[left=0cm] at (-1.5,1) {\footnotesize $\ell_1$};
        \node[left=0cm] at (-1.5,-1) {\footnotesize $\ell_2$};
            \node[right=0cm] at (1.5,1) {\footnotesize $\ell_3$};
            \node[right=0cm] at (1.5,-1) {\footnotesize $\ell_4$};  
      \draw [decorate, decoration={snake, amplitude=2pt, segment length=7.32pt}]
    (0,1) -- (0,-1);
    \node[right=0cm] at (1.5,0) { $\sim \left[ \partial_{x_1}^{\ell_1} \partial_{x_2}^{\ell_2}\partial_{x_3}^{\ell_3} \partial_{x_4}^{\ell_4} \sum\limits_{\Delta_i} D_{\Delta_1\Delta_2\Delta_3 \Delta_4} \Big|_{\xcancel{\int \!dt}}\right]_{\substack{x_{1,2}\to \infty \\ x_{3,4} \to 0}}$};
        \node[left=0cm] at (-1.8,-3) {$\langle \ell_1, \ell_2, \ell_3| H| \ell_4, \ell_5, \ell_6 \rangle=$};
            \draw[thick] (-1.5,-2)--(1.5,-2);
    \draw[thick] (-1.5,-3.5)--(1.5,-3.5);
    \draw[thick] (-1.5,-4)--(1.5,-4);
        \node[left=0cm] at (-1.5,-2) {\footnotesize $\ell_1$};
        \node[left=0cm] at (-1.5,-3.5) {\footnotesize $\ell_2$};
            \node[right=0cm] at (1.5,-2) {\footnotesize $\ell_4$};
            \node[right=0cm] at (1.5,-3.5) {\footnotesize $\ell_5$};
            \node[left=0cm] at (-1.5,-4) {\footnotesize $\ell_3$};
            \node[right=0cm] at (1.5,-4) {\footnotesize $\ell_6$};
      \draw [decorate, decoration={snake, amplitude=2pt, segment length=7.32pt}]
    (0,-2) -- (0,-3.5);
    \node[right=0cm] at (1.8,-3) { $= \delta_{\ell_3, \ell_6} \langle \ell_1, \ell_2| H| \ell_4, \ell_5\rangle$ };
\end{tikzpicture}

    \caption{Schematic representation of our procedure to extract Hamiltonian matrix elements for a tree-level exchange in the case of: \textit{(first line)} double-trace operators with $n=0$, $[\bar{\CL}_{p}\bar{\CL}_p]_{0, \ell}=\sum a_{\ell_1, \ell_2}^{(0,0)}\ket{\ell_1, \ell_2}$, with $\ell_1+\ell_2=\ell$; triple-trace leading-twist operators. In this second case, one of the external operators always acts as a spectator, so that the three-particle Hamiltonian matrix element factorises trivially as a delta function in the spectator mode times the corresponding two-body matrix element. 
    }
    \label{fig:diagramSchematic}
\end{figure}
Another major advantage of this approach is that it efficiently extends to higher-trace operators.  Because the interactions in $H$ are two-body terms at this order, any higher-trace state made from more products of $\CL_p$ will still only have two $\CL_p$'s that contract with the interaction, and the rest will be spectators whose (radial quantization) mode in the bra state must exactly match the mode of the corresponding spectator in the ket state.  While the number of possible such pairings grows with the number of traces in the state, it grows much more slowly than the number of pairings in Witten diagrams, which do not have to pair up spectator operators with the same radial quantization mode. Our strategy to extract Hamiltonian matrix elements is schematically illustrated  in Fig.~\ref{fig:diagramSchematic}. 

\subsection{Outline}
The paper is organized as follows. In Section~\ref{section:construction}, we briefly review how to obtain the Mellin amplitudes of four $\CL_p$ operators from those of the corresponding superprimaries and how to translate them to position space. Building on these expressions, in Section~\ref{section:doubletrace}, we explain how to extract two-body Hamiltonian matrix elements and test our procedure by reproducing the anomalous dimensions of double-trace operators. We further show how the ``hidden'' $10d$ symmetry identified by Caron-Huot and Trinh manifests itself in our basis, organizing the Hamiltonian eigenstates at order $1/c$. We then show that this structure does not persist in the higher-trace sector. In Section~\ref{sec:tripletrace}, we present our new results for the spectrum of triple-trace operators in the $\mathrm{SU}(4)_R$ singlet sector, both at leading and subleading orders. We analyze several interesting features of the spectrum and provide a physical interpretation of our findings. We conclude in Section~\ref{sec:future} with a discussion of possible future directions. Several appendices contain further technical details.% 

\section{Derivation of \texorpdfstring{$\CL_p$}{Lp} Four-point Function } \label{section:construction}
In this section we present the technical details of the correlators construction. We introduce four-point functions of half-BPS operators and their Mellin amplitudes. We explain how to obtain from them the Mellin amplitudes for the $\CL_p$s and finally show how these encode the interactions entering the Hamiltonian.

\subsection{Four-point function of $\CO_p$s and $\CL_p$s}
 \label{subsection: 4pt-func}
 
 The four-point function of the half-BPS superprimary operators admits a decomposition into a free and an interacting part~\cite{Nirschl_2005, Howe_2000}
\eqna{
    \langle \mc{O}_{p_1}\mc{O}_{p_2} \mc{O}_{p_3} \mc{O}_{p_4} \rangle = \langle \mc{O}_{p_1}\mc{O}_{p_2} \mc{O}_{p_3} \mc{O}_{p_4} \rangle_{\rm free} + \mc{P}_{\{p_i\}, \{p_i\}} \times R \times \mc{H}^{\mc{O}}\, , 
}
where $\CP$ a  kinematic prefactor, which  for operators with dimension $\Delta_i$ in the $[0, p_i,0]$, reads (assuming without loss of generality $\Delta_{21}\geq 0$, $\Delta_{43}\geq 0$ and $\Delta_{43}\geq \Delta_{21}$)\footnote{ Our $\mc{P}$ is related to the more standard kinematic prefactor $\mc{K}$ by $\mc{P}_{\{p_i\}, \{p_i\}} = U^{-p_{34}/2}\, \mc{K}_{\{p_i\}}$, with
\eqna{
\CK_{\{p_i\}} &=\frac{1}{(x_{12}^2)^{\frac12(p_1+p_2)}(x_{34}^2)^{\frac12(p_3+p_4)}}\left(\frac{x_{14}^2}{x_{13}^2}\right)^{\frac12 p_{34}}\left(\frac{x_{24}^2}{x_{14}^2}\right)^{\frac12 p_{12}} y_{12}^{\frac{p_1+p_2-p_{43}}{2}} y_{14}^{\frac{-p_{21}+p_{43}}{2}} y_{24}^{\frac{p_{21}+p_{43}}{2}} y_{34}^{p_3} \,.
}}
\twoseqn
{
&{}_{\phantom{\{\Delta_i\}, \{p_i\}} }R=(z\alpha-1)(z\bar{\alpha}-1)(\bar{z}\alpha-1)(\bar{z}\bar{\alpha}-1)\,,
}[]
{
&\begin{aligned}
 \mc{P}_{\{\Delta_i\}, \{p_i\}} =& \left(\frac{1}{x_{12}^2}\right)^{\frac{\Delta_1+\Delta_2-\Delta_{43}}{2}} \left(\frac{1}{x_{14}^2}\right)^{\frac{-\Delta_{21}+\Delta_{43}}{2}} \left(\frac{1}{x_{24}^2}\right)^{\frac{\Delta_{21}+\Delta_{43}}{2}} \left(\frac{1}{x_{34}^2}\right)^{\Delta_3} \\
        &\quad\, \times
        y_{12}^{\frac{p_1+p_2-p_{43}}{2}} y_{14}^{\frac{-p_{21}+p_{43}}{2}} y_{24}^{\frac{p_{21}+p_{43}}{2}} y_{34}^{p_3}
        ,
\end{aligned}
}[][eq:kinpref]
where we have introduced $p_{ij} = p_i - p_j$,  and similarly for $\Delta_{ij}$, and we have defined the conformal and SU$(4)_R$ cross-ratios 
\begin{equation}
    \begin{aligned}
U &= z\bar{z} = \frac{x_{12}^2 x_{34}^2}{x_{13}^2 x_{24}^2}\,, &\qquad V &= (1-z)(1-\bar{z}) = \frac{x_{14}^2 x_{23}^2}{x_{13}^2 x_{24}^2}\,, &\qquad x_{ij} &= x_i - x_j\,, \\[4pt]
\sigma &= \alpha\bar{\alpha} = \frac{y_{13}\, y_{24}}{y_{12}\, y_{34}}\,, &\qquad \tau &= (\alpha-1)(\bar{\alpha}-1) = \frac{y_{14}\, y_{23}}{y_{12}\, y_{34}}\,, &\qquad y_{ij} &= y_i \cdot y_j\,.
\end{aligned}
\label{eq:zalpha}
\end{equation}
The presence of the $R$ factor restricts the SU$(4)_R$ representations that can be exchanged in the $s$-channel decomposition of the interacting part. Expanding in a basis of SU$(4)_R$ harmonic polynomials $Y_{qp}$, we write
\begin{equation}
    \mc{H}^{\mc{O}}(U,V,\alpha, \bar{\alpha}) = \sum_{q,p}  Y_{qp}(\alpha, \bar{\alpha}) \mc{H}^{\mc{O}}\Big|_{[q,p+p_{43},q]}(U, V)\,,
    \label{eq:su4reps}
\end{equation}
where the sum runs over all representations $[q,p+p_{43},q]$ such that 
\begin{equation}
    [q,p+p_{43},q] \in \left([0,p_1-2,0] \otimes [0,p_2-2,0]\right) \cap \left( [0,p_3-2,0] \otimes [0,p_4-2,0]\right)\, . \label{eq:Hrepr}
\end{equation}
Notice that these are precisely the representations exchanged in the $s$-channel of $\langle \CL_{p_1} \CL_{p_2} \bar{\CL}_{p_3} \bar{\CL}_{p_4}\rangle$.

The corresponding harmonic polynomials are given by 
\eqna{
Y_{qp}(\alpha, \bar{\alpha}) &= \alpha \bar{\alpha}\frac{\mathbf{P}_{q+\frac{p}{2}+1}\left(\frac{1}{\alpha}\right)\mathbf{P}_{\frac{p}{2}}\left(\frac{1}{\bar{\alpha}}\right) - \mathbf{P}_\frac{p}{2}\left(\frac{1}{\alpha}\right)\mathbf{P}_{q+\frac{p}{2}+1}\left(\frac{1}{\bar{\alpha}}\right)}{\alpha - \bar{\alpha}}, \\[6pt]
\mathbf{P}_n(y) &= \frac{n!\,y}{(n+1+p_{43})_n}\, \mathrm{JP}_n^{(p_{43}-p_{21}, p_{43}+p_{21})}\!\left(\frac{2}{y}-1\right),
}[eq: Y]
where JP denotes the Jacobi polynomial. 

The ``reduced'' correlator $\CH^{\CO}$ can be alternatively written in Mellin space as~\cite{Rastelli:2016nze}
\eqna{
\CH^{\CO}_{\{p_i\}}(U,V, \sigma, \tau)&=\int ds\lsp dt U^{\frac{s}{2}+\frac{p_3-p_4}{2}} V^{\frac{t}{2}-\frac{p_2+p_3}{2}}\lsp \tilde{\Gamma}_{p_1p_2p_3p_4}\lsp \overtilde{\CM}_{\{p_i\}}(s, t, \sigma, \tau) \, , 
}[]
with 
\eqna{
\tilde{\Gamma}_{p_1p_2p_3p_4}&=\Gamma\mleft(\frac{p_1+p_2-s}{2}\mright)\Gamma\mleft(\frac{p_3+p_4-s}{2}\mright)\Gamma\mleft(\frac{p_1+p_4-t}{2}\mright)\\
& \times \Gamma\mleft(\frac{p_2+p_3-t}{2}\mright)\Gamma\mleft(\frac{p_1+p_3-\tilde{u}}{2}\mright)\Gamma\mleft(\frac{p_2+p_4-\tilde{u}}{2}\mright)\, ,
}[]
and  $s,t, \tilde{u}$ are Mellin variables\footnote{With respect to the standard Mellin variables $\tilde{u}$ is shifted $\tilde{u}=u-4$~\cite{Rastelli:2016nze,Rastelli:2017udc}. } such that $s+t+\tilde{u}=\sum_i p_i-4$. In the tree-level supergravity limit  $\overtilde{\CM}_{\{p_i\}}$ takes a remarkably simple form~\cite{Rastelli:2016nze,Rastelli:2017udc}
\eqna{
    &\qquad \overtilde{\CM}_{\{p_i\}}(s,t, \sigma, \tau) = \sum_{ijk} \frac{a_{ijk} \sigma^i \tau^j}{(s-s_M+2k)(t-t_M+2j)(\tilde{u}-\tilde{u}_M+2i) } \, ,\\
&     s_M  = \min(p_1+p_2,\, p_3+p_4)-2,\, \quad t_M = p_2+p_3-2,\,\quad \tilde{u}_M = p_1+p_3-2\,,
}[]
with $ k = p_3-2-i-j+\min(0, \frac{p_{1}-p_3+p_{2}-p_4}{2})$ and 
\begin{equation}
    a_{ijk} = \frac{2}{c} \frac{\sqrt{p_1p_2p_3p_4}}{i!j!k!\,(|\frac{p_{13}+p_{24}}{2}|+k)!\left(\frac{p_{43}+p_{21}}{2}+i\right)!\left(\frac{p_{43}-p_{21}}{2}+j\right)!}\, .
\end{equation}
The reduced Mellin amplitude admits the same expansion in SU$(4)_R$ harmonics as in~\eqref{eq:su4reps}
\eqna{
\overtilde{\CM}_{\{p_i\}}(s,t, \sigma, \tau)&=\sum_{q,p} Y_{qp}(\sigma, \tau) \overtilde{\CM}_{\{p_i\}}\Big|_{[q,p+p_{43},q]}(s,t)\,.
}[]
With the Mellin amplitudes for the superprimary correlators in hand, we now turn to the correlators that will enter our Hamiltonian construction directly. As discussed in Section~\ref{section:overview}, the relevant objects are four-point functions of the Lagrangian operator $\CL_p$. These are the $Q^4$ superdescendants of $\CO_p$ and are themselves conformal primaries with $\Delta=p+2$ and Dynkin labels $[0, p-2,0]$. Their four-point function takes the form
\eqna{
\langle \CL_{p_1}(x_1, y_1) \CL_{p_2} (x_2, y_2)\bar{\CL}_{p_3}(x_3, y_3) \bar{\CL}_{p_4}(x_4, y_4)\rangle &= \mc{P}_{\{p_i+2\},\, \{p_i-2\}} \mc{H}^{\mc{L}} (U,V, \sigma, \tau)\, ,
}[]
\eqna{
\mc{H}^{\mc{L}} (U,V, \sigma, \tau)&=\sum_{q, p} Y_{qp}(\sigma, \tau) \CH^{\CL}\Big|_{[q,p+p_{43},q]}(U,V)\, ,
}[]
with the $p,q$ sum  running over exactly the same representations as in~\eqref{eq:Hrepr}. As anticipated before, it can be shown that this correlation function can be obtained from $\CH^{\CO}$ via the action of an eighth-order differential operator --  see \cite{Drummond_2007, Belitsky:2014zha, Korchemsky:2015ssa} and \cite{Bissi_2023} for more details.
In practice, since we are ultimately interested in anomalous dimensions in specific $R$-symmetry representations, we first project onto a particular harmonic and apply the differential operator sector by sector to obtain $\CH^{\CL}|_{[a,b,a]}$ directly. Explicitly~\cite{Aprile:2018efk}
 
\begin{equation}
    \mc{H}^{\mc{L}}\Big|_{[a,b,a]}(U, V) =  U^{-\frac{p_4 - p_3}{2}}\Delta^{(8)}_{ab} U^{2+\frac{p_4 - p_3}{2}} \mc{H}^{\mc{O}}\Big|_{[a,b,a]}(U, V)\, .
    \label{eq:delta8}
\end{equation}
For a fixed $[a,b,a]$ representation, this differential operator can be written as
\eqna{
    \Delta^{(8)}_{ab} &= -\tfrac{1}{8}\left(\mc{D}_4^{\rho_1,\rho_2} - (\mc{D}_2^{\rho_1,\rho_2})^2 + g_1^{a,b}\,\mc{D}_2^{\rho_1,\rho_2} - g_2^{a,b}\right)\\& \quad\, \times \left(\mc{D}_4^{\rho_1,\rho_2} - (\mc{D}_2^{\rho_1,\rho_2})^2 + g_3^{a,b}\,\mc{D}_2^{\rho_1,\rho_2} - g_4^{a,b}\right)
}[eq:D8ab]
where $\rho_1 = -\frac12p_{12},$ $\rho_2 =\frac12p_{34} $ and the $g_i^{a,b}$ coefficients are given by 
\begin{equation}
\begin{aligned}
g_1^{a,b} &= (b+2a)^2 + 6(b+2a) + 6, \\
g_2^{a,b} &= \tfrac{1}{4}(b+2a)(b+2a+2)(b+2a+4)(b+2a+6), \\
g_3^{a,b} &= (b^2 + 2b - 2), \\
g_4^{a,b} &= \tfrac{1}{4}(b-2)\,b\,(b+2)(b+4).
\end{aligned}
\end{equation}
We have defined
\begin{equation}
    \begin{aligned}
\mc{D}_2^{\rho_1,\rho_2} &= D_+^{\rho_1,\rho_2} + 2\frac{z\bar{z}}{z-\bar{z}}\bigl((1-z)\partial_z - (1-\bar{z})\partial_{\bar{z}}\bigr), \\[4pt]
\mc{D}_4^{\rho_1,\rho_2} &= \left(\frac{z\bar{z}}{z-\bar{z}}\right)^2 D_-^{\rho_1,\rho_2} \left(\frac{z\bar{z}}{z-\bar{z}}\right)^{-2} D_-^{\rho_1,\rho_2},
\end{aligned}
\end{equation}
where $D_{\pm}^{\rho_1,\rho_2} = D^{\rho_1,\rho_2}\pm \bar{D}^{\rho_1,\rho_2}$ and 
\begin{equation}
    D^{\rho_1,\rho_2} = z^2 \partial_z (1-z)\partial_z - (\rho_1 + \rho_2)\, z^2 \partial_z - \rho_1 \rho_2\, z\, .
\end{equation}
The action of $\Delta^{(8)}_{ab}$ can be translated straightforwardly from position space to Mellin space, where the differential operator becomes a difference operator acting on the Mellin amplitude. To make this correspondence manifest, one must first rewrite~\eqref{eq:D8ab} in terms of $U$ and $V$. In this form, each term consists of a monomial in these variables multiplying derivatives $\partial_U^{n_1} \partial_V^{n_2}$ and it maps to a shift of the Mellin variables combined with multiplicative factors of $s$ and $t$.  As an illustration, consider for example
\eqna{
    \partial_U \mc{H}^{\mc{O}} &= \partial_U \left[ \int ds\, dt\, U^{\frac{s}{2}+ \frac{p_3-p_4}{2}} \, V^{\frac{t}{2}- \frac{p_2+p_3}{2}} \tilde{\Gamma}\, \overtilde{\mc{M}}^\CO(s,t)  \right]
    \\
    &= \int ds\, dt\, \left(\frac{s}{2}+ \frac{p_3-p_4}{2} \right) U^{\frac{s}{2}+ \frac{p_3-p_4}{2}-1}  \, V^{\frac{t}{2}- \frac{p_2+p_3}{2}}\tilde{\Gamma}\, \overtilde{\mc{M}}^\CO(s,t)  \\
    &\stackrel{\text{$s$-shift}}{=} \int ds\, dt\, \left(\frac{s+2}{2}+ \frac{p_3-p_4}{2} \right) U^{\frac{s}{2}+ \frac{p_3-p_4}{2}}  \, V^{\frac{t}{2}- \frac{p_2+p_3}{2}}\tilde{\Gamma}_{s \rightarrow s+2}\, \overtilde{\mc{M}}^\CO(s+2,t),
}[]
or equivalently
\begin{equation}
   U \partial_U: \overtilde{\mc{M}}^\CO(s,t) \rightarrow  \left(\frac{s}{2}+ \frac{p_3-p_4}{2} \right)\overtilde{\mc{M}}^\CO(s,t)\, .
\end{equation}
Application of the difference operator obtained in this way to $\overtilde{\CM}^{\CO}$ gives the Mellin amplitude for four $\CL$s, which is related to~\eqref{eq:delta8} by 
\begin{equation}
    \mc{H}^{\mc{L}} = \int ds\, dt\, U^{\frac{s}{2}+ \frac{p_3-p_4}{2}} \, V^{\frac{t}{2}- \frac{p_2+p_3+4}{2}}\, \mc{M}^{\mc{L}}(s,t, \tilde{u}, \sigma, \tau) \tilde{\Gamma}^{\mc{L}}\, ,
    \end{equation}
with $\tilde{\Gamma}^{\mc{L}}(s,t) = \tilde{\Gamma}(s-4, t-4)$. This procedure applies to any representation $[a,b,a]$, but for the spectrum computation of this paper we only restrict to the singlet channel $[0,0,0]$. The resulting amplitudes $\CM^{\CL}$, together with the $\overtilde{\CM}^{\CO}$ they are obtained from, are listed in Appendix~\ref{appendix: results} for all $\langle \CL_{p_1} \CL_{p_2} \bar{\CL}_{p_3} \bar{\CL}_{p_4}  \rangle$ that we used to compute multi-trace operators spectrum; for  $\langle \CL_3 \CL_3 \bar{\CL}_3 \bar{\CL}_3 \rangle$  we list $\CM^{\CL}$ in all SU$(4)_R$ channels, as an illustration of the general case.

Finally, once we have the $\CM^\CL$, we want to write the corresponding position space amplitude $\mc{H}^\CL$ as a linear combination of $D$-functions with coefficients depending on the distances between operators insertions $x_{ij}^2$: 
\eqna{
 \mc{H}^\CL = \sum_k f_k(x_{ij}^2)\, D_{\Delta_1^{(k)}\Delta_2^{(k)}\Delta_3^{(k)}\Delta_4^{(k)}},
 }[eq:dfunc decomp]
 where $f_k(x_{ij}^2)$ is a rational function.
Recall that a $D$-function is defined as a contact term Witten diagram
\begin{equation}
    D_{\Delta_1 \Delta_2\Delta_3\Delta_4}\equiv\int_{\rm AdS} dX \frac{1}{(-2X\cdot P_1)^{\Delta_1}(-2X\cdot P_2)^{\Delta_2}(-2X\cdot P_3)^{\Delta_3}(-2X\cdot P_4)^{\Delta_4}},
    \label{eq: D in embed}
\end{equation}
where $X^A$ and $P_i^A$, with  $A = 1, ..., d+2$, are coordinates in embedding space: $X$ is a coordinate of AdS, while $P$ are coordinates in the boundary \cite{D_Hoker_1999, D_Hoker_1999a}. The embedding space metric is $\eta_{AB}=\begin{pmatrix} 0& -1/2& 0\\
-1/2 & 0&0 \\
0& 0 & 1_{d}
\end{pmatrix}$, and the explicit definition in terms of real coordinates are given in Section~\ref{section:doubletrace}.
Importantly, $D$-function's Mellin amplitude is a constant \cite{Penedones:2010ue}, and in $d=4$ dimensions takes the form
\begin{equation}
    \begin{aligned}
D_{\Delta_1 \Delta_2\Delta_3\Delta_4} &=  \frac{\left(\frac{x_{14}^2}{x_{24}^2}\right)^{\frac{\Delta_{21}}{2}} \left(\frac{x_{14}^2}{x_{13}^2}\right)^{\frac{\Delta_{34}}{2}}}{(x_{12}^2)^{\frac{\Delta_1+\Delta_2}{2}}\,(x_{34}^2)^{\frac{\Delta_3+\Delta_4}{2}}}  \int ds\, dt\, U^{\frac{s}{2}}\, V^{\frac{t}{2} -\frac{(\Delta_2+\Delta_3)}{2}}\, \frac{\pi^2}{2} \\[4pt]
&\quad \times  \frac{\Gamma\!\left(\tfrac{\Delta_1+\Delta_2+\Delta_3+\Delta_4-4}{2}\right)}{\Gamma(\Delta_1)\,\Gamma(\Delta_2)\,\Gamma(\Delta_3)\,\Gamma(\Delta_4)} \, \Gamma\!\left(-\tfrac{s}{2}+\tfrac{\Delta_1+\Delta_2}{2}\right)\\[4pt]
&\quad \times  \Gamma\!\left(-\tfrac{s}{2}+\tfrac{\Delta_3+\Delta_4}{2}\right) \Gamma\!\left(-\tfrac{t}{2}+\tfrac{\Delta_1+\Delta_4}{2}\right) \Gamma\!\left(-\tfrac{t}{2}+\tfrac{\Delta_2+\Delta_3}{2}\right) \\[4pt]
&\quad \times \Gamma\!\left(-\tfrac{-s-t+\sum_{i=1}^{4}\Delta_i}{2}+\tfrac{\Delta_1+\Delta_3}{2}\right) \Gamma\!\left(-\tfrac{-s-t+\sum_{i=1}^{4}\Delta_i}{2}+\tfrac{\Delta_2+\Delta_4}{2}\right).
\end{aligned}
\label{eq: Dfunc}
\end{equation}

As our Mellin amplitude $\CM^\CL$ has a finite number of poles, it is possible to rewrite it as a linear combination of ratios of gamma functions, which can be translated back to position space in terms of $D$-functions using equation (\ref{eq: Dfunc}). For $\CM^\CL_{2222}$ from (\ref{eq: mell2222}) it gives
\eqna{
&\langle \CL_2(x_1) \CL_2 (x_2) \bar{\CL}_2(x_3) \bar{\CL}_2(x_4) \rangle = \left[ \frac{-288 \cdot 24}{c \pi ^2 x_{24}^6} 
 \left(D_{4 3 4 3} x_{2 4}^4-8 x_{3 4}^2 \left(D_{4 3 5 4} x_{2 4}^4+D_{4 2 5 3} x_{2 4}^2+D_{4 1 5 2}\right) \right. \right.\\
 &+ \left. \left. 10 x_{3 4}^4 \left(D_{4 3 6 5} x_{2 4}^4+D_{4 2 6 4} x_{2 4}^2+D_{4 1 6 3}\right)+D_{4 1 4 1} +D_{4 2 4 2} x_{2 4}^2\right) \right] + \left( \left(x_3, \, \Delta_3\right) \leftrightarrow \left(x_4,\, \Delta_4\right) \right).}[eq: H2222]

Finally, we can translate this expression into embedding space using (\ref{eq: D in embed}) and extract Hamiltonian matrix elements as depicted in Fig.~\ref{fig:diagramSchematic}.

\subsection{Interactions extraction}
\label{subsection:interactions}
As we showed in the previous subsection,  we do not need to extract individual interactions
to compute the Hamiltonian matrix elements. Nevertheless, in this subsection we discuss how our method maps onto the conventional language of Witten diagrams. Particularly, we present an alternative to the approach of the previous subsection for deriving the four-point function $\langle \CL_{p_1} \CL_{p_2} \bar{\CL}_{p_3} \bar{\CL}_{p_4}  \rangle$ in terms of $D$-functions from the Mellin amplitude $\CM^\CL$. It is technically more complicated, but provides information about which Witten diagrams were exchanged.

The Mellin amplitude of a four-point function can be decomposed in terms of exchanged operators with twists $\tau_i$ and spins $\ell_i$, and contact terms as 
\eqna{
    \CM_{\Delta_1\Delta_2\Delta_3\Delta_4} = \sum_{\mathrm{ch}\in\{s,t,u\}} \sum_{i}
a^{(\mathrm{ch})}_{\tau_i,\ell_i}\,
\mathcal{M}^{(\mathrm{ch})}_{\tau_i,\ell_i}(s,t)
+ \sum_{j} b_j\, \mathcal{M}_{\mathrm{con},\,j}(s,t)\,,
}[eq: mell decomp]
where $\CM^{\text{(ch)}}_{\tau_i, \ell_i}$ is the Mellin amplitude of the Witten diagram for the exchange of an operator with twist $\tau_i$ and spin $\ell_i$ in the channel (ch), $\CM_{\text{con},j}$ are the Mellin amplitudes of contact diagrams. The coefficients are the corresponding bulk couplings: $a^{s\text{-ch}}_{\tau_i, \ell_i}$ is the product of the two cubic couplings of the exchange diagram, and $b_j$ is the coupling of the quartic vertex. Recall that, without loss of generality, the Mellin amplitude of a $t$-channel exchange Witten diagram is given by \cite{Bissi_2022}
\eqna{
    \CM_{\tau, \ell}^{t\text{-ch}}(s,t) = \sum_{m=0}^{\infty} \frac{\CQ^{t\text{-ch}}_{\tau, \ell,m}(s)}{t-\tau-2m}+R_{\ell-1}
}[eq: mell exch]
where $\CQ^{t\text{-ch}}_{\tau, \ell,m}$ are kinematic polynomials of $s$ of degree $\ell$ known as Mack polynomials \cite{Mack:2009mi, Costa_2012}, and $R_{\ell-1}$ is a degree-$(\ell-1)$ polynomial. 
The $u$-channel diagram is obtained by exchanging $t \leftrightarrow u$ and $3 \leftrightarrow 4$.
A contact diagram with $2L$ contracted derivatives in the quartic vertex is a degree-$L$ polynomial
\eqna{
    \CM_{\text{con, $2L$-der}}(s,t) = P_L(s,t).
}[eq: mell cont]
The Mellin amplitudes $\CM^\CL$ we construct have no polynomial part, therefore all the contact term contributions $\CM_{\text{con, }j}$ must cancel against regular parts of exchanges, $R_{\ell-1}$ such that we can fully decompose them as 
\eqna{
\mathcal M_{\Delta_1\Delta_2\Delta_3\Delta_4}
={}&\sum_{\tau,\ell} a^{t\text{-ch}}_{\tau,\ell}\, \sum_{m=0}^{\infty}
\frac{\mathcal Q^{\Delta_1\Delta_4\Delta_2\Delta_3}_{\tau,\ell,m}(s-\Delta_1-\Delta_3)}{t-\tau-2m}\\
&+\sum_{\tau',\ell'}a^{u\text{-ch}}_{\tau',\ell'}\,\sum_{m=0}^{\infty}
\frac{\mathcal Q^{\Delta_1\Delta_3\Delta_2\Delta_4}_{\tau',\ell',m}(s-\Delta_1-\Delta_4)}{-s-t+\sum_{i=1}^4\Delta_i-\tau'-2m}\,,
}[eq: mack]
where sum over $\tau, \ell$ runs over operators exchanged in $t$-channel, and sum over $\tau', \ell'$ runs over operators exchanged in $u$-channel, and there are no $s$-channel exchanges because of $U(1)_Y$ charge conservation. For the Mack polynomials in $d=4$ dimensions we use~\cite{Fardelli:2023fyq} 
\begin{align}\nonumber
\mathcal Q^{\Delta_1\Delta_2\Delta_3\Delta_4}_{\tau,\ell,m}(s)
&={}\frac{2(-1)^{\ell}\,(\tau+\ell-1)_\ell\,\Gamma(\tau+2\ell)}
{\Gamma\big(\tfrac{\tau+2\ell+\Delta_{12}}{2}\big)\Gamma\big(\tfrac{\tau+2\ell-\Delta_{12}}{2}\big)\Gamma\big(\tfrac{\tau+2\ell+\Delta_{34}}{2}\big)\Gamma\big(\tfrac{\tau+2\ell-\Delta_{34}}{2}\big)}\\
\nonumber 
&\times\frac{1}{m!\,(\tau+\ell-1)_m\,\Gamma\big(\tfrac{\Delta_1+\Delta_2-\tau}{2}-m\big)\,\Gamma\big(\tfrac{\Delta_3+\Delta_4-\tau}{2}-m\big)}\\ \nonumber
&\times\sum_{k=0}^{\ell}\sum_{n=0}^{\ell-k}\Bigg[\ell!\,\Gamma(d+\ell-2)\,(-m)_k\,(-1)^{k+n-\ell+1}\\
\nonumber
&\times\Gamma(\ell+\tau-1)\,(\ell+\tau-1)_n\Big(m+\frac{s+\tau}{2}\Big)_n\\
\label{eq:mackpoly}
&\times\Gamma\Big(\frac12\big(d+2k+2n-\Delta_{12}+\Delta_{34}-2\big)\Big)\\
\nonumber
&\times\Big(k+n+\frac\tau2-\frac{\Delta_{12}}{2}\Big)_{\ell-k-n}\Big(k+n+\frac{\Delta_{34}}{2}+\frac\tau2\Big)_{\ell-k-n}\\\nonumber
&\times{}_4F_3\left(\begin{matrix}-k,\ -d-n-\ell+3,\ -\frac d2+\frac{\Delta_{12}}{2}+\frac\tau2+1,\ -\frac d2+\frac\tau2-\frac{\Delta_{34}}{2}+1\\[2pt]
-\frac d2-\ell+2,\ -d+\tau+2,\ -\frac d2-k-n+\frac{\Delta_{12}}{2}-\frac{\Delta_{34}}{2}+2\end{matrix};1\right)\Bigg]\\
\nonumber
&\times\Big[\Gamma(d-2)\,\Gamma(k+1)\,\Gamma(n+1)\,(d-2)_\ell\,\Gamma(2\ell+\tau-1)\,\Gamma(\ell-k-n+1) \\
\nonumber
&\times\Gamma\Big(\frac12\big(d+2n-\Delta_{12}+\Delta_{34}-2\big)\Big)\Big]^{-1}.
\end{align}
So by matching all the poles of our amplitudes $\CM^\CL = \CM_{\Delta_1\Delta_2 \Delta_3 \Delta_4}$ to~(\ref{eq: mack}), we extract coefficients $a^{\rm ch}_{\tau, \ell}$, which are the products of OPE-coefficients of the exchanged operator, e.g. $a^{t\text{-ch}}_{\tau,\ell} \propto c_{13\CO}c_{\CO 24}$ for an operator $\CO$ with twist $\tau$ and spin $\ell$ exchanged in $t$-channel. These OPE-coefficients translate into couplings of the Hamiltonian as described in \cite{Costa_2014,Fardelli:2024heb}. 

Then we can recover the contact terms together with their couplings $b_j$, as the left over polynomial part 
\eqna{
\sum_{j} b_j\, \mathcal{M}_{\mathrm{con},\,j}(s,t) = - \sum_{\mathrm{ch}\in\{s,t,u\}} \sum_{i}
a^{(\mathrm{ch})}_{\tau_i,\ell_i}\, R_{\ell_i-1},
}[]
where $R_{\ell_i-1}$ are from~(\ref{eq: mell exch}).

To illustrate our method, let us explicitly apply it to the simplest example of $\langle \CL_2\CL_2\bar{\CL_2} \bar{\CL_2}\rangle$ in~(\ref{eq: mell2222}). By plugging $\tau = \tau' = 2$ and $\ell = \ell' = 2$ in (\ref{eq: mack}) we can check that it corresponds to a graviton exchanged in $t$- and $u$-channels. Then from \cite{Penedones:2010ue} we know that graviton exchange Witten diagram with external fields $\Delta_1 = ... = \Delta_4 = 4$ in terms of $D$-functions is
\eqna{
\begin{tikzpicture}[scale=0.55, baseline={([yshift=-0.5ex]current bounding box.center)}]
  % AdS boundary
  \draw[thick] (0,0) circle (1.5);
  % boundary points
  \coordinate (O1) at (135:1.5);
  \coordinate (O2) at (-135:1.5);
  \coordinate (O3) at (45:1.5);
  \coordinate (O4) at (-45:1.5);
  % bulk vertices
  \coordinate (VT) at (0, 0.55);
  \coordinate (VB) at (0,-0.55);
  % matter lines: (13) top, (24) bottom
  \draw[thick] (O1) -- (VT) -- (O3);
  \draw[thick] (O2) -- (VB) -- (O4);
  % graviton exchange between them
  \draw[thick, decorate, decoration={snake, amplitude=1pt, segment length=4pt}]
    (VT) -- (VB);
  \fill (VT) circle (1pt);
  \fill (VB) circle (1pt);
  \fill (O1) circle (1pt) node[above left]  {\scriptsize $\Delta_1$};
  \fill (O2) circle (1pt) node[below left]  {\scriptsize $\Delta_2$};
  \fill (O3) circle (1pt) node[above right] {\scriptsize $\Delta_4$};
  \fill (O4) circle (1pt) node[below right] {\scriptsize $\Delta_3$};
\end{tikzpicture}
=& \; \frac{-64}{3\pi^2 x_{1 4}^6} \left(-2 x_{1 2}^2 \left(-2 x_{1 3}^2 \left(D_{5 5 5 3} x_{1 4}^4+D_{4 5 5 2} x_{1 4}^2+D_{3 5 5 1}\right) \right. \right. \\
&+x_{1 4}^2 \left. \left(D_{4 5 4 3} x_{1 4}^2+D_{3 5 4 2}\right)+D_{2 5 4 1}\right)+x_{1 4}^2 \left(D_{3 4 4 3} x_{1 4}^2+D_{2 4 4 2}\right) \\
&- \left. 2 x_{1 3}^2 \left(D_{4 4 5 3} x_{1 4}^4+D_{3 4 5 2} x_{1 4}^2+D_{2 4 5 1}\right)+D_{1 4 4 1}\right) 
}[]

The next step is to extract information about possible contact terms. From (\ref{eq: Dfunc}) the corresponding Mellin amplitude is 
\eqna{
\CM^{t\text{-ch}}_{\tau = 2, \ell = 2} = \frac{1}{27} \left(\frac{8 (s-6)^2}{4-t}+\frac{(s-4) (s-6)}{6-t}+\frac{6 (s-14) s+296}{2-t}+5(16-3 s)\right).
}[]
In order for the  regular parts to cancel in the full amplitude, we need to add an additional contact term
\eqna{\CM_{\text{ cont, 2-der}} \propto\left(16 -3 s\right)\, ,}
[]
or, in terms of $D$-functions $ \propto \left(D_{4444}-2 D_{4455} x_{34}^2\right)$.
Then by decomposing (\ref{eq: mell2222}) using (\ref{eq: mell decomp})  
\eqna{
\CM^\CL_{2222} = \lambda_1 \left(\CM^{t\text{-ch}}_{\tau = 2, \ell = 2} + \CM^{u\text{-ch}}_{\tau = 2, \ell = 2} \right) + \lambda_0 \CM_{\text{ cont, 2-der}}
}[eq: M2222 exch]
we extract couplings $\lambda_1 = -\frac{648}{c} $ and $\lambda_0 = -\frac{10}{27} \lambda_1 = \frac{240}{c}$, which means that the Hamiltonian in this sector is given by
\begin{equation}
    \CH\Big|_{[\CL_2 \CL_2]_{n,\ell} \rightarrow [\bar{\CL}_2 \bar{\CL}_2]_{n,\ell}}= - \frac12 \kappa\, h_{\mu\nu}T^{\mu\nu}
+ \lambda\,\kappa^2\,L_2 L_2^\dagger\;\partial_\mu L_2\,\partial^\mu L_2^\dagger
\end{equation}
with $\lambda = 2$ and $\kappa^2 = \frac{\pi^2}{c}$, where $h$ and $T$ are normalized as in \cite{Fardelli:2024heb} and bulk field $L_2$ is defined in (\ref{eq: modes}).

As a consistency check, this reproduces the result of the direct approach of Section~\ref{subsection: 4pt-func}: substituting the Mellin amplitudes of the exchange and contact diagrams in (\ref{eq: M2222 exch}) by their $D$-function representations gives (\ref{eq: H2222}). Hence, the same answer arises both as the sum of a graviton exchange and a two-derivative contact term, and from converting the full amplitude into $D$-functions at once, without ever identifying individual diagrams.

\section{Double-trace} \label{section:doubletrace}
As outlined in Section~\ref{section:overview}, the computation of the anomalous dimensions of double-trace operators $[\CL_p \CL_p]_{n, \ell}$ in the singlet of SU$(4)_R$ proceeds in two steps. First,  we construct a basis of conformal primary states as combinations of derivatives acting on each $\CL_p$ component. We then evaluate the Hamiltonian matrix elements in this basis from the corresponding four-point correlator, written in terms of $D$-functions. In this section we carry out this procedure for the leading, subleading, and sub-subleading twists, i.e.  $n=0,1,2$, reproducing the known results in the literature. For $n\geq 1$ operator mixing occurs among all operators with the same free-theory twist $\tau=2p+4+2n$,\footnote{Relative to~\eqref{dtDim} the additional $4$ arises because  $\Delta_{\CL_p}=\Delta_{\CO_p}+2$} so that for each such degenerate subspace we must diagonalize a 
$\left(\frac{\tau}{2}-3\right)\times \left(\frac{\tau}{2}-3\right)$ matrix. Moreover, constructing the full Hamiltonian matrix gives access to the corresponding eigenvectors, whose structure makes the conjectured ten-dimensional symmetry of~\cite{Caron-Huot:2018kta} particularly transparent.

\subsection{How to construct  primaries and Hamiltonian matrix elements}

\subsubsection{Primary State Construction}
We begin by reviewing the construction of double-twist conformal primaries, following~\cite[Appendix C]{Fitzpatrick:2011dm}.
Given two scalar operators $O_1$ and $O_2$, a double-twist conformal primary with twist $\tau=\Delta_1+\Delta_2+2n$ and spin $\ell$\footnote{We restrict to symmetric traceless representations because these are the only ones that can appear in the OPE of two scalars.} is an operator $O=[O_1O_2]_{n, \ell}$  annihilated by the special conformal generator 
\eqna{
[\CK_{\mu}, O] =0\, ,  \qquad 
    [O_1 O_2]_{n, \ell}&=\sum^\prime \sum_{k=0}^\ell a_{k, \ell-k}^{ (u_1, u_2)}  \CP_{\alpha_1} \cdots \CP_{\alpha_k} \CP_{\mu_1}\cdots \CP_{\mu_m} \left(\CP^2\right)^{u_1} O_1 \times \\
&\qquad\, \times \CP_{\alpha_{k+1}}\cdots \CP_{\alpha_\ell} \CP^{\mu_1}\cdots \CP^{\mu_m} \left(\CP^2\right)^{u_2} O_2\, ,
}[primarystates]
where $\CP_\mu$ is the generator of translation and $\sum^\prime$ is a sum over $u_1+u_2+m=n$.
As shown in~\cite{Fitzpatrick:2011dm}, the coefficients $a_{k, \ell-k}^{ (u_1, u_2)}$ can be rewritten as
\eqna{
a_{k, \ell-k}^{ (u_1, u_2)}&=\frac{(-1)^k}{k!(\ell-k)!\Gamma(\Delta_1+n+u_1-u_2+k)\Gamma(\Delta_2+n+u_2-u_1+\ell-k)}b_{u_1, u_2}\, .
}[dtsb]
No closed-form expression for $b_{u_1, u_2}$ is known for generic $n$, $u_1$, and $u_2$. Instead, the coefficients  can be generated recursively from
\eqna{
b_{u_1, u_2+1}&=\frac{(n-u_1-u_2) \left( \frac{n-u_1-u_2+1}{2}\lsp b_{u_1-1,u_2}-(\Delta_2+n-u_1+u_2+\ell ) b_{u_1,u_2}\right)}{ (u_2+1) ( 2\Delta_2+2 u_2+2-\mathit{d})}\, , \\
b_{u_1+1, u_2}&=\frac{(n-u_1-u_2) \left( \frac{n-u_1-u_2+1}{2}\lsp b_{u_1,u_2-1}-(\Delta_1+n+u_1-u_2+\ell ) b_{u_1,u_2}\right)}{ (u_1+1) ( 2\Delta_1+2 u_1+2-\mathit{d})}\, .
}[bsdoubletrace]
We give explicit expressions for the cases of interest in this paper, namely $\Delta_1=\Delta_2$ and $d=4$, fixing $b_{0,0}=1$ for every $n$
\twoseqn{
&\quad b_{0,1}=b_{1,0}=-\frac{\Delta+\ell+1}{2(\Delta-1)}\, ,  && \quad  \text{for }n=1\, ,
}[]
{
&\begin{cases}
    b_{0,1}=b_{1,0}=-\frac{\Delta+\ell+2}{\Delta-1}\, ,\\
    b_{1,1}=\frac{(\Delta+\ell+2)^2-(\ell+3)}{2 (\Delta -1)^2}\,, \\
    b_{2,0}=b_{0,2}=\frac{(\Delta +\ell +2) (\Delta +\ell +3)}{4 (\Delta -1) \Delta }\, ,\\
\end{cases}  && \quad  \text{for }n=2\, .
}[][]
We will further restrict, without loss of generality, to states in the highest-weight representation. In practice, this amounts to replacing every uncontracted $\CP_{\alpha_i}$ by their $\CP_+=\frac{1}{2}(\CP_{d-1}+i \CP_{d})$ components.

The states in~\eqref{primarystates} are not normalized. To compute their norm we will use the following commutation relations
\begin{align} \label{eq:conformalAlgebra}
\begin{aligned}
&[\CM_{\mu\nu},\CP_\rho]=i(\eta_{\mu\rho}\CP_\nu-\eta_{\nu\rho}\CP_\mu)\, ,&&\quad[\CM_{\mu\nu},\CK_\rho]=i(\eta_{\mu\rho}\CK_\nu-\eta_{\nu\rho}\CK_\mu)\, ,\\
&[\CM_{\mu\nu},\CD]=0\, ,&&\quad[\CP_\mu,\CK_\nu]=-2(\eta_{\mu\nu}\CD+i\CM_{\mu\nu})\, ,\\
&[\CD,\CP_\mu]=\CP_\mu\, ,&&\quad[\CD,\CK_\mu]=-\CK_\mu\, ,
\end{aligned}
\end{align}
together with
\begin{equation}
    (\CP_+)^\dagger=\CK_-\, , \quad (\CP_-)^\dagger=\CK_+\, , \quad(\CP_i)^\dagger=\CK_i\, , \quad  i=1, \cdots, d-2\, .
\end{equation}
In $d=4$, we find for the norm squared 
\eqna{
&\langle [O O]_{n, \ell}| [O O]_{n, \ell}\rangle =\frac{4^{n+1}}{\Gamma(\Delta)^4 \Gamma(\ell+1)^2} \frac{1}{a^{(0)}_{n, \ell}}\, , \\
&a^{(0)}_{n, \ell}=\frac{2 \left((\Delta -1)_n\right){}^2 \left((\Delta )_{n+\ell }\right){}^2}{n! \ell ! (n+2 \Delta -3)_n
   (\ell +2)_n (n+\ell +2 \Delta -2)_n (2 n+\ell +2 \Delta -1)_{\ell }}\, ,
}[]
with $(x)_n=\frac{\Gamma(x+n)}{\Gamma(x)}$ the Pochhammer symbol. Interestingly, we find that these norms coincide with the inverse generalized free-field OPE coefficients, $a^{(0)}_{n, \ell}$.

In the following we always identify $O$ with one of the $\CL_p$ or $\bar{\CL}_p$ operators. The construction described so far is phrased entirely on the CFT side, but it has a simple counterpart in the bulk: each $\CL_p$ is dual to a complex scalar field $L_p$ on AdS$_5$, with $m^2 = \Delta(\Delta - 4)$ and $\Delta=p+2$, which in global coordinates admits the mode expansion~\cite{Fitzpatrick:2010zm}
\eqna{
L_p(x) &= \sum_{n\ell L}e^{iE_{n,\ell}t}\,\phi^{(p)}_{n\ell L}(\rho, \Omega)\, a_{n\ell L} + e^{-iE_{n,\ell}t}\,\phi^{(p)*}_{n\ell L}(\rho, \Omega)\, b^{\dagger}_{n\ell L},\\ E_{n,\ell}&=\Delta+2n+\ell,
}[eq: modes]
where $\ell$ labels the spin of the mode, $L$ the state within the spin-$\ell$ representation, and the wavefunctions are fixed by the free bulk equations of motion~\cite{Fitzpatrick:2010zm}
\eqna{
\phi^{(p)}_{n\ell L} = \frac{1}{N_{\Delta,n,\ell}}\, Y_{\ell,L}(\Omega)\, \sin^\ell\!\rho\, \cos^\Delta\!\rho\; {}_2F_1\!\left(-n,\, \Delta+\ell+n,\, \ell+2,\, \sin^2\rho\right),
}[]
with $N_{\Delta,n,\ell}$ a normalization factor and $Y_{\ell,L}$ the spherical harmonics on S$^3$. The boundary operator is recovered from the bulk field in the limit
\eqna{\CL_p(x) = \lim_{\rho\to\pi/2}\frac{\sqrt{2\pi^2/(p+1)}}{\cos^\Delta\rho} L_p (x),
}[eq: lim phi]
and similarly $\bar{\CL}_p$ from $L_p^\dagger$, so that acting on the vacuum $b^\dagger_{n\ell L}$ ($a^\dagger_{n\ell L}$) creates a single-particle state in the conformal multiplet of $\CL_p$ ($\bar{\CL}_p$), with energy $E_{n,\ell}$. For instance, in terms of the states used above $(\CP_+)^k{\CL}_p(0)\ket{0}\propto b^\dagger_{0 k}\ket{0}$ with $L$ the highest weight. The Fock space is generated by products of these creation operators, so that at infinite $N$ a multi-particle state such as $a^\dagger_{n_1\ell_1L_1}a^\dagger_{n_2\ell_2L_2}\ket{0}$ has energy $E_{n_1,\ell_1}+E_{n_2,\ell_2}$, and the double-twist primaries~\eqref{primarystates} are precisely the linear combinations of two-particle states, at fixed total energy and spin, that are annihilated by $\CK_\mu$.
\subsubsection{Matrix Elements from $D$ Functions}
\label{subsec: matrixelems}
Having constructed an explicit basis of primary states, we now turn to the evaluation of the Hamiltonian matrix elements appearing in~\eqref{eq: H}.
In the Fock space language, substituting the mode expansion~\eqref{eq: modes} into~\eqref{eq: H} gives
\eqna{
H^{[q,p,q]} &= \frac14 \sum_{\{n_i,\ell_i\}} V^{[q,p,q]}_{\rm int}(\ell_1,n_1, \ell_2, n_2; \ell_3, n_3, \ell_4, n_4)\, b^{\dagger}_{n_1 \ell_1}b^{\dagger}_{n_2 \ell_2}a_{n_3 \ell_3}a_{n_4 \ell_4} + \ldots\,,
}[eq:Hfock]
where the dots stand for the analogous terms involving $b$ and $a^\dagger$, and the coefficients $V^{[q,p,q]}_{\rm int}$ are what we extract from the four-point functions.
As anticipated in Section~\ref{section:overview}, however, we never need to derive $V^{[q,p,q]}_{\rm int}$ from a bulk Lagrangian: its matrix elements between the primary states constructed above can be read off directly from the four-point functions of Section~\ref{section:construction}.
Since any four-point function can be written as a linear combination of $D$-functions, it is sufficient to consider a generic contribution of the form
\eqna{
\prod_{1\leq i<j \leq 4}(-2 P_i \cdot P_j)^{a_{ij}} D_{\Delta_1^{(k)}\Delta_2^{(k)}\Delta_3^{(k)}\Delta_4^{(k)}}
}[genericEl]
where $P^A$ are embedding space coordinates satisfying  $-2 P_i\cdot P_j=x_{ij}^2$. Conformal invariance relates  $\Delta_i^{(k)}$ and $a_{ij}$ via
\eqna{
\Delta_{i}^{(k)}-\sum_{j\neq i} a_{ij}&=\Delta\, , \quad \forall i\,,
}[]
with all external operators taken to be identical scalars of dimension $\Delta$.
The advantage of the embedding-space formalism is that the action of the translation generators appearing in the primary states reduces to ordinary derivatives with respect to the boundary coordinates $P_i^A$. Consequently, the matrix element associated with any monomial in the expansion~\eqref{primarystates} can be extracted directly by differentiating the expression above. In practice the computation proceeds in three steps:
We first evaluate the contracted derivatives associated with $\CP_{\mu_1}$ and $\CP^2$ acting on~\eqref{genericEl}. We then act with the remaining $\CP_+$ derivatives and simplify the result by sending the insertion points $x_1,x_2\to\infty$ and $x_3,x_4\to 0$. These two operations can actually be performed simultaneously using a clever choice of  coordinates, we introduce in~\eqref{Pi0Infty}. Finally, we integrate the resulting expression over a spatial slice at fixed global time.

As an illustration, consider the matrix element between the out-state $\langle \CP_\mu \CP_+ O\,\CP^\mu \CP_+ O|$ and the in-state $|\CP^2 O\,(\CP_+)^2 O\rangle$. Both states have twist 4 and spin 2, and this matrix element  would appear when computing the anomalous dimension for $[ O O]_{n=1,\ell=2}$. Starting from a four-point function of the form in~\eqref{genericEl}, then\footnote{We assign for convenience points 1 and 2 to the first and second operator in the out-state, and points 3 and 4 to the operators in the in-state. An appropriate
combinatorial factor, counting the inequivalent assignments of operators to points,
must also be included.}
\begin{equation} \label{eqn:Dexpand}
\begin{aligned}
    &\langle \CP_\mu \CP_+O(P_1)\,\CP^\mu \CP_+ O(P_2)|H|\CP^2 O(P_3)\,(\CP_+)^2 O (P_4)\rangle=\\
    &\frac{\partial}{\partial P_{1,\mu}}\frac{\partial}{\partial P_{1,+}}\frac{\partial}{\partial P_{2}^\mu}\frac{\partial}{\partial P_{2,+}}\frac{\partial}{\partial P_{3,\nu}}\frac{\partial}{\partial P_{3}^\nu}\frac{\partial^2}{\partial P_{4,+}^2}\prod_{1\leq i<j \leq 4}(-2 P_i \cdot P_j)^{a_{ij}} D_{\Delta_1^{(k)}\Delta_2^{(k)}\Delta_3^{(k)}\Delta_4^{(k)}}\,.
\end{aligned}
\end{equation}
Here $\mu$ runs over the $d$ spacetime dimensions. {
Since we are working in embedding space, a
contraction of two such derivatives is defined as~\cite{Costa:2011mg}
\begin{equation}
\begin{cases}
    \frac{\partial}{\partial P_{i,\mu}}\frac{\partial}{\partial P_{j}^\mu}\equiv K^{AB}\frac{\partial}{\partial P_{i}^A}\frac{\partial}{\partial P_{j}^B} &\quad  \text{for}\quad  i\neq j\\
        \frac{\partial}{\partial P_{i,\mu}}\frac{\partial}{\partial P_{i}^\mu}\equiv K^{AB}\frac{\partial}{\partial P_{i}^A}\frac{\partial}{\partial P_{i}^B}-d\,\frac{\bar P_i^{A}}{P_i\cdot\bar P_i}\frac{\partial}{\partial P_i^{A}} &\quad  \text{for}\quad  i= j\\
    \end{cases},
\end{equation}
where 
\begin{equation}\label{eqn:kab}
    K^{AB}\equiv \eta^{AB}-\frac{P_j^A\Pb^B_i}{P_j \cdot \Pb_i}-\frac{P_i^B\Pb^A_j}{P_i\cdot \Pb_j}+\frac{\Pb^A_i\Pb^B_j\, P_i\cdot P_j}{P_i\cdot \Pb_j\lsp P_j\cdot \overbar{P}_i}\, ,
\end{equation}}
where we have introduced the auxiliary vector $\Pb$ and additional prefactors $1/(P_i\cdot \Pb_i)$  to ensure that all terms have the same homogeneity in $P_i$ and $P_j$.

As an example, acting on~\eqref{genericEl} with
$a_{ij}=0$,
\begin{align} \nonumber
&\frac{\partial}{\partial P_{1}}\cdot \frac{\partial}{\partial P_{2}}\!\left(\frac{\partial}{\partial P_{3}}\right)^2\!D_{\Delta\Delta\Delta\Delta}=\!\int \frac{16\Delta^3 \left(\frac{\Delta+1}{-2 X\cdot P_3 }-(\Delta-1)\frac{ X\cdot \Pb_3}{P_3\cdot \Pb_3 }\right)}{(-2 X\cdot P_1)^{\Delta+1}(-2 X\cdot P_2)^{\Delta+1}(-2 X\cdot P_3)^{\Delta+1}(-2 X\cdot P_4)^{\Delta}}\\ \label{eq:exampleDb}
&\qquad \qquad\, \times \left( 1+\frac{X\cdot P_1 \lsp X\cdot \Pb_2}{P_1\cdot \Pb_2}+\frac{X\cdot P_2 \lsp X\cdot \Pb_1}{P_2\cdot \Pb_1}-\frac{X\cdot \Pb_1 \lsp X\cdot \Pb_2\lsp P_1\cdot P_2}{P_1\cdot \Pb_2\lsp P_2\cdot \Pb_1}\right)\,dX\,,
\end{align}
where we have used $X\cdot X=-1$. We now take the remaining $\partial_{P_+}$ derivatives and send points $3,\,4 \to 0$ and, after a conformal inversion, points  $1, \, 2\to \infty$. This is achieved by the following coordinate choice:
\twoseqn{
P_i^A(0)&=\left( 1,0,\vec{0}_{d-2}, \frac{\zb_i}{2},- \frac{\zb_i}{2i}\right)\, , \qquad \Pb_i^A(0)=(0,2, \vec{0}_{d})\,, &&\qquad \text{for }i=3,4\, ,
}[]
{
P_i^A(\infty)&=\left( 0,1,\vec{0}_{d-2}, \frac{z_i}{2},\frac{z_i}{2i}\right)\, , \qquad \, \,  \Pb_i^A(\infty)=(2,0, \vec{0}_{d})\,, &&\qquad \text{for }i=1,2\, .
}[][Pi0Infty]
Finally the bulk-point $X$ in global coordinates, specializing to $d=4$ for concreteness,  reads
\eqna{
X^A=\tan\rho\left(\frac{e^{i t}}{\sin\rho},\frac{e^{-i t}}{\sin\rho}, \cos\theta,\sin\theta\cos\psi,\sin\theta\sin\psi\cos\varphi,\sin\theta\sin\psi\sin\varphi\right)
}[]
with $ 0\leq \rho\leq \frac{\pi}{2}$, $0\leq \theta, \psi \leq \pi$ and $0\leq \varphi\leq 2\pi$. With these definitions
\eqna{
-2P_i(0)\cdot P_j(\infty)&=1-\bar{z}_i z_j\,,\\
    -2X\cdot P_i(0)&=e^{-it}\sec\rho-\bar{z}_i\tan\rho\,\Omega_+\, ,\\
    -2X\cdot P_i(\infty)&=e^{it}\sec\rho-z_i\tan\rho\,\Omega_-\,,
}[subs]
where $\Omega_\pm\equiv\sin\theta\sin\psi\,e^{\pm i\varphi}$. The $\partial_{P_i^+}$ derivatives then act simply as derivatives with respect to $z_i$ and $\zb_i$, which we subsequently set to zero. The Hamiltonian matrix element is finally obtained by integrating over the spatial slice at fixed global time with measure
\begin{equation}
    \frac{dX}{dt} = \frac{\sin^3\rho}{\cos^5\rho}d\rho\, d\Omega.
\end{equation}
All the resulting integrals have a factorized form and can be easily evaluated by means of the following identities:
\begin{equation}
    \int^{\pi/2}_0 d\rho \sin^a\rho \cos^b\rho=\frac{\Gamma\mleft(\frac{a+1}{2}\mright)\Gamma\mleft(\frac{b+1}{2}\mright)}{2\Gamma\mleft(\frac{a+b+2}{2}\mright)}\, , \qquad \int d\Omega\, \Omega_+^a\Omega_-^b=\delta_{ab}\frac{2\pi^2}{a+1}\, .
\end{equation}
For our specific example, we obtain
\eqna{
\langle \CP_\mu \CP_+O\,\CP^\mu \CP_+O|H|\CP^2 O\,(\CP_+)^2O\rangle &=\int \frac{dX}{dt}\left(\partial_{z_1}\partial_{z_2}\partial^2_{\zb_4}F_{\Delta}(z_i, \zb_i)\right)_{z_i, \zb_i=0}\\
&=\frac{16 \pi ^2 \Delta ^3 (\Delta +1)^2}{(2 \Delta -1) (2 \Delta +1) (2 \Delta +3)}\, , 
}[]
where $F_{\Delta}(z_i, \zb_i)$ is the integrand in~\eqref{eq:exampleDb} after substituting~\eqref{subs}.

 \subsubsection{Fixing normalization}
One last ingredient left is the normalization of the external states when extracting the Mellin amplitude $\CM^{\CL}$ from the corresponding $\overtilde{\CM}^{\CO}$. To avoid keeping track of different normalization in the definition of the superdescendant Mellin amplitudes projected into the singlet representation, we rescale the final four-point function 
\eqna{
\MLs{p_1p_1p_2p_2}{0}{0}{0}\to \frac{\MLs{p_1p_1p_2p_2}{0}{0}{0}}{N_{p_1} N_{p_2}}
}[]
such that the contribution from the stress-tensor is canonically normalized~\cite{Dolan:2000ut}, i.e. 
\eqna{
\frac{\MLs{p p p p}{0}{0}{0}}{N_{p}^2}\Big|_{T_{\mu\nu}} \equiv \frac{\Delta^2 d^2}{C_T (d-1)^2} \sum_{m=0}^{p}\frac{\CQ_{2,2, m}^{\Delta \Delta \Delta \Delta}(s-2(p+2))}{t-(2+2m)}\, ,
}[]
with $C_T=160 c$, $\Delta = p+2$. So for the four-point function we are interested in
\eqna{
N_2=\sqrt{288}\, , \qquad  N_3=\sqrt{1728}\, , \qquad N_4=\sqrt{5760}\, .
}[]

\subsection{Summary of Results}
Having established a procedure for constructing the conformal primary states and computing the corresponding Hamiltonian matrix elements from four-point functions, we now apply it to determine the tree-level supergravity anomalous dimensions of the leading-, subleading-, and sub-subleading-twist double-trace operators in the singlet sector starting from the correlators obtained in Section~\ref{section:construction}. 

At leading twist, $\tau=8$, only the operator $[\CL_2\CL_2]_{0,\ell}$ contributes. Consequently, the Hamiltonian consists of a single matrix element, equal to the anomalous dimension of the operator. Since the descendants $\CL_p$ and the superprimaries $\CO_p$ belong to the same supermultiplet, this is also the anomalous dimension of $[ \CO_2\CO_2]_{0,\ell}$,
\begin{equation}
\gamma_{0,\ell}=
-\frac{24}{c(\ell+1)(\ell+6)}.
\end{equation}

At the next twist, $\tau=10$, two double-trace operators become degenerate in the free theory, 
$[\CL_2\CL_2]_{1,\ell}$ and $ [\CL_3\CL_3]_{0,\ell}$, 
so the Hamiltonian becomes a $2\times2$ mixing matrix. Its entries are determined from the correlators $\langle \CL_{p_1}\CL_{p_1}\bar{\CL}_{p_2}\bar{\CL}_{p_2}\rangle$ with $(p_1,p_2)=(2,2),(2,3),(3,3)$
leading to
\eqna{
\begin{pNiceMatrix}[first-row, first-col, cell-space-top-limit=6pt, 
                    cell-space-bottom-limit=6pt]
   & [\CL_2\CL_2]_{1, \ell} & [\CL_3\CL_3]_{0, \ell} \\
[\bar{\CL}_2\bar{\CL}_2]_{1, \ell}\,\, &  -\frac{120}{c (\ell +1) (\ell +8)} & -\frac{720}{c (\ell +1)
   \sqrt{(\ell +2) (\ell +7)} (\ell +8)} \\
[\bar{\CL}_3\bar{\CL}_3]_{0, \ell}\,\,  & -\frac{720}{c (\ell +1) \sqrt{(\ell +2) (\ell +7)} (\ell +8)} &
   -\frac{120 \left(\ell ^2+9 \ell +44\right)}{c (\ell +1) (\ell +2)
   (\ell +7) (\ell +8)} \\
\end{pNiceMatrix}\equiv \Gamma_{1,\ell}\, .
}[eq: sublead] 
The corresponding eigenvalues are
\eqna{
\gamma_{1, \ell}=
    \left\{-\frac{120}{c (\ell +1) (\ell +2)},-\frac{120}{c (\ell +7) (\ell +8)}\right\}\,.
}[eq:subvals]
Finally for $n=2$, three-operators are degenerate and the Hamiltonian matrix can be extracted from all correlators involving pairs of $\CL_2\, , \CL_3\, , \CL_4$ 
\eqna{
\begin{pNiceMatrix}[first-row, first-col, cell-space-top-limit=6pt, 
                    cell-space-bottom-limit=6pt]
   & [\CL_2\CL_2]_{2, \ell} & [\CL_3\CL_3]_{1, \ell} &[\CL_4\CL_4]_{0, \ell} \\
[\bar{\CL}_2\bar{\CL}_2]_{2, \ell}\,\,  &  -\frac{360}{c (\ell +1) (\ell +10)} & -\frac{720 \sqrt{21}}{c (\ell
   +1) \sqrt{\ell +3} \sqrt{\ell +8} (\ell +10)} & -\frac{2880
   \sqrt{35}}{c (\ell +1) \sqrt{\ell +2} \sqrt{\ell +3} \sqrt{\ell
   +8} \sqrt{\ell +9} (\ell +10)} \\
[\bar{\CL}_3\bar{\CL}_3]_{1, \ell}\,\,  & \ast & -\frac{360 \left(\ell ^2+11 \ell +94\right)}{c
   (\ell +1) (\ell +3) (\ell +8) (\ell +10)} & -\frac{720 \sqrt{15}
   \left(\ell ^2+11 \ell +66\right)}{c (\ell +1) \sqrt{\ell +2}
   (\ell +3) (\ell +8) \sqrt{\ell +9} (\ell +10)} \\
[\bar{\CL}_4\bar{\CL}_4]_{0, \ell}\,\, & \ast & \ast & -\frac{360
   \left(\ell ^4+22 \ell ^3+219 \ell ^2+1078 \ell +3120\right)}{c
   (\ell +1) (\ell +2) (\ell +3) (\ell +8) (\ell +9) (\ell +10)}  \\
\end{pNiceMatrix}\equiv\Gamma_{2, \ell}\, ,
}[eq: subsublead]
where $\ast$ denotes matrix elements determined by symmetry, $H_{ij}=H_{ji}$. The corresponding eigenvalues are
\begin{equation}
  \gamma_{2, \ell}=  \left\{-\frac{360 (\ell +7)}{c(\ell+1)(\ell+2)(\ell+3)},-\frac{360}{c(\ell +3) (\ell +8)},-\frac{360 (\ell +4)}{c(\ell +8) (\ell +9) (\ell +10)}\right\}\,.
\end{equation}
\subsection{Hidden $10d$ symmetry revisited} \label{sec:hidden10d}
In \cite{Caron-Huot:2018kta}, it was first observed that the tree-level supergravity correlators of four half-BPS operators enjoy a hidden ten-dimensional conformal symmetry.  This symmetry combines the AdS$_5$ and S$^5$ coordinates, so that the correlators of all Kaluza-Klein modes $\CO_p$ are generated by one SO(10,2) invariant single-object. 
In particular, the interacting part of all correlation functions $\CH^\CO_{p_1 p_2 p_3 p_4}$  in (\ref{treelevel}) can be obtained from the one with all $p_i=2$ by simply replacing $4d$ spacetime coordinates with a ten-dimensional generalization obtained as  $x_{ij}^2 \rightarrow x_{ij}^2 + y_{ij}$ in 
\eqna{
 \frac{1}{(x_{12}^2 x_{34}^2)^4} U^2 \CH^{\CO}_{2222}\, ,}[]
which is indeed the same combination appearing in (\ref{eq: LLLL}). The KK correlators $\CH^\CO_{p_1 p_2 p_3 p_4}$ can then be  derived by series expanding the result in $y_{ij}$, collecting all the monomials of degree $p_i-2$ in each $y_i$, and dividing by the appropriate kinematic prefactor \cite{Alday:2019nin}.

Since then, this hidden symmetry has been extensively studied and generalized. Although it is broken beyond tree-level supergravity, it still organizes the leading logarithmic terms at loop level~\cite{Aprile_2020, Huang:2021xws, Drummond_2022} and constrains the structure of stringy corrections~\cite{Aprile_2021, Abl_2021, Drummond_2019, Aprile_2023, Drummond:2020dwr}. It has moreover been used to bootstrap five-point functions~\cite{fernandes2025adstimessmellinbootstraphidden} and it has been explored for correlators involving giant gravitons~\cite{zhou2026hiddengeometricstructureconformal, chen2026giantgravitoncorrelatorsnonmaximal, chen2025giantgravitoncorrelatorsdefect}.  Analogous structures have also been found in other AdS$_{d_1}\times$S$^{d_2}$ backgrounds~\cite{Rastelli_2019, Giusto_2020, huang2025fivepointkaluzakleincorrelatorshidden, Rigatos_2024, Heslop:2023gzr, Drummond:2022dxd, Aprile:2021mvq}.

In this section, we explore how this $10d$ symmetry  organizes the spectrum of double-trace operators $[\CL_p\CL_p]_{n, \ell}$ in the singlet of SU(4)$_R$ in the tree-level supergravity regime. 
In Sec.~\ref{section:overview} we motivated the study of double-trace operators constructed from the superdescendants $\left[ \CL_p \CL_q\right]_{n,\ell}$ with the fact that they acquire the same anomalous dimensions as the superprimaries $\left[ \CO_p \CO_q\right]_{n,\ell}$, but, at the same time, they are computationally easier. 
Importantly, there is another reason why multi-traces constructed from Lagrangians are more convenient.
On the gravity side the $\CL_p$ are the $S^5$ Kaluza-Klein modes of a single ten-dimensional axio-dilaton field $\Phi$, with the lowest component corresponding to $\CL_2$, inheriting its scaling dimension $\Delta = 4$. This is also the dimension of a free scalar in $10d$, making the Lagrangians the natural candidates for studying the hidden conformal symmetry.

In order to show how this symmetry of correlators translates to the space of states, we explicitly construct the SO(10,2) quadratic Casimir $C^{(10,2)}_2$ on the space of double-trace operators in the singlet representation of $R$-symmetry. And we verify that the bulk Hamiltonian, once restricted to any subsector with fixed $4d$ twist, spin and $R$-symmetry representation, commutes with it 
\eqna{
\left[ H \big|_{\tau, \ell \text{  fixed}}, C^{(10,2)}_2 \right] = 0.
}[]
It is a nontrivial statement, as the Hamiltonians (\ref{eq: sublead}) and (\ref{eq: subsublead}) are computed independently. But importantly, the SO(10,2) generators do not commute with $H \big|_{\tau, \ell \text{  fixed}}$.

First, let us define the states where the Casimir acts. 
We work in the sector of double-trace operators $[\CL_p \CL_p]_{n,\ell}$ of fixed $4d$ twist and spin $\ell$ and in the SO$(6)_R$ singlet. We label the sector by its maximal twist index $n$, defined as the index $n$ of the $[\CL_2\CL_2]_{n,\ell}$ double-twist; the other double-twists in the sector are $[\CL_p\CL_p]_{n-(p-2),\ell}$. The sector with twist index $n$ thus contains $n+1$ degenerate operators with $p=2,\ldots,n+2$.

Which $10d$ states give this $4d$ sector with $\Delta = 8+2n+\ell$ and spin $\ell$? The candidates are all  $10d$ primaries $[\Phi \Phi]_{n_{10},L}$ with the same $\Delta$ and their descendants. This is because the dilatation operators coincide in the $10d$ and $4d$ algebras $D^{(10d)}=D^{(4d)}\equiv D \in \mathfrak{so}(4,2) \subset \mathfrak{so}(10,2)$. Indeed, the SO(10,2) generators $J_{\mathfrak{a}\mathfrak{b}}$
in lightcone coordinates take the form
\eqna{
J_{\mathfrak{a}\mathfrak{b}}&=\begin{pmatrix}
0 & D& P^{(10d)}\\
-D& 0& K^{(10d)}\\
-P^{(10d)} & -K^{(10d)} & M^{(10d)}
\end{pmatrix}=\begin{pmatrix}
J_{AB} & J_{Am}\\
J_{mA} & J_{mn}
\end{pmatrix}\, ,\quad \text{with}\\ J_{AB}&=\begin{pmatrix}
0 & D& P_\mu\\
-D& 0& K_\mu\\
-P_\nu & -K_\nu & M_{\mu\nu}
\end{pmatrix},
}[]
where $\mathfrak{a},\mathfrak{b}$ are $12$-dimensional vector indices (of the $\mathrm{Mink}_{10,2}$ embedding space for the SO(10,2) algebra), $A,B$ are $6$-dimensional vector indices (of the $\mathrm{Mink}_{4,2}$ embedding space for the conformal algebra SO(4,2)), and $m,n$ are $6$-dimensional vector indices (of the $\mathrm{Eucl}_6$ embedding space for the SO$(6)_R$ algebra).

Moreover, since $\square_{10d}\Phi = 0$\footnote{A direct consequence of this is that $[\Phi \Phi]_L $ are conserved currents.}, the leading-twist ($n_{10} = 0$) operators exhaust the two-particle sector in $10d$. 
Thus, the $10d$ double-twist operators with dimension $\Delta = 2\Delta_{\Phi} + L = 8 + L$ are given by
\eqna{
[\Phi \Phi]_L=\Phi \dvec{\partial}_{\mathfrak{a}_1}\cdots\dvec{\partial}_{\mathfrak{a}_L}\Phi- \text{traces}\,. }[eq: 10dDT]
 We want to understand how the operator $[\Phi\Phi]_L$ is related to the $(n+1)$ degenerate subsectors spanned by $[\CL_p\CL_p]_{n-(p-2), \ell}$, and in particular how the 10$d$ spin is related to the $4d$ one $\ell$ and to the R-symmetry weight $p$. Any  $[\CL_p, \CL_p]_{n-(p-2), \ell}$ has the same free-theory dimensions $\Delta=8+2n+\ell$, hence $L$ can be at most $\ell+2n$. At the same time we want the operator to have a defined $4d$ spin, so $L$ must be at least $\ell$, which gives
\eqna{
\ell \leq L\leq 2n+\ell\,.
}[]
Finally, as a double-trace operator constructed of identical fields, $L$ takes even values, so $L = \ell, \ell + 2, ... , \ell+2n$. In other words, a $4d$ sector with twist index $n$ and spin $\ell$ descends from the conformal multiplets of $10d$ primary states $[\Phi \Phi]_\ell, ... , [\Phi \Phi]_{\ell+2n}$.\footnote{In practice, for explicit construction of the $[\Phi \Phi]_L$ states this means that $\ell$ of the $\partial_{\mathfrak{a}_i}$ in~\eqref{eq: 10dDT} must be identified with $4d$ spin derivatives, i.e. $\mathfrak{a}_i=A_i$ for $i=1, \cdots, \ell$. The other $2n$ indices (because the dimension is fixed in terms of $n$) have to be identified with $m$
\eqna{
\Phi\dvec{\partial}_{A_1}\cdots\dvec{\partial}_{A_\ell} (\dvec{\partial}_{m} \dvec{\partial}^{m})^r\dvec{\partial}_{m_{2r+1}}\cdots \dvec{\partial}_{m_{2n}} \Phi\, -\text{traces}.
}[eq: 10d ders]
 And because of traceless-ness $0=\partial_{\mathfrak{a}}\partial^{\mathfrak{a}}=\partial_m\partial^m+\square_{4d}$, we can substitute $\partial_m\partial^m=-\square_{4d}$. Since $[\Phi\Phi]_L$ has to be a singlet under SO$(6)_R$, we cannot have any uncontracted indices $m_i$. It means that any $\partial_m$ from $\dvec{\partial}_{m_{2r+1}}\cdots \dvec{\partial}_{m_{2n}}$ acting on the first $\Phi$ has to be contracted with a $\partial_m$ acting on the second $\Phi$.}

The value of the quadratic Casimir on the operator $[\Phi\Phi]_L$ is
\eqna{
C^{(10,2)}_2 [\Phi\Phi]_L &= c_L [\Phi\Phi]_L\, , \\
    c_L = \Delta(\Delta-10) + L(L+8) &= (8+L)(L-2) + L(L+8) = 2(L-1)(L+8)\,.
}[eq: casimir eigenvalues]
Since the allowed spins are $L = \ell, \ell+2, ... , \ell+2n\,$, the $n+1$ eigenvalues of $C^{(10,2)}_2$ on this sector are known immediately. Importantly, since each eigenstate has a different eigenvalue, each SO(10,2) irrep $R_L$ contributes one state to our sector.
We can write down the quadratic Casimir with our choice of components
\eqna{
C^{(10,2)}_2=\frac{1}{2}J_{\mathfrak{a}\mathfrak{b}}J^{\mathfrak{b}\mathfrak{a}} = \frac{1}{2} J_{AB} J^{BA} + \frac{1}{2} J_{mn} J^{nm} + J_{Am} J^{mA}  =C^{(4,2)}_2+C^{(6)}_2+Q\, .
}[eq: casimir]

On the double-trace states, the first two pieces of the split \eqref{eq: casimir} are diagonal and known. The SO(4,2) Casimir, evaluated on the sector (all states have dimension $8+2n+\ell$ and spin $\ell$), is
\begin{equation}
    C^{(4,2)}_2 = (8+2n+\ell)(4+2n+\ell) + \ell(\ell+2) \equiv S(\ell,n)\,,
    \label{eq: conformal casimir}
\end{equation}
while the SO$(6)_R$ two-particle Casimir vanishes, since the double-traces are singlets:
\begin{equation}
    C^{(6)}_2 \Big|_{[0,k,0]}  = k(k+4)\big|_{k=0} = 0.
\end{equation}

For a two-particle operator the mixed generator is one-body, $J_{Am} = J^{(1)}_{Am} + J^{(2)}_{Am}$, where $J^{(1)}_{Am}$ acts on the first $\CL_p$ field in the double-trace and $J^{(2)}_{Am}$ on the second. Therefore
\eqna{
    Q = \left(J^{(1)}_{Am} + J^{(2)}_{Am}\right)^2 = Q^{(1)} + Q^{(2)} + Q_{\rm cross}\,, \quad
    Q^{(s)} = \left(J^{(s)}_{Am}\right)^2\,, \quad
    Q_{\rm cross} = 2 J^{(1)}_{Am} J^{(2)\, mA}\,.
}[eq: casimir Q]
A useful simplification follows from the fact that the generators $J_{Am}$ are $6$-dimensional vectors under the SO$(6)_R$ algebra (Dynkin label $[0,1,0]$), and that $[0,1,0]\otimes[0,k,0] = [0,k-1,0]\oplus [0,k+1,0]\oplus [1,k-1,1]$ contains $[0,p,0]$ only for $p=k\pm1$. Therefore $J^{(1)}_{Am}$ shifts the first factor $\CL^{(1)}_p \to \CL^{(1)}_{p\pm1}$ only, and $J^{(2)}_{Am}$ acts on the second factor in the same way. Since $Q^{(1)}$ and $Q^{(2)}$ act on a single factor, they cannot connect a $[\CL_p\CL_p]$ state to a $[\CL_q\CL_q]$ state with $q\neq p$, and contribute only to the diagonal matrix elements in the double-trace basis. Similarly, $Q_{\rm cross}$ changes both factors, so it has no diagonal part, and its only off-diagonal elements connect $p \leftrightarrow p\pm1$. Therefore $C^{(10,2)}_2$ is a tridiagonal matrix in the $p$-basis. 

The diagonal of $Q$ is
\begin{equation}
    \big\langle [\CL_p\CL_p]_{n,\ell} \big| Q \big| [\CL_p\CL_p]_{n,\ell} \big\rangle = 2\, \big\langle \CL_p \big| Q^{(1)} \big| \CL_p \big\rangle\,,
\end{equation}
and a single particle obeys the same Casimir split \eqref{eq: casimir}, giving
\eqna{
    \big\langle \CL_p \big| Q^{(1)} \big| \CL_p \big\rangle
    = \big\langle \CL_p \big| C^{(10,2)}_2 \big| \CL_p \big\rangle
    - \big\langle \CL_p \big| C^{(4,2)}_2 \big| \CL_p \big\rangle
    - \big\langle \CL_p \big| C^{(6)}_2 \big| \CL_p \big\rangle\,.
}[eq:10dQ1]
Here the one-particle dimension is $\Delta=4$, so 
\eqna{
    \big\langle \CL_p \big| C^{(10,2)}_2 \big| \CL_p \big\rangle &= \Delta(\Delta-10) = -24\,, \\
    \big\langle \CL_p \big| C^{(4,2)}_2 \big| \CL_p \big\rangle &= \Delta_{\CL_p}(\Delta_{\CL_p}-4) = (p+2)(p-2)\,, \\
    \big\langle \CL_p \big| C^{(6)}_2 \big| \CL_p \big\rangle &= (p-2)(p-2+4) = (p+2)(p-2)\,,
}[eq:10dQ2]
hence
\begin{equation}
    \big\langle [\CL_p\CL_p]_{n,\ell} \big| Q \big| [\CL_p\CL_p]_{n,\ell} \big\rangle = 2\left( -24 - 2(p^2-4) \right) = -4(p^2+8)\,.
\end{equation}
The full diagonal of the Casimir on $[\CL_p\CL_p]_{n,\ell}$ is then
\begin{equation}
    \left( C^{(10,2)}_2 \right)_{pp} = S(\ell,n) - 4(p^2+8)\,.
    \label{eq: casimir diagonal}
\end{equation}

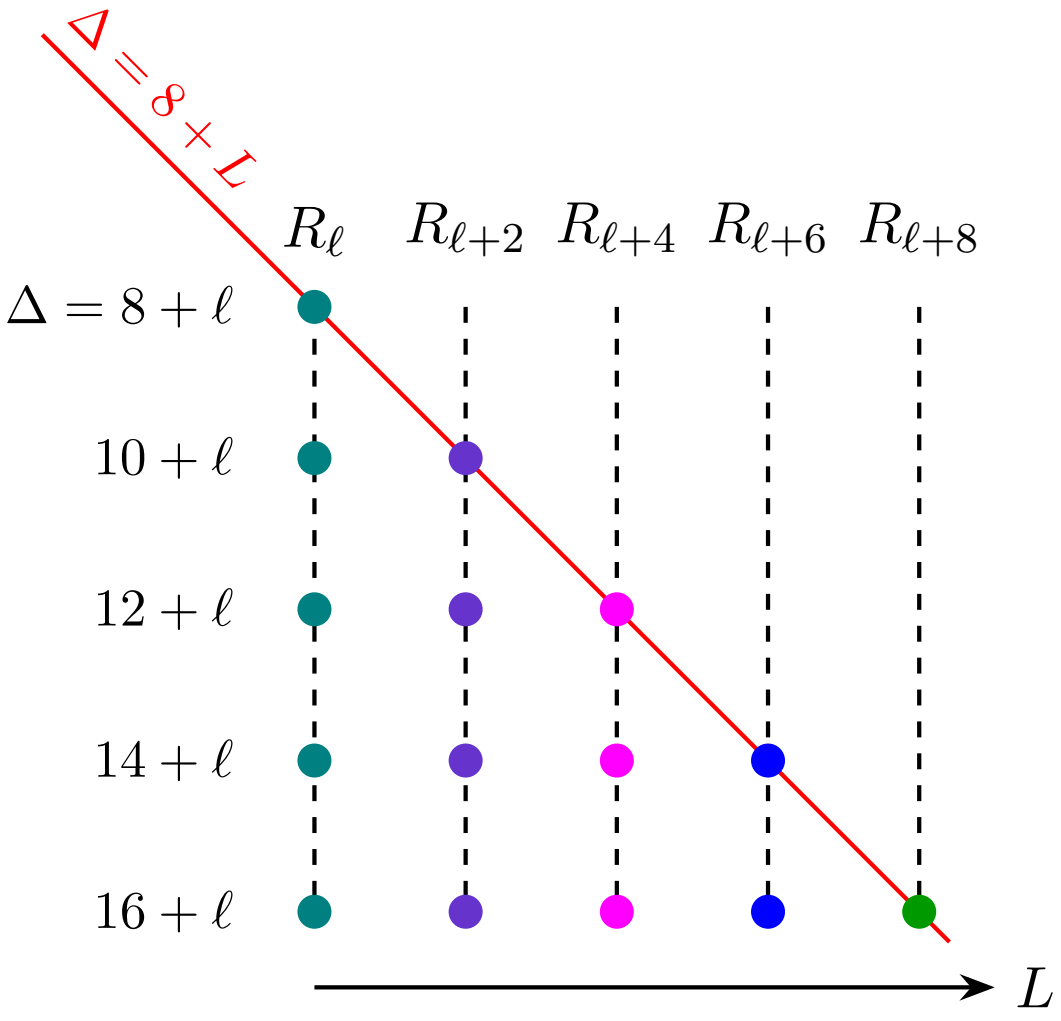
\begin{figure}
    \centering
\begin{tikzpicture}
\node[above=0.2cm] at (0,2) {$R_{\ell}$};
\node[above=0.2cm] at (1,2) {$R_{\ell+2}$};
\node[above=0.2cm] at (2,2) {$R_{\ell+4}$};
\node[above=0.2cm] at (3,2) {$R_{\ell+6}$};
\node[above=0.2cm] at (4,2) {$R_{\ell+8}$};
\node[right=0cm] at (4.5,-2.5) {$L$};
\node[left=0.4cm] at (0,2) {\small $\Delta=8+\ell$};
\node[left=0.4cm] at (0,1) {\small $10+\ell$};
\node[left=0.4cm] at (0,0) {\small $12+\ell$};
\node[left=0.4cm] at (0,-1) {\small $14+\ell$};
\node[left=0.4cm] at (0,-2) {\small $16+\ell$};
\draw[thick, red]
    (-1.8,3.8) --
    node[pos=0.1, above, sloped] {\small $\Delta=8+L$}
    (4.2,-2.2);
    \draw[thick, dashed] (0, 2)--(0, -2);
    \filldraw[teal] (0,2) circle (3pt);
        \filldraw[teal] (0,1) circle (3pt);
            \filldraw[teal] (0,0) circle (3pt);
                \filldraw[teal] (0,-1) circle (3pt);
                    \filldraw[teal] (0,-2) circle (3pt);
\draw[thick, dashed] (1, 2)--(1, -2);
    \filldraw[prple] (1,1) circle (3pt);
        \filldraw[prple] (1,0) circle (3pt);
            \filldraw[prple] (1,-1) circle (3pt);
                \filldraw[prple] (1,-2) circle (3pt);
\draw[thick, dashed] (2, 2)--(2, -2);
        \filldraw[fuschia] (2,0) circle (3pt);
            \filldraw[fuschia] (2,-1) circle (3pt);
                \filldraw[fuschia] (2,-2) circle (3pt);
\draw[thick, dashed] (3, 2)--(3, -2);
            \filldraw[blue] (3,-1) circle (3pt);
                \filldraw[blue] (3,-2) circle (3pt);
\draw[thick, dashed] (4, 2)--(4, -2);
       \filldraw[green!60!black] (4,-2) circle (3pt);
       \draw[thick, -Stealth] (0, -2.5) -- (4.5, -2.5);
\end{tikzpicture}
\caption{Decomposition of the $4d$ double-trace sector into SO(10,2) irreps. Each row is a sector with fixed $n$ consisting of $n+1$ states with $\Delta = 8+2n + \ell$. Each column is an irrep $R_L$ where $L$ denotes the $10d$ spin. The red line crossing the top point in each column corresponds to primary states $\left[ \Phi \Phi \right]_L$. The dots below are its $10d$ descendants, which are still primaries of SO(4,2) and in singlet of SO$(6)_R$. }
\label{fig: 10d}
\end{figure}
Rather than calculating $Q_{\rm cross}$ directly, we use a shortcut: $C^{(10,2)}_2$ is an $(n+1)\times(n+1)$ tridiagonal matrix whose eigenvalues \eqref{eq: casimir eigenvalues} and diagonal entries \eqref{eq: casimir diagonal} are both known,
\eqna{
    C^{(10,2)}_2 =
    \begin{pmatrix}
        \left(C^{(10,2)}_2\right)_{22} & \left(C^{(10,2)}_2\right)_{23} & 0 & \cdots & 0 \\
        \left(C^{(10,2)}_2\right)_{23} & \left(C^{(10,2)}_2\right)_{33} & \left(C^{(10,2)}_2\right)_{34} & \cdots & 0 \\
        0 & \left(C^{(10,2)}_2\right)_{34} & \left(C^{(10,2)}_2\right)_{44} & \cdots & 0 \\
        \vdots & \vdots & \vdots & \ddots & \vdots \\
        0 & 0 & 0 & \cdots & \left(C^{(10,2)}_2\right)_{n+2,n+2}
    \end{pmatrix}\,.
}[eq: C mat]
The off-diagonal matrix elements are then determined by demanding that the characteristic polynomial of this matrix reproduce the characteristic polynomial fixed by the eigenvalues $c_L = 2(L-1)(L+8)$, $L=\ell,\ell+2,\ldots,\ell+2n$. The result is given by 
\eqna{
\left( C^{(10,2)}_2 \right)_{p,p+1}&= -2 \sqrt{\frac{(p-1) (p+2) }{p (p+1)}(n-p+2) (n+p+3) (n-p+\ell +3) (n+p+\ell +4)}\, .
}[eq: casimir2]
At $n = 1$ the eigenvectors of the matrix \eqref{eq: C mat} (the irrep $R_L$) are 
\eqna{
R_{\ell}:&\quad [\CL_3\CL_3]_{0, \ell}+\sqrt{\frac{\ell+2}{\ell+7}}[\CL_2\CL_2]_{1, \ell}\, , \\
R_{\ell+2}:&\quad [\CL_3\CL_3]_{0, \ell}-\sqrt{\frac{\ell+7}{\ell+2}}[\CL_2\CL_2]_{1, \ell}\, , 
}[]
which coincides with the eigenvectors of matrix \eqref{eq: sublead}.
At $n=2$, 
\eqna{
R_{\ell}:&\quad [\CL_4\CL_4]_{0, \ell}+2 \sqrt{\frac{3}{5}}\sqrt{\frac{\ell+2}{\ell+9}}[\CL_3\CL_3]_{1,\ell}+\sqrt{\frac{7}{5}} \sqrt{\frac{(\ell +2) (\ell +3)}{(\ell +8) (\ell +9)}}[\CL_2\CL_2]_{2,\ell}\, , \\
R_{\ell+2}:&\quad [\CL_4\CL_4]_{0, \ell}-\sqrt{\frac{15}{(\ell+2)(\ell+9)}}[\CL_3\CL_3]_{1,\ell}-\sqrt{\frac{5}{7}} \sqrt{\frac{(\ell +3) (\ell +8)}{(\ell +2) (\ell +9)}}[\CL_2\CL_2]_{2,\ell}\, , \\
R_{\ell+4}:&\quad [\CL_4\CL_4]_{0, \ell}-2 \sqrt{\frac{3}{5}}\sqrt{\frac{\ell+9}{\ell+2}}[\CL_3\CL_3]_{1,\ell}+\sqrt{\frac{7}{5}} \sqrt{\frac{(\ell +8) (\ell +9)}{(\ell +2) (\ell +3  )}}[\CL_2\CL_2]_{2,\ell}\, ,
}[]
which diagonalize \eqref{eq: subsublead}. Therefore, we have verified that for each $R_L$ (at fixed $n$) the SO(10,2) Casimir eigenvector corresponds to the same linear combination that we find by diagonalizing the anomalous dimension matrix. 

This picture is also summarized in Figure~\ref{fig: 10d}. A degenerate $4d$ sector with fixed twist index $n$ and spin $\ell$ can be decomposed into the SO(10,2) irreps $R_\ell, ..., R_{\ell+2n}$. By definition, the decomposition is diagonalized by the $10d$ Casimir. What we showed is that the same linear combination diagonalizes the $4d$ dilatation operator at order $1/c$ as well. Conversely, a fixed irrep $R_L$ contributes a single state to each $4d$ sector with $\ell \leq L$ and $n \geq (L-\ell)/2$.

At the same time, reintroducing the dependence on the $4d$ twist and spin, the anomalous dimensions of double-traces can be rewritten in the form 
\eqna{
\gamma = \frac{-(n+1)_4 (n+\ell+2)_4}{c\,(L+1)_6}.
}[eq: anom dim 10d]
This makes it manifest that different states from the same $10d$ irrep $R_L$ obtain different anomalous dimensions,  
so  $SO(10,2)$ is not a  symmetry in the usual sense. 
This fact is going to be important in the triple-trace sector: in fact in Section \ref{sec: 10d triple} we will show that the quadratic Casimir of SO(10,2)  will not commute with the Hamiltonian at order $1/c$ on these states.

\section{Triple-trace} \label{sec:tripletrace}
Now that we have verified our construction against the known results for double-trace operators, we can use it to make predictions in a sector where much less is known, namely that of triple-trace operators. In particular, we compute the anomalous dimensions of the operators $[\CL_{p_1}\CL_{p_2}\CL_{p_3}]_{n,\ell}$ built from three Lagrangians, in the singlet of SU(4)$_R$ and at twist 12 and 14. Unlike in the double-trace case, these operators are not superdescendants of the triple-trace operators $[\CO_{p_1}\CO_{p_2}\CO_{p_3}]_{n, \ell}$ made of superprimaries. Rather, since each $\CL_p$ sits at the top of its own multiplet, they are themselves the top components of long multiplets whose superprimaries are triple-trace operators with U(1)$_Y$ charge 4, with which they are in one-to-one correspondence and share the same anomalous dimension. While these are perhaps not the first triple-trace operators one would think of, they constitute an interesting and so far unexplored part of the spectrum of $\CN=4$ SYM at strong coupling, and one in which the bonus U(1)$_Y$ symmetry turns out to be a great advantage. Indeed, since they carry charge 12, the largest possible value for three particles, these states cannot mix with states made of fewer particles, nor with three-particle states involving other components of the half-BPS multiplets, so that in constructing the Hamiltonian we never have to consider matrix elements outside of this sector.

An important difference with respect to the double-trace case is that, as we review below, the degeneracy of these operators grows with the spin $\ell$ already at leading twist, so that at each spin the anomalous dimensions are obtained by diagonalizing a matrix of increasing size. This is precisely where the Hamiltonian formalism shows its advantage. As already depicted in Fig.~\ref{fig:diagramSchematic}, since at order $1/c$ only two-body interactions contribute, all other terms being suppressed by higher powers of $1/c$, to compute a matrix element between a three-particle in-state and a three-particle out-state we can always take one in-particle and one out-particle to be spectators, simply connected by a free propagator, and reuse the four-point functions computed in the previous sections. Once this matrix is constructed the degeneracy is completely resolved, whereas extracting the same information from correlation functions would require six-point functions and their conformal block decomposition~\cite{kaviraj2023multipointlightconebootstrapdifferential, harris2024combchannellightconebootstrap, Parikh_2020, goncalves2025dissectingsupergravitonsixpointfunction}.

It is important to stress, however, that the presence of a spectator does not imply that the problem factorizes. At fixed spin a three-particle primary cannot simply be written as the product of a single-particle state and a two-particle primary and, as a consequence, the Hamiltonian matrix at spin $\ell$ receives contributions from the double-trace anomalous dimensions of all spins smaller than or equal to $\ell$.

Finally, a new technical challenge arises at subleading twist, where a pair of contracted derivatives $\CP_\mu \cdots \CP^\mu$ can act on the spectator and on one of the interacting particles. We overcome it in the same fashion as in Section~\ref{subsec: matrixelems}, namely by always acting with the derivatives first and integrating only ``scalar'' quantities afterwards, as shown in~\eqref{DiffInsideIntegralSubleadingTripleTwist}. After constructing the states and explaining how to compute the Hamiltonian matrix elements between them, we present our results at leading and subleading twist. Finally, in Section~\ref{sec: 10d triple} together with Appendix~\ref{appendix: 10d} we show that, in contrast with the double-trace sector, the SO(10,2) quadratic Casimir does not commute with the three-particle Hamiltonian. 

\subsection{Construction of the state}
\label{section: triple states}
Triple-trace operators made of $\CL_p$s  can be constructed analogously to the double-trace ones. We can write a generic triple-trace operator with spin $\ell=\sum{k_i}$ and $\tau=\sum \Delta_i+2(u_i+m_i)$ as a linear combination
\eqna{
[O_1 O_2 O_3]&=\sum a_{k_i}^{ (u_i)} \CP_+^{k_1}\CP_{\mu_1}\cdots \CP_{\mu_{m_1}}\CP_{\nu_1}\cdots \CP_{\nu_{m_2}}\left( \CP^2\right)^{u_1}O_1 \, \CP_+^{k_2}\CP^{\mu_1}\cdots \CP^{\mu_{m_1}}\times \\&\times \CP_{\rho_1}\cdots \CP_{\rho_{m_3}}\left( \CP^2\right)^{u_2}O_2 \,\CP_+^{k_3}\CP^{\nu_1}\cdots \CP^{\nu_{m_2}}\CP^{\rho_1}\cdots \CP^{\rho_{m_3}}\left( \CP^2\right)^{u_3}O_3 \, ,
}[]
satisfying
\eqna{
[\CK^\mu, [O_1 O_2 O_3]]=0\, .
}[]
Similarly to the double-trace operators we can use the commutator algebra in~\eqref{eq:conformalAlgebra} to fix the $a_{k_i}^{(u_i)}$ coefficient. In this case, however, there is no longer only one solution and triple-trace operators are in general degenerate for fixed spin and dimension. At leading twist ($u_i=0=m_i$) and for three-different operators $O_i$ the degeneracy is $\ell+1$, which is equivalent to the number of ways to write a triple-trace operator as a double-trace of a double-trace 
\twoseqn{
&\phantom{[]_{\ell-\ell_1}}\, \,  [O_1 O_2 O_3]_{\ell}=\left\lbrace [[O_1O_2]_{\ell_1}O_3]_{\ell-\ell_1}\right\rbrace_{\ell_1=0, 1, \cdots, \ell} 
}[dtdtset]
{
&\begin{aligned}
   [[O_1O_2]_{\ell_1}O_3]_{\ell-\ell_1}&=\!\sum_{k=0}^{\ell-\ell_1} \sum_{k_1=0}^{\ell_1} \sum_{m=0}^k \!\begin{pmatrix}
    k \\
    m
\end{pmatrix}\!s_{k, \ell-\ell_1}(\Delta_1+\Delta_2, \ell_1, \Delta_3,0)\times\\
&\quad\, \times s_{k_1, \ell_1}(\Delta_1, 0, \Delta_2,0) \CP_+^{k_1+m}O_1\, \CP_+^{\ell_1-k_1+k-m}O_2\, \CP_+^{\ell-\ell_1-k}O_3\, , 
\end{aligned}
}[dtdt][ttlt]
where $s_{k, \ell}$ is the generalization of the coefficient appearing in~\eqref{dtsb} for leading twist when the external operator has a spin
\eqna{
s_{k, \ell}(\Delta_1, \ell_1, \Delta_2, \ell_2)=\frac{(-1)^k}{k! (\ell-k)! \Gamma(\Delta_1+k+2\ell_1)\Gamma(\Delta_2+\ell-k+2\ell_2)}\,.
}[]
When some of the $O_i$s are taken to be identical, some of the combinations appearing in~\eqref{dtdt} become linearly dependent. In the case $O_1=O_2$, the independent set corresponds to the one in~\eqref{dtdtset} with $\ell_1$ even, while for all identical operators even more relations exist and the number of leading-twist primaries is even further reduced and it approaches $\ell/6$ for $\ell\to \infty$ --- see~\cite{Fardelli:2024heb, Fardelli:2025eun} for more details.\footnote{For three identical operators the exact count can be obtained from  the coefficient of $q^\ell$ in $1/((1-q^2)(1-q^3))$.} 

Beyond leading twist the construction proceeds in the same way, although we no longer have a closed-form basis analogous to~\eqref{dtdt} and we solve the primary condition explicitly at each spin. 

At leading twist, $\tau=12$, the three-particle states are built from three $\CL_2$'s. At subleading twist, $\tau=14$, there are three candidates: $[\CL_2\CL_2\CL_2]_{1,\ell}$, $[\CL_3\CL_3\CL_2]_{0,\ell}$ and $[\CL_2\CL_2\CL_4]_{0,\ell}$. Since $\CL_2$ is an $R$-symmetry singlet and $[0,0,0]\in[0,p,0]\otimes[0,q,0]$ only for $p=q$, the last one cannot be a singlet, while in the second the two $\CL_3$'s must be contracted into a singlet. This contraction is symmetric in the SO$(6)_R$ indices, so by Bose symmetry the spin $\ell_1$ of the pair in~\eqref{dtdtset} must be even. The singlet sector at $\tau=14$ therefore consists of $[\CL_2\CL_2\CL_2]_{1,\ell}$ and $[[\CL_3\CL_3]_{\ell_1}\CL_2]_{\ell-\ell_1}$ with $\ell_1=0,2,\ldots$.

\subsection{Hamiltonian matrix elements}\label{subsec:TTmatrix}

Having constructed the states, we now explain how to compute the matrix elements of the Hamiltonian between them. As anticipated, at order $1/c$ the Hamiltonian only contains two-body terms, so that when it acts on a three-particle state it acts on one pair at a time, while the third particle is a spectator. In our language, this is the same as multiplying the four-point function of the interacting pair, which we already used in Section~\ref{section:doubletrace}, by the two-point function of the spectator, and then summing over all possible choices of the latter. The advantage of this formulation is that, exactly as in Section~\ref{subsec: matrixelems}, we can always act with the derivatives first and integrate only ``scalar'' quantities afterwards, which becomes essential when a pair of contracted derivatives acts on the spectator and on one of the interacting particles.

{To this end,} we introduce single-particle ``monomial states'', labeled by the non-negative integers $\ket{ u_i, m_i, \ell_i}$, which count the actions of the corresponding momentum generators. In particular, $u_i$ counts the powers of $\CP^2$, $m_i$ labels contractions involving $\CP_{\mu}$ contracting among different constituent states, and $\ell_i$ counts the powers of $\CP_+$. Then a generic Hamiltonian monomial matrix element defined as
\eqna{
H_{u_i, m_i, \ell_i}&=\langle u_1, m_1, \ell_1;u_2, m_2, \ell_2;u_3, m_3, \ell_3|H| u_4, m_4, \ell_4;u_5, m_5, \ell_5;u_6, m_6, \ell_6\rangle
}[]
can be evaluated by assigning a fictitious position to each external state and taking all permutations where one in and one out state are spectators (so they can be replaced by their two-point function) and the rest are evaluated as a four-point function. In formulae
\eqna{
H_{u_i, m_i, \ell_i}&=\int \frac{dX}{dt}\prod_{i=1}^6 \left(\frac{\partial}{\partial P_i}\cdot \frac{\partial}{\partial P_i}\right)^{u_i} \frac{\partial^{\ell_i} }{\partial P_{i,+}^{\ell_i}}\prod_{i\neq j} \left(\frac{\partial}{\partial P_i}\cdot \frac{\partial}{\partial P_j}\right)^{m_i}\Big[\frac{F(P_1,P_2, P_4,P_5)}{(-2P_3\cdot P_6)^\Delta}\\
&\quad\, \qquad +\text{permutations}\Big]\, ,
}[DiffInsideIntegralSubleadingTripleTwist]
where $F(P_i)$ is the four-point function {of the interacting pair, for instance $\langle \bar{\CL}_2 \bar{\CL}_2 \CL_2 \CL_2\rangle$ for three $\CL_2$'s,} appropriately written as a sum over $D$-functions{, $\Delta$ is the dimension of the spectator,} and we use the same simplifications as in the double-trace case by sending the $P_{i=4,5,6}$ to zero and {$P_{i=1,2,3}$} to $\infty$ after a conformal inversion. 

The last ingredient we need is the matrix of the norms of the primaries of Section~\ref{section: triple states}, the Gram matrix, since these states are in general neither normalized nor orthogonal. Given a set of independent primaries $\ket{i}$ at fixed twist and spin, we compute
\eqna{
G_{ij}=\langle i | j\rangle\, , \qquad H_{ij}=\langle i |H| j\rangle\, ,
}[eq:GramDef]
where the latter is obtained by expanding each primary in monomial states and using~\eqref{DiffInsideIntegralSubleadingTripleTwist}, and the anomalous dimensions are then the eigenvalues of
\eqna{
\widetilde{H}=G^{-\frac{1}{2}}\lsp H\lsp G^{-\frac{1}{2}}\, .
}[eq:Htilde]
When the three operators are different, the states~\eqref{dtdt} with different $\ell_1$ are orthogonal to each other, because they contain different conformal multiplets of the pair $O_1O_2$, so that $G$ is diagonal and only the normalization has to be fixed. The same is true when two of the operators are identical, in which case the norm is known in closed form and is given in~\eqref{eq:norm332}. For three identical operators, instead, the symmetrization over the three particles mixes states with different $\ell_1$, and $G$ is a genuine matrix which we compute spin by spin, after selecting a linearly independent subset of~\eqref{dtdtset}. The same holds at subleading twist, where the norms of states containing $\CP^2$ and contracted derivatives are also needed.

\subsection{Leading twist}\label{subsec:TTleading}

\begin{figure}
    \centering
    \includegraphics[width=0.8\linewidth]{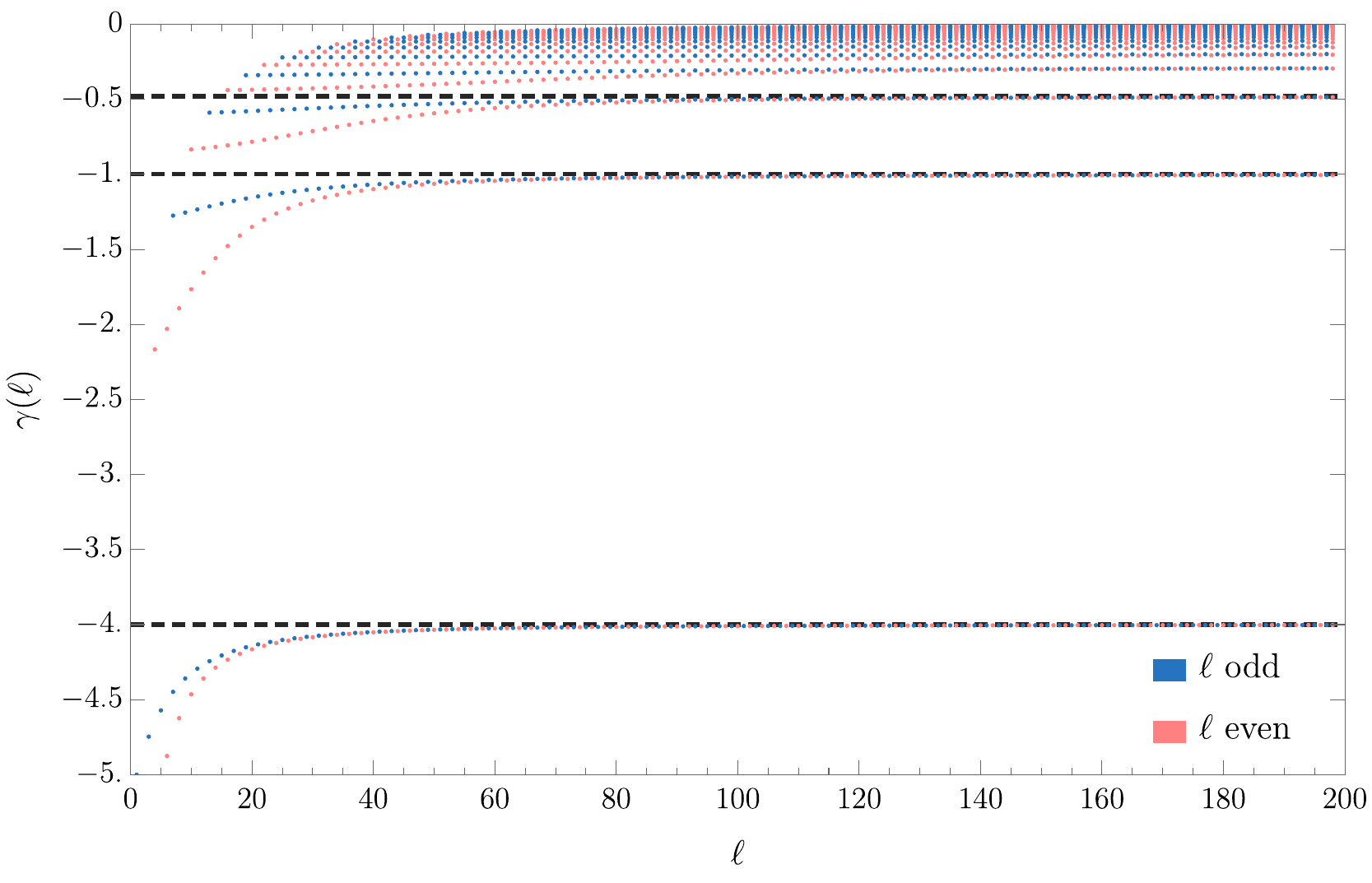}
    \caption{Anomalous dimensions of triple-trace states composed of $[\CL_2 \CL_2\CL_2]_{0,\ell}$ in units $c=1$. The dashed black lines indicate the asymptotic values for the three lowest trajectories, which are given by $\gamma_{[\CL_2 \CL_2]_{0,\ell_1}} = -\frac{24}{(\ell_1+1)(\ell_1+6)}$, with $\ell_1= 0,2,4$. }
    \label{fig:tripletraces}
\end{figure}
At leading twist the only operators we need to consider are $[\CL_2\CL_2\CL_2]_{0,\ell}$, for which we select an independent basis and compute the Gram matrix as explained above. The only four-point function entering the Hamiltonian is $\langle \CL_2\CL_2\bar{\CL}_2\bar{\CL}_2\rangle$ and, since $\CL_2$ is itself a singlet of SU(4)$_R$, there is no need to project onto an $R$-symmetry channel. The resulting anomalous dimensions are shown in Fig.~\ref{fig:tripletraces}. At the lowest spins there is a single state and the anomalous dimensions are still rational numbers.  The first degeneracy appears at $\ell=6$, where the two eigenvalues are the roots of $175\lsp(c\gamma)^2+1307\lsp c\gamma+2010=0$, and from there on the anomalous dimensions are in general irrational.

\begin{figure}
    \centering
    \includegraphics[width=0.7\linewidth]{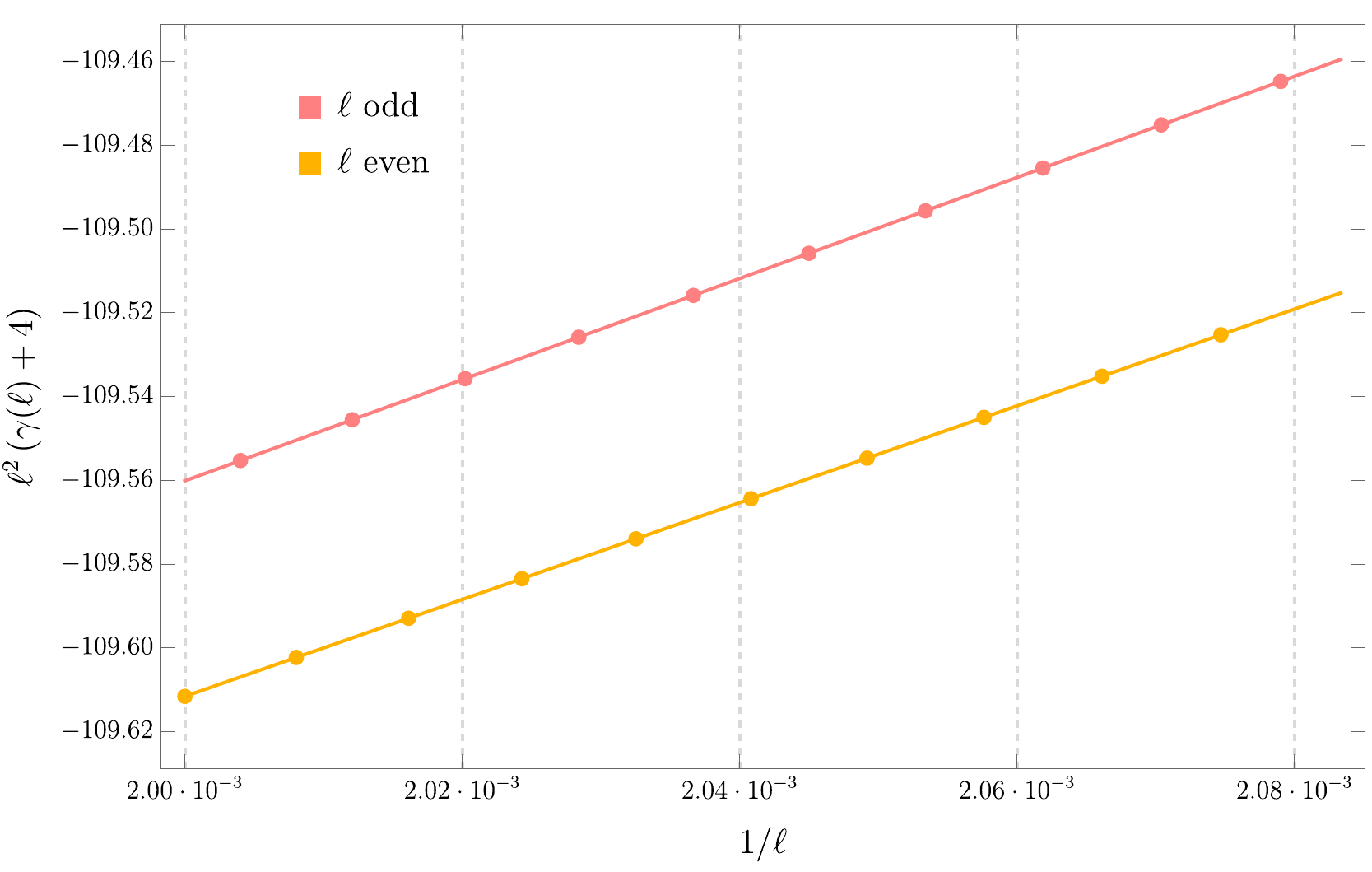}
    \caption{Anomalous dimensions corresponding to the lowest eigenvalue at each spin for 3-particle states. The points correspond to the computed values while the solid lines are obtained by fitting the computed values to the function $\gamma = a + \frac{a_0}{\ell^2}+\frac{b_0}{\ell^3}+\frac{c_0}{\ell^4}$. The leading order coefficients  for the odd and even trajectories are $a = (-4.00,-4.00)$, $a_0 = (-112.00, -111.995)$ and $b_0 = (1232.19, 1226.72)$, and the expected value for $a^{\rm exact} = \gamma^{Q=2}_{0,0} = -4$ is the lowest anomalous dimension of a two-particle state. }
    \label{fig:lowestTraj}
\end{figure}

Some interesting features of this spectrum are worth discussing. Starting from the lowest eigenvalues, we see that, as functions of $\ell$, the anomalous dimensions organize into trajectories which approach a constant as $\ell\to\infty$. This has a simple interpretation in AdS: at large spin two of the particles stay close to each other, while the third one sits on the opposite side of AdS, with the large relative angular momentum keeping them far apart. We therefore expect the anomalous dimension to be given asymptotically by that of the pair, with corrections coming from the interaction between the pair and the far particle and the eigenstate to coincide with $|[[\CL_2\CL_2]_{0, \ell_1}\CL_2]_{0, \ell-\ell_1}\rangle$.\footnote{We have checked explicitly that indeed  these eigenstates have their largest overlap with the states $[[\CL_2\CL_2]_{0, \ell_1}\CL_2]_{0, \ell-\ell_1}$.} In formulae, we expect
\eqna{
\gamma_{[[\CL_2\CL_2]_{0, \ell_1}\CL_2]_{0, \ell-\ell_1}} \xrightarrow[]{\ell \to \infty}\gamma_{[\CL_2\CL_2]_{0, \ell_1}}+\frac{\tilde{c}_{\ell_1}}{c\lsp \ell^2}+\cdots\, ,
}[]
for some coefficients $\tilde{c}_{\ell_1}$ depending on spin of the internal pair and where we expect the leading corrections to be due to the exchange of the stress-tensor and therefore to  scale as $\ell^{-2}$. This intuition can be made precise by studying the large spin expansion, or equivalently by applying the Lorentzian inversion formula,  of the four-point function $\langle \CL_2\, [\CL_2\CL_2]_{0, \ell_1}\,[\bar{\CL}_2\bar{\CL}_2]_{0, \ell_1}\,\bar{\CL}_2\rangle$. In this language, the leading large spin behaviour of the anomalous dimensions  $\gamma_{[[\CL_2\CL_2]_{0, \ell_1}\CL_2]_{0, \ell-\ell_1}}$ is controlled by the operator with lowest twist exchange in either the $s$-channel $\CL_2 \bar{\CL}_2\to \CO_s\to [\CL_2\CL_2]_{0, \ell_1} [\bar{\CL}_2\bar{\CL}_2]_{0, \ell_1}$  or  the  $t$-channel $\CL_2  [\bar{\CL}_2\bar{\CL}_2]_{0, \ell_1} \to \CO_t\to [\CL_2\CL_2]_{0, \ell_1}\bar{\CL}_2 $ . In this example the lowest-twist operator  exchanged in the $s$-channel is the stress tensor (other operators in this channel and the ones in the $t$-channel are further suppressed at large spin) and for $\ell_1=0$ (the pair being a scalar) the result is known~\cite{Simmons-Duffin:2016wlq}: for two scalars of dimensions $\Delta_1$ and $\Delta_2$ the stress-tensor exchange gives at leading large spin
\eqna{
-\frac{\Delta_1(\Delta_1-1)\Delta_2(\Delta_2-1)}{6 c }\frac{1}{\CJ^2}\, , \qquad \CJ^2=\left(\ell+ \frac{\Delta_1+\Delta_2}{2}\right)\left(\ell-1+ \frac{\Delta_1+\Delta_2}{2}\right)\, ,
}[]
where $\CJ$ is the conformal spin and we have used the fact that the OPE coefficient of the stress tensor with two scalars is fixed by the Ward identities. In our case $\Delta_1=4$ and $\Delta_2=8$, so that the prediction is $-\frac{112}{c\lsp(\ell+5)(\ell+6)}$. In Fig.~\ref{fig:lowestTraj} we show this lowest trajectory:  after subtracting the constant $\gamma_{[\CL_2\CL_2]_{0,0}}=-4/c$ both the $1/\ell^2$ and the $1/\ell^3$ coefficients indeed match this expectation. For $\ell_1>0$, instead, the pair carries spin, the three-point function of the stress tensor with two spinning operators contains several tensor structures, and to the best of our knowledge there is no equally simple prediction. From our data at large $\ell$ we extract
\eqna{
-\frac{16}{c}\frac{2\ell_1+7}{\ell^2}\, ,
}[]
which is what one obtains from the scalar formula above upon replacing $\Delta_2(\Delta_2-1)$ with $\tau_2(\tau_2+2\ell_1-1)$, where $\tau_2=8$ is the twist of the pair. It would be nice to prove this relation independently.

\begin{figure}
    \centering
    \includegraphics[width=0.7\linewidth]{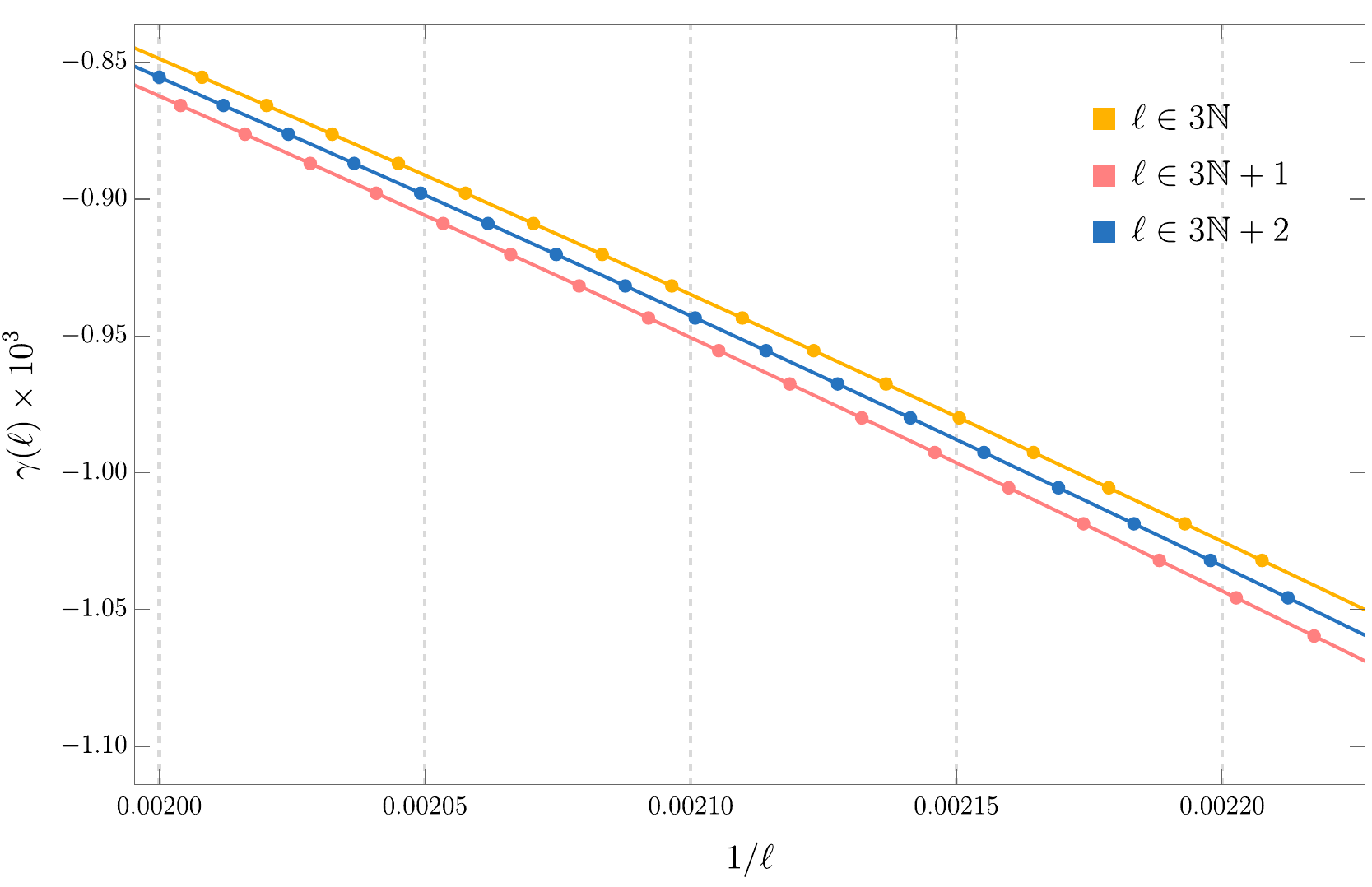}
    \caption{Anomalous dimensions corresponding to the highest eigenvalue at each spin for 3-particle states in units $c=1$. The points correspond to the computed values while the solid lines are obtained by fitting the computed values to the function $\gamma = \frac{a_0}{\ell^2}+\frac{b_0}{\ell^3}$.
    The leading order coefficients  for the three different trajectories are $a_0 = (-215.93, -215.99, -215.97)$ and $b_0 = (1877.43, 202.57,1050.62)$,
    and the expected value for $a_0$ for large spin sector from interaction via graviton exchange from~\cite{Fardelli:2024heb} is $a_0^{\rm exact} = -216$. }
    \label{fig:topTraj}
\end{figure}

Moving on to the highest trajectory, the large-spin interpretation is that the three particles are equally spaced in AdS, at relative angles of $\frac{2\pi}{3}$, and therefore all far from each other. In~\cite{Fardelli:2024heb} we derived a prediction for the anomalous dimension of such a $Z_Q$-symmetric configuration of $Q$ particles at leading twist. A formula can be obtained by realizing that  at large enough spin we only have to sum over all possible  2-particle interactions and modify the relative spin to account for relative angle between the elements of each pair. The resulting expression is 
\eqna{
\gamma_{Z_Q}&\xrightarrow[]{\ell \to \infty} \frac{Q}{2}\sum_{k=1}^{Q-1} \gamma_{[\CL_2\CL_2]_{0,\ell^\prime}}\left(\ell^\prime=\frac{2\ell}{Q}\left|\sin\frac{\pi k}{Q}\right|\right)=-\frac{Q^3(Q^2-1)}{c\lsp \ell^2}\, ,
}[eq:ZQ]
where in the last step we have used the large-spin behaviour $\gamma_{[\CL_2\CL_2]_{0,\ell^\prime}}\approx -\frac{24}{c\lsp \ell^{\prime\, 2}}$. For $Q=3$ this gives $-\frac{216}{c\lsp \ell^2}$, which is in excellent agreement with our results, as shown in Fig.~\ref{fig:topTraj}, where the highest eigenvalues are fitted separately for the three values of $\ell$ mod 3.

\subsection{Subleading twist}\label{subsec:TTsubleading}
At subleading twist we first focus on the sector made of three $\CL_2$'s. Since the states with the same spin $\ell$ are degenerate, it is convenient to organize the basis in such a way that its first two elements are the ``double-trace-like'' operators $[[OO]_{n=1,0}\lsp O]_{0,\ell}$ and $[O^2 O]_{n=1,\ell}$, in which the additional unit of twist sits respectively inside the pair or in the relative motion between the pair and the third particle, while the rest of the basis is constructed as their orthogonal complement. This choice is motivated by the example of a pure contact interaction discussed in Appendix~\ref{appendix:subleadingContact}, where these two states are the only ones acquiring an anomalous dimension. For the unnormalized states
\eqna{
[[OO]_{1,0}O]_{0, \ell}&=\sum_{\ell_1=0}^\ell \frac{s_{\ell_1, \ell}(2\Delta+2,0, \Delta,0)}{\Gamma(\Delta+1)^2}\sum_{k=0}^{\ell_1}\begin{pmatrix} 
    \ell_1\\
    k
\end{pmatrix} \Bigg(\CP_{\mu}\CP_+^k O \CP^{\mu}\CP_+^{\ell_1-k}O \CP_+^{\ell-\ell_1}O
 \\ & \quad\, -\frac{\Delta}{\Delta-1} \CP^2 \CP_+^k O \CP_+^{\ell_1-k}O\CP_+^{\ell-\ell_1}O\Bigg)\,,
 }[]
 \eqna{
 [O^2 O]_{1,\ell}&=\sum_{\ell_1=0}^\ell \sum_{k=0}^{\ell_1}\begin{pmatrix}
     \ell_1\\
     k
 \end{pmatrix}\!\Big[a_{\ell_1, \ell-\ell_1}^{(0,0)}\CP^{\mu}\CP_+^{\ell-\ell_1}O \left(\CP_{\mu}\CP_+^k O  \CP_+^{\ell_1-k}O+\CP_{\mu}\CP_+^{\ell_1-k} O \CP_+^{k}O\right)\\
 &\quad\, +a_{\ell_1, \ell-\ell_1}^{(0,1)}\CP^2 \CP_+^{\ell-\ell_1}O \CP_+^k O\CP_+^{\ell_1-k}O+a_{\ell_1, \ell-\ell_1}^{(1,0)}\Big(2\CP_{\mu}\CP_+^k O \CP^{\mu}\CP_+^{\ell_1-k}O \CP_+^{\ell-\ell_1}O\\
 &\quad\, +\CP^2 \CP_+^k O\CP_+^{\ell_1-k}O\CP_+^{\ell-\ell_1}O+\CP^2 \CP_+^{\ell_1-k} O\CP_+^{k}O\CP_+^{\ell-\ell_1}O\Big)\Big]\,, 
}[]
where, compared to~\eqref{bsdoubletrace}, now given the different dimensions
\eqna{
b_{0,1}=-\frac{\Delta +\ell +1}{2 (\Delta -1)}\, , \qquad \qquad b_{1,0}=-\frac{2 \Delta +\ell +1}{2 (2 \Delta -1)}\, .
}[]
The relation between the $a$'s and the $b$'s can be found in~\eqref{dtsb}, now with  $\Delta_1=2\Delta$ and $\Delta_2=\Delta$.
Once we have defined a basis of states $[\CL_2\CL_2\CL_2]_{n=1, \ell}$, we can compute the matrix of norms, the Gram matrix --- see Appendix~\ref{appendix:subleadingContact} for more details --- and construct the Hamiltonian acting on these states. {Its monomial matrix elements, which we denote by $H^{(1,1)}$, are given by~\eqref{DiffInsideIntegralSubleadingTripleTwist} with $F$ the four-point function $\langle \CL_2 \CL_2 \bar{\CL}_2 \bar{\CL}_2 \rangle$.} 

However, the full twist-14 Hamiltonian matrix also requires the triple-trace operators built from two $\CL_3$'s and one $\CL_2$. Compared to the general discussion above, the only new ingredient is that $\CL_3$ transforms as a vector of SO(6)$_R$, so that the two $\CL_3$'s have to be contracted into a singlet, 
\eqna{
[[\CL_3\CL_3]_{\ell_1}\CL_2]_{\ell-\ell_1}\equiv\frac{1}{\sqrt{6}}\lsp\delta_{m_1m_2}\lsp[[\CL^{m_1}_3\CL^{m_2}_3]_{\ell_1}\CL_2]_{\ell-\ell_1}\, .
}[]
Notice that since the contraction is symmetric in the $R$-symmetry indices, while $[\CL_3^{m_1}\CL_3^{m_2}]_{\ell_1}=(-1)^{\ell_1}[\CL_3^{m_2}\CL_3^{m_1}]_{\ell_1}$, only even values of $\ell_1$ survive. The Gram matrix of these states follows from the norm of the single-particle states, $\langle \CP_+^{\bar k}\CL_3^{\overbar{m}}|\CP_+^{k}\CL_3^{m}\rangle=\delta^{m}_{\overbar{m}}\lsp\delta_{\bar k k}\lsp k!\lsp(\Delta_1)_k$, and after performing the sums in~\eqref{dtdt} it turns out to be diagonal,
\eqna{
G^{\boldsymbol{1}}_{\ell,\ell_1}&\equiv\langle [[\overbar{\CL}_3 \overbar{\CL}_3]_{\bar{\ell}_1} \overbar{\CL}_2]_{\ell-\bar{\ell}_1}|[[\CL_3 \CL_3]_{{\ell}_1} \CL_2]_{\ell-{\ell}_1}\rangle=\frac{2\lsp\delta_{\bar{\ell}_1{\ell}_1}\CN_{\ell_1}}{  \ell_1!\lsp (\ell-\ell_1)!}\, ,\\
\CN_{\ell_1}&=\frac{\Gamma (2 \ell +2 \Delta_1+\Delta_3-1)}{\Gamma (\ell +\ell_1+2
   \Delta_1+\Delta_3-1)}\frac{1}{\Gamma (\Delta_3) \Gamma (\ell -\ell_1+\Delta_3)}\times\\
   &\quad\, \times \frac{1}{\Gamma (\Delta_1)^2 (2 \Delta_1+2 \ell_1-1) \Gamma ({\ell_1}+\Delta_1)^2 \Gamma (\ell_1+2 \Delta_1-1) \Gamma (\ell +\ell_1+2 \Delta_1)}\, ,
}[eq:norm332]
with $\Delta_1=5$ and $\Delta_3=4$, and where the factor of 2 comes from the two ways of contracting the identical $\CL_3$'s.

To construct the full Hamiltonian, let us first focus on the off-diagonal terms 
\eqna{
H^{\rm off}=\langle [\bar{\CL}_2\bar{\CL}_2\bar{\CL}_2]_{1, \ell} |H|[[{\CL}_3{\CL}_3]_{L_1}{\CL}_2 ]_{\ell-L_1}\rangle\,.
}[]

In this case, the ${\CL}_2$ operator to the right is forced to be contracted with one of the $\bar{\CL}_2$ to the left, such that the monomial matrix element can be obtained as
\begin{align} \nonumber
H^{\rm off}_{u_i, m_i, \ell_i}&=\int \prod_{i=1}^3\left( \frac{\partial}{\partial P_i} \cdot\frac{\partial}{\partial P_i}\right)^{u_i} \prod_{\substack{i=1\\
i\neq j}}^3  \left( \frac{\partial}{\partial P_i} \cdot\frac{\partial}{\partial P_j}\right)^{m_i}\prod_{i=1}^6\frac{\partial^{\ell_i}}{\partial P_{i,+}^{\ell_i}}\Bigg[\frac{F_{2233}(P_1,P_2,P_4,P_5)}{(-2P_3\cdot P_6)^4}\\
&\quad\, \qquad +\text{permutations}\Bigg]\, ,
\end{align}
where the four-point function $F_{2233}(P_i)=\langle \bar{\CL}_2 \bar{\CL}_2 \CL_3 \CL_3\rangle$ is naturally projected into the singlet channel.
The remaining diagonal term has two contributions depending if $\CL_2$ or $\CL_3$ is chosen as a spectator, schematically 
\eqna{
H^{(2,2)}&= \langle [[\bar{\CL}_3 \bar{\CL}_3]_{L_1^\prime}\bar{\CL}_2]_{\ell-L_1^\prime}|H|[[\CL_3\CL_3]_{L_1}\CL_2]_{\ell-L_1}\rangle =H^{3333}+H^{3232}\, ,\\
H^{3333}_{\ell_i}&=\int \prod_{i=1}^6 \frac{\partial^{\ell_i} }{\partial P_{i,+}^{\ell_i}}\frac{F_{3333}(P_1,P_2,P_4, P_5)}{(-2P_3\cdot P_6)^4}\, ,\\
H^{3232}_{\ell_i}&=\int \prod_{i=1}^6 \frac{\partial^{\ell_i} }{\partial P_{i,+}^{\ell_i}}\left[\frac{F_{3232}(P_1,P_3,P_4, P_6)}{(-2P_2\cdot P_5)^5}+ \text{permutations} \right]\, .
}[Hss]
In the case where the $\CL_2$s are spectators we can directly use the $\CL_3$s four-point function projected into the singlet. The resulting Hamiltonian matrix is a diagonal matrix
\eqna{
(G^{\boldsymbol{1}}_{L_1^\prime, \ell})^{-1/2}H^{3333}(G^{\boldsymbol{1}}_{L_1, \ell})^{-1/2}=\begin{cases}
\delta_{L_1 L_1^\prime}(\Gamma_{1, L_1})_{22}\, , &\qquad \quad L_1=0,2,\ldots, \ell\, ,\\
0 & \qquad \quad L_1\text{ odd}\, ,
\end{cases}
}[]
with $(\Gamma_{1, \ell})_{22}$ the bottom right entry  of the subleading anomalous dimension matrix defined in~\eqref{eq: sublead}.

In the other case, where one of the $\CL_3$'s is a spectator, both the two-point function of the spectator and $F_{3232}$ carry SO(6)$_R$ indices, but each is proportional to a single delta. Summing over the four choices of spectators, the matrix element then has the same index structure as the Gram matrix~\eqref{eq:norm332}, so that projecting onto the singlet again selects even $L_1$.

Combining everything together and denoting by $G^{(1,1)}_{\ell}$ the Gram matrix associated to the  $[\CL_2\CL_2\CL_2]_{n=1, \ell}$ states, for  $L_1$ even
\eqna{
&G^{\rm sub}_{\ell}=\begin{pmatrix}
   G^{(1,1)} & 0\\
   0 & G_{L_1,\ell}^{\boldsymbol{1}}
\end{pmatrix}\, , \quad H^{\rm sub}_{\ell}=\begin{pmatrix}
   H^{(1,1)} & H^{\rm off}\\
  ( H^{\rm off})^T & H^{(2,2)}
\end{pmatrix}\, , \\
&\qquad \qquad \,\, \widetilde{H}^{\rm sub}_{\ell}=(G^{\rm sub}_{\ell})^{-\frac{1}{2}} H^{\rm sub}_{\ell}(G^{\rm sub}_{\ell})^{-\frac{1}{2}}\,.
}[]
As an example for spin 0 and 1
\eqna{
\widetilde{H}^{\rm sub}_0=\left(\begin{array}{cc}
 -\frac{205}{7 c} & -\frac{45 \sqrt{22}}{7 c} \\
 -\frac{45 \sqrt{22}}{7 c} & -\frac{470}{7 c} \\
\end{array}
\right)\, , \qquad \widetilde{H}^{\rm sub}_1=\left(
\begin{array}{cc}
 -\frac{142}{7 c} & -\frac{45 \sqrt{15}}{7 c} \\
 -\frac{45 \sqrt{15}}{7 c} & -\frac{372}{7 c} \\
\end{array}
\right)\,.
}[eq:Hsub triple]

\begin{figure}
    \centering
    \includegraphics[width=0.48\linewidth]{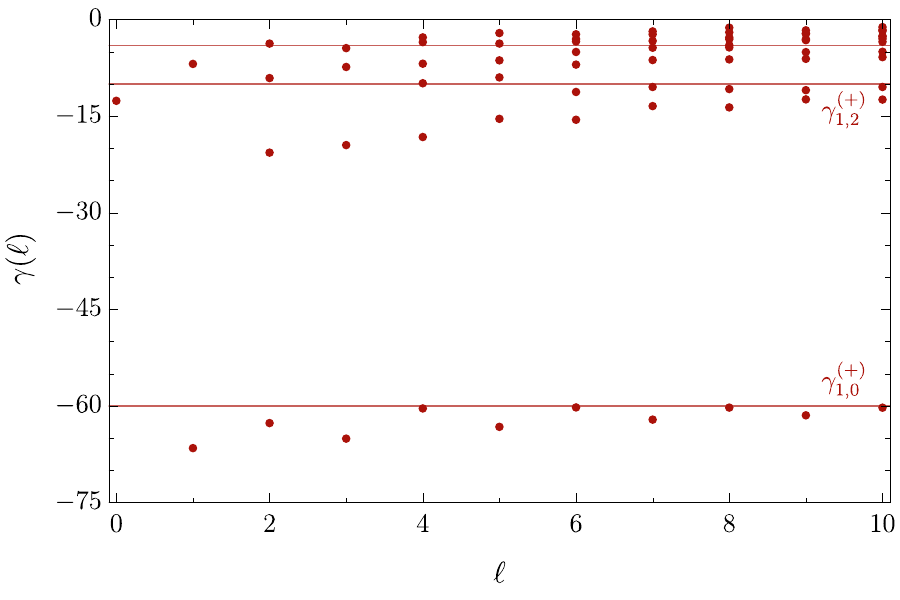}\hfill
    \includegraphics[width=0.48\linewidth]{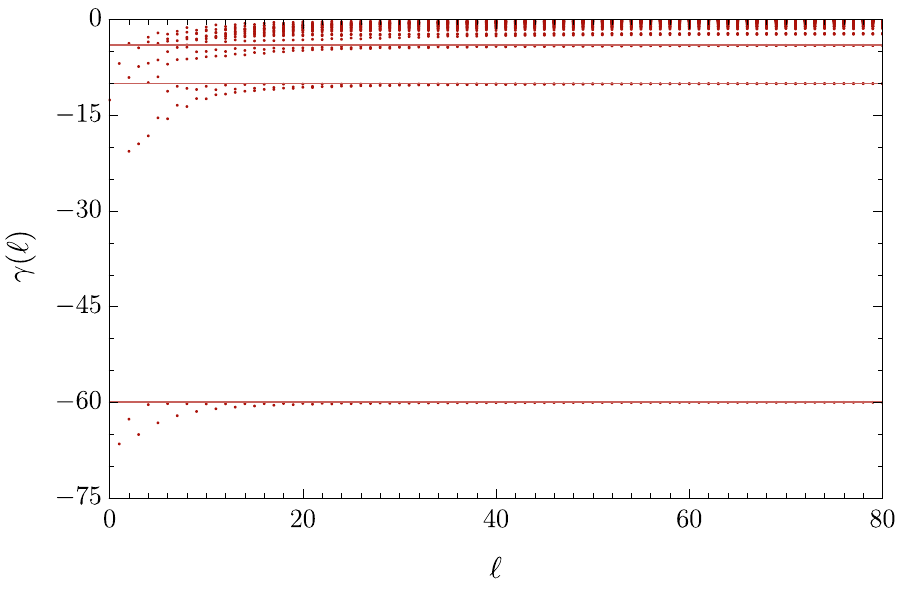}
    \caption{Spectrum of triple trace operator with $\tau=14$ in units of $c=1$. The horizontal solid lines correspond to anomalous dimensions of double-trace operators as explained in the main text. The lines correspond to, from bottom to top,  $\gamma_{1, \ell_1=0}^{(+)}$, then $\gamma_{[\CL_2\CL_3]_{0,\ell_1}}=\gamma^{(+)}_{1,2}=-\frac{10}{c}$ and finally $\gamma_{[\CL_2\CL_2]_{0,0}}=\gamma_{1,4}^{(+)}=-\frac{4}{c}$. }
    \label{fig:subleadingTT}
\end{figure}

A close up of the results from spin 0 to 10 and the full spectrum  up to spin 80 are shown in Fig.~\ref{fig:subleadingTT}. 
Similarly to the leading twist triple-trace case the lowest eigenvalues form trajectories that go to a constant at large enough spin and describe a system where two particles come together and the third is far away. The asymptotic value is still given by anomalous dimensions of double-trace operators but now  several possibilities are available. At large spin $\ell$, the dimensions can approach the double-trace anomalous dimension in the singlet at either leading (one eigenvalue) or subleading twist (two eigenvalues)
\eqna{
\gamma_{[\CL_2\CL_2]_{0, \ell_1}}&=-\frac{24}{c(\ell_1+1)(\ell_1+6)}\, , \quad  \begin{cases}
\gamma_{1, \ell_1}^{(+)}=-\frac{120}{c(\ell_1+1)(\ell_1+2)}\\
\gamma_{1, \ell_1}^{(-)}=-\frac{120}{c(\ell_1+7)(\ell_1+8)}
\end{cases}\, , 
}[]
or the one in the $[0,1,0]$ representation
\eqna{
\gamma_{[\CL_2\CL_3]_{0, \ell_1}}=\begin{cases}- \frac{40}{c(\ell_1+1)(\ell_1+4)} &\quad \ell_1 \text{ even}\, ,\\
- \frac{40}{c(\ell_1+4)(\ell_1+7)} &\quad \ell_1 \text{ odd}\, ,
\end{cases}
}[]
Moreover some of these values  coincide across different twists and/or representation or at fixed twist like $\gamma_{1, \ell_1}^{(-)}=\gamma_{1, \ell_1+6}^{(+)}$. This causes  several trajectories to accumulate to the same point even if they approach the asymptotic value in a different way, it would be interesting to better understand the physics of how they approach the different values.

\begin{figure}
    \centering
    \includegraphics[width=0.7\linewidth]{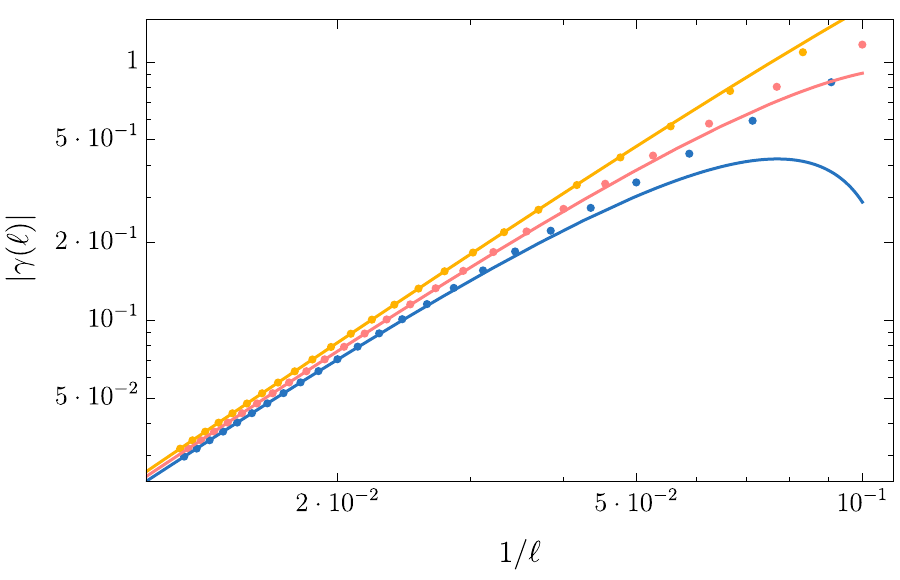}
    \caption{Absolute value of the eigenvalues corresponding to the highest trajectory of triple trace operator with $\tau=14$ in units of $c=1$ and in a loglog scale. Solid lines are obtained by fitting $\frac{a_1}{\ell^2}+\frac{b_{1}}{\ell^3}$, with values $a_1=\lbrace 215.45, 214.27, 212.55 \rbrace $  and $b_1=\lbrace -542.89, -1234.47, -1829.55 \rbrace$, with the leading term consistent with our large-spin expectation.}
    \label{fig:subleadingTTHighest}
\end{figure}

Passing to the highest trajectory, one could have expected a result different from the leading-twist one, since the states now contain an additional unit of twist. This is not the case. The highest eigenvalue corresponds to the configuration in which the three particles are again equally spaced and far from each other. Since at large separation a pair with $n=1$ is more attractive than a pair with $n=0$, as can be seen by comparing the large-spin behavior of the eigenvalues of~\eqref{eq:subvals} with that of $\gamma_{[\CL_2\CL_2]_{0,\ell}}$, in this configuration the additional unit of twist does not sit inside any of the pairs, and each of them still interacts through the leading-twist anomalous dimension. The formula~\eqref{eq:ZQ} therefore still applies, the only effect of the additional twist being a modification of the subleading terms in $1/\ell$, and we expect once more $\gamma\to-\frac{216}{c\lsp\ell^2}$. Indeed, as shown in Fig.~\ref{fig:subleadingTTHighest} fitting the highest eigenvalue up to $\ell=81$ separately for the three values of $\ell$ mod 3, we find the coefficient of $1/\ell^2$ between $[-215.5, -212.5]$.

\subsection{Consequences of $10d$ symmetry breaking}
\label{sec: 10d triple}

In Section \ref{sec:hidden10d} we demonstrated that different double-trace states from the same irrep $R_L$ of SO(10,2) acquire different anomalous dimensions, so SO(10,2) is not a  symmetry in the usual sense. As a consequence, in the triple-trace sector there is no reason for the quadratic Casimir of SO(10,2) to commute with the Hamiltonian at order $1/c$. Indeed, let's decompose the quadratic Casimir in the three particle sector as
\eqna{
C_{123} = \sum_{i} C_i + \sum_{i<j} J_{\mathfrak{a}\mathfrak{b}}^{(i)} J^{\mathfrak{b}\mathfrak{a}(j)}
= \sum_{i<j} C_{ij} - \sum_{i} C_i = \sum_{i<j} C_{ij} + 72,
}[]
and call our two-body Hamiltonian acting on particles 1 and 2, with particle 3 as a spectator $H_{12}$. Then
\eqna{
H = H_{12}+H_{13} + H_{23} \implies \left[ H, C_{123}\right] = \sum_{i<j,k<l} \left[ H_{ij}, C_{kl}\right] .
}[]

What was special about the double-trace case is that it only had diagonal terms $\left[ H_{ij}, C_{ij}\right]$ and we showed in Section \ref{sec:hidden10d} that they are zero on sectors with fixed 4d spin and twist. For triple-traces there are also terms in which the
two pairs are different,
\eqna{
C_{123} = \frac12 J^{\mathfrak{a}\mathfrak{b}}J_{\mathfrak{b}\mathfrak{a}} = C_{12} + C_{3} + J_{\mathfrak{a}\mathfrak{b}}^{(12)} J^{\mathfrak{b}\mathfrak{a}(3)} \implies
}[]
\eqna{
\left[H_{12},C_{13}+C_{23}\right]=\left[H_{12},C_{123}\right]
=2\left[H_{12},J^{(12)}_{Am}\right]J^{mA(3)},
}[]
where $A$ is an SO(4,2) index, $m$ is an SO(6) index,
and the fact that $\left[H_{12}, C_{3}\right] = \left[H_{12}, J^{(3)}\right] = 0$ trivially, and everything but the $J$'s with mixed indices canceled out because Hamiltonian preserves $4d$ conformal algebra and $R$-charge.

$H_{12}$ does not commute with $J^{(12)}_{Am}$: otherwise all double-trace states in the same irrep $R_L$ would have the same anomalous dimension, in contradiction with \eqref{eq: anom dim 10d}. Whether these terms have non-zero matrix elements between triple-trace states has to be checked explicitly, which we do explicitly for states with twist 14 and spin 0 in Appendix \ref{appendix: 10d}.

All in all, there is no analogue of formula (\ref{eq: anom dim 10d}) for triple-trace operators. As the Hamiltonian and the Casimir cannot be diagonalized simultaneously, the eigenstates of the Hamiltonian do not carry a definite $10d$ spin $L$, and their anomalous dimensions cannot be written as a function of $n$ and $\ell$ times a function of $L$.

\section{Future Directions} \label{sec:future}
There are several directions in which this work can be extended.

The first and most natural one, still in the context of $\CN=4$ SYM, is to compute the anomalous dimensions of the triple-trace operators which are not charged under U$(1)_Y$, such as those built from three superprimaries $\CO_p$. In this case the problem is considerably more complex. Even if we focus at twist six,  we expect the number of superprimaries to be larger than what one would naively obtain by only considering $[\CO_2\CO_2\CO_2]$. In fact,  independent operators with the same quantum numbers can be built using the other twist-two components of the stress-tensor multiplet, like the $R$-symmetry current $\CJ$ and the stress tensor $\CT$, as long as the total U$(1)_Y$ charge vanishes. Then the superprimaries have to be singled out as the combinations annihilated by the superconformal charges.  The actual number of these superprimaries can for example be obtained using the characters of~\cite{Bianchi:2006ti}.  Once a good basis of states is identified, however, the method developed in this paper still applies: the Hamiltonian only requires the four-point functions with insertions of the various components of the multiplet, and these are all determined by $\langle \CO_2 \CO_2 \CO_2 \CO_2\rangle$ through the superconformal Ward identities~\cite{Belitsky:2014zha, Korchemsky:2015ssa}, similarly to what we have seen for the four-point functions of the Lagrangians. 

What makes this class of operators interesting is that they appear in the OPE $\CO_2\times \CO_2$. Knowing their anomalous dimensions would therefore allow us to make contact with the higher-loop corrections to $\langle \CO_2 \CO_2 \CO_2 \CO_2\rangle$~\cite{Bissi_2021, Drummond_2022, Huang:2021xws}, with the four-point functions of composite operators~\cite{Ceplak:2021wzz, bissi2024compositeoperatorsmathcaln4super}, and possibly with six-point functions~\cite{goncalves2025dissectingsupergravitonsixpointfunction}. For such a comparison, however, the anomalous dimensions are not enough: since the operators are degenerate, a correlation function is only sensitive to sums of anomalous dimensions weighted by OPE coefficients, and it would therefore be important to compute the latter as well.

Remaining in the sector studied here, some of our results call for a better understanding. At subleading twist several trajectories accumulate at the same point, and it would be interesting to understand how they approach it. Moreover, while the hidden $10d$ symmetry completely organizes the two-particle spectrum, its quadratic Casimir does not commute with the three-particle Hamiltonian, and it is natural to ask whether any remnant of it survives in the multi-particle sector. Finally, since the number of states grows quickly with twist and with the number of particles, it would be interesting to study the statistical properties of the spectrum~\cite{nextpaper}. %\gf{cite our next paper}

Another natural extension is to $\CN=2$ superconformal field theories at leading order at large $N$ describing the scattering of supergluons in AdS$_5\times S^3$, for which the four-point functions are also known~\cite{Alday:2021odx}. In this case the states carry, in addition to the $R$-symmetry, a flavor symmetry, which can be used to organize and select the states. It would be interesting to see how the features of the triple-trace spectrum found in this paper changes when the leading exchange is a gluon and no longer a graviton.

Finally, although we have focused on a holographic theory, very little in our construction is specific to holography. What we have really used is that, at leading order, the anomalous dimensions of multi-particle operators are governed by a two-body Hamiltonian, and that its matrix elements can be read off directly from four-point functions, without ever writing down a Lagrangian. The same structure arises whenever the interactions among the constituents are dominated by two-body terms, as it happens at weak coupling or at large spin~\cite{Fardelli:2024heb, Fardelli:2025eun}. In this respect, the two technical improvements introduced in this paper are exactly what was missing to go further in that direction: acting with the derivatives before integrating makes higher twists accessible at a modest cost, and we have learned how to deal with a non-trivial global symmetry. It would therefore be very interesting to go back with these tools to non-holographic models, such as the O$(2)$ and O$(3)$ models in three dimensions or in the $\epsilon$-expansion, where  few is known about multi-particle operators beyond leading twist.

\acknowledgments

We thank Agnese Bissi, Ami Katz, Gregory Korchemsky and Petr Kravchuk for helpful discussions. ALF, GF and AN are supported by the US Department of Energy Office of Science under Award Number DE-SC0015845. GF is also supported
by the Swiss National Science Foundation through the project 2000-1-240037. Claude was used for improving the Mathematica and Python codes that we used to perform the calculations of the triple-trace multi-twist subleading twist anomalous dimensions, and it came up with the shortcut mentioned below (\ref{eq: casimir diagonal}) for computing the 10d quadratic Casimir on double-traces.

\appendix

\section{$\CL_p$ Four-point Mellin Amplitudes}
\label{appendix: results}

In our notation
\begin{equation}
\langle \CL_{p_1} \CL_{p_2} \bar{\CL}_{p_3} \bar{\CL}_{p_4}\rangle = \mc{P}_{\{p_i+2\},\, \{p_i-2\}} \mc{H}^{\mc{L}_{p_1 p_2 p_3 p_4}},    
\end{equation}
\begin{equation}
    \begin{aligned}
        \mc{P}_{\{\Delta_i\}, \{p_i\}} =& \left(\frac{1}{x_{12}^2}\right)^{\frac{\Delta_1+\Delta_2-\Delta_{43}}{2}} \left(\frac{1}{x_{14}^2}\right)^{\frac{-\Delta_{21}+\Delta_{43}}{2}} \left(\frac{1}{x_{24}^2}\right)^{\frac{\Delta_{21}+\Delta_{43}}{2}} \left(\frac{1}{x_{34}^2}\right)^{\Delta_3} \\
        \times&
        \left(y_1 \cdot y_2\right)^{\frac{p_1+p_2-p_{43}}{2}} \left(y_1 \cdot y_4 \right)^{\frac{-p_{21}+p_{43}}{2}} \left(y_2\cdot y_4\right)^{\frac{p_{21}+p_{43}}{2}} \left(y_3 \cdot y_4\right)^{p_3}
        ,
    \end{aligned}
\end{equation}
with $p_{ij} = p_i - p_j$ and $\Delta_{ij} = \Delta_i - \Delta_j$. And

\begin{equation}
    \mc{H}^{\mc{L}} = \int ds\, dt\, U^{\frac{s}{2}+ \frac{p_3-p_4}{2}} \, V^{\frac{t}{2}- \frac{p_2+p_3+4}{2}}\, \mc{M}^{\mc{L}}(s,t, \tilde{u}, \sigma, \tau) \tilde{\Gamma}^{\mc{L}},
\end{equation}
where 
\begin{equation}
    \tilde{\Gamma}^{\mc{L}} = \Gamma\!\left[\tfrac{p_1+p_2+4-s}{2}\right] \Gamma\!\left[\tfrac{p_3+p_4+4-s}{2}\right] \Gamma\!\left[\tfrac{p_1+p_4+4-t}{2}\right] \Gamma\!\left[\tfrac{p_2+p_3+4-t}{2}\right] \Gamma\!\left[\tfrac{s+t-4-p_1-p_3}{2}\right] \Gamma\!\left[\tfrac{s+t-4-p_2-p_4}{2}\right].
\end{equation}
Here we list all the results projected on SU$(4)_R$ singlet channel. 

\subsection{$\langle \CL_2\CL_2\bar{\CL}_2 \bar{\CL}_2\rangle$}
\eqna{
   \overtilde{\CM}^{\CO} = \frac{8}{c (s-2) (t-2) (-s-t+2)}
}
\begin{equation}
\begin{aligned}
     \mc{M}^{\mc{L}}_{2222}(s,t) &= \frac{24}{c} \left[\frac{2 \left(3 s^2-42 s+148\right)}{t-2}+\frac{8 (s-6)^2}{t-4}+\frac{(s-4) (s-6)}{t-6} + t \leftrightarrow u\right]
    \end{aligned}
\end{equation}
where, as always, $u = \sum_{i=1}^{4}\Delta_i -s-t = 16 -s-t$. It is given by Hamiltonian with a contact term and a graviton exchange (see Section \ref{subsection:interactions}).

\subsection{$\langle \CL_2\CL_2\bar{\CL}_3 \bar{\CL}_3\rangle$}

\eqna{
   \overtilde{\CM}^\CO = \frac{12}{c (s-2) (t-3) (-s-t+3)}
}

\begin{equation}
    \begin{aligned}
        \mc{M}_{2233}^\CL = \frac{60}{c}\left(\frac{2 \left(5 s^2-74 s+276\right)}{t-3}+\frac{2 (s-6) (5 s-32)}{t-5}+\frac{ (s-6) (s-4)}{t-7}  + t \leftrightarrow u\right)
    \end{aligned}
\end{equation}
where, as always, $u = \sum_{i=1}^{4}\Delta_i -s-t = 18 -s-t$. This Mellin amplitude corresponds to the exchange of a twist-3 KK graviton in the $t$- and $u$-channel.
\subsection{$\langle \CL_2\CL_3\bar{\CL}_2 \bar{\CL}_3\rangle$}
In this example, the $[0,1,0]$ is the only SU$(4)_R$ representation exchanged in the $s$-channel. The corresponding Mellin amplitude reads
\eqna{
   \overtilde{\CM}^\CO = \frac{12}{c (s-3) (t-3) (-s-t+4)}
   }
\begin{equation}
    \begin{aligned}
        \mc{M}_{2323}^\CL &= \frac{60}{c}\left( \frac{2 \left(5 s^2-76 s+291\right)}{t-3}+\frac{(s-5) (s-7)}{t-7}+\frac{2 (5 s-33) (s-7)}{t-5}\right. \\
         &- \left.\frac{2 \left(3 s^2-48 s+193\right)}{s+t-16} -\frac{12 (s-7)^2}{s+t-14}-\frac{3 (s-5) (s-7)}{s+t-12} \right)
    \end{aligned}
\end{equation}
in the $t$-channel a KK-graviton is exchanged, and in the u-channel a graviton is exchanged, which gives different (not related by $t \leftrightarrow u$ numerators to terms with denominators related by $t \leftrightarrow u$.
\subsection{$\langle \CL_3\CL_3\bar{\CL}_3 \bar{\CL}_3\rangle$}

The Mellin amplitude for $\langle \mc{O}_{3}\mc{O}_{3} \mc{O}_{3} \mc{O}_{3} \rangle$ is 
\begin{multline}
    \overtilde{\mc{M}}^{\mc{O}}_{3333} = \frac{9}{c} U^{\frac{s}{2}} V^{\frac{t}{2}-3} \left(\frac{2 \sigma }{(s-4) (t-4) (-s-t+6)}+\frac{2 \tau }{(s-4) (t-2) (-s-t+4)}+ \right. \\
    \left. \frac{2}{(s-2) (t-4) (-s-t+4)}\right) \Gamma \left(\frac{6-s}{2}\right)^2 \Gamma \left(\frac{6-t}{2}\right)^2 \Gamma \left(\frac{1}{2} (s+t-2)\right)^2 
    \label{eq: mellinO3333}
\end{multline}

As $\mc{L}_3$  and $\bar{\mc{L}}_3$ transform in $[0,1,0]$ of SU$(4)_R$, they can exchange operators in $[0,0,0]$, $[1,0,1]$ and $[0,2,0]$ in their OPE. We use~(\ref{eq:su4reps}) to decompose it in SU$(4)_R$ representations.
From (\ref{eq: Y}), 
\begin{equation}
    Y_{00} = 1,
\end{equation}
\begin{equation}
    Y_{10} = \sigma-\tau,
\end{equation}
\begin{equation}
    Y_{02} = \frac{1}{6}(-1+3\sigma+3\tau).
\end{equation}
Plugging it in (\ref{eq: mellinO3333}) and collecting coefficients in front of $Y_{qp}$ gives
\threeseqn{
& \begin{aligned}
  \overtilde{ \mc{M}}^{\mc{O}}_{3333} \Big|_{[0,0,0]} &=\frac{9}{c} \left(\frac{1}{3 (s-4) (t-4) (-s-t+6)}+\frac{1}{3 (s-4) (t-2) (-s-t+4)} \right.   \\
  & \quad\,  \left.  +\frac{2}{(s-2) (t-4) (-s-t+4)}\right) , 
\end{aligned}
}[]
{
&\overtilde{\mc{M}}^{\mc{O}}_{3333} \Big|_{[1,0,1]} = \frac{-18}{c} \frac{s+2 t-8 }{ (s-4) (t-4) (t-2) (s+t-6) (s+t-4)} ,
}[]
{
&\overtilde{\mc{M}}^{\mc{O}}_{3333} \Big|_{[0,2,0]} = \frac{-36}{c} \frac{s t-3 s+t^2-8 t+16}{ (s-4) (t-4) (t-2) (s+t-6) (s+t-4)}.
}[][]
Now, using 
\begin{equation}
    \mc{H}^{\mc{L}}_{ab}(U, V) =  U^{-\frac{p_4 - p_3}{2}}\Delta^{(8)}_{ab} U^{2+\frac{p_4 - p_3}{2}} \mc{H}^{\mc{O}}_{ab}(U, V),
\end{equation}
we get the Mellin amplitude for $\langle \mc{L}_{3} \mc{L}_{3}\bar{\mc{L}}_{3}\bar{\mc{L}}_{3} \rangle $:\footnote{The minus sign in the $u$-channel of $\CM^\CL_{101}$ comes from the fact that $Y_{10}$ is odd under $3 \leftrightarrow 4$.}
\eqna{
    \mc{M}_{000}^{\mc{L}} =& \frac{-15}{c} \left(-\frac{11 (s-6) (s-4)}{t-8}-\frac{9 (s-6) (15 s-104)}{t-6} \right. \\
    -& \left. \frac{36 (s (5 s-79)+316)}{t-4}-\frac{2 (s (5 s-86)+372)}{t-2}+  t \leftrightarrow u \right), 
    }[]
\begin{multline}
    \mc{M}_{101}^{\mc{L}} = \frac{-9}{c} \left(\frac{50 s^2-892 s+3992}{t-2}+ \frac{36 (s-12)}{t-4}\right. \\
    -\frac{(s-4) (5 s-62)}{t-8} \left.-\frac{9 (s-8) (5 s-46)}{t-6} - t \leftrightarrow u \right),
\end{multline}
\begin{multline}
    \mc{M}_{020}^{\mc{L}} =  \frac{-18}{c} \left(-\frac{2 \left(5 s^2-71 s+270\right)}{t-8}-  \frac{9 \left(15 s^2-226 s+840\right)}{t-6}\right. \\
    \left.-\frac{9 \left(25 s^2-404 s+1640\right)}{t-4}+ \frac{-50 s^2+908 s-4140}{t-2} + t \leftrightarrow u\right).
\end{multline}
And the full Mellin amplitude is 
\begin{equation}
    \mc{M}_{000}^{\mc{L}} + (\sigma- \tau) \mc{M}_{101}^{\mc{L}} + \frac{1}{6}(-1+3\sigma+3\tau) \mc{M}_{020}^{\mc{L}}.
\end{equation}

The Mellin amplitudes $\CM^\CL_{aba}$ are labeled by the SU$(4)_R$ representation in the $s$-channel, whereas the single-trace operators are exchanged in the $t$- and $u$-channels. An operator exchanged in the $t$-channel in a given representation does not show up in a single $\CM^\CL_{aba}$, but contributes to all of them. We obtain the $t$-channel exchanges as the $s$-channel of $\langle \bar{\mc{L}_{3}} \mc{L}_{3}\mc{L}_{3} \bar{\mc{L}}_{3} \rangle$ using crossing symmetry:
\begin{equation}
        \langle \mc{L}_{3}\mc{L}_{3} \bar{\mc{L}}_{3} \bar{\mc{L}}_{3}\rangle|_{1 \leftrightarrow3} = \langle \bar{\mc{L}_{3}} \mc{L}_{3}  \mc{L}_{3} \bar{\mc{L}}_{3}\rangle.
\end{equation}
Decomposing the crossed correlator in the same harmonics gives amplitudes $\overtilde{\mc{M}}_{aba}^{\mc{L}}$ in which each $t$-channel representation appears separately: 
\begin{multline}
    \tau\left( \mc{M}_{000}^{\mc{L}}(t,s) + (\frac{\sigma}{\tau}- \frac1\tau) \mc{M}_{101}^{\mc{L}}(t,s) + \frac{1}{6}(-1+3\frac{\sigma}{\tau}+3\frac1\tau) \mc{M}_{020}^{\mc{L}}(t,s)\right)  = \\
    \overtilde{\mc{M}}_{000}^{\mc{L}}(s,t) +  (\sigma- \tau) \overtilde{\mc{M}}_{101}^{\mc{L}}(s,t) + \frac{1}{6}(-1+3\sigma+3\tau) \overtilde{\mc{M}}_{020}^{\mc{L}}(s,t),
\end{multline}
 where the factor $\tau$ and the arguments $\frac{\sigma}{\tau}$, $\frac{1}{\tau}$ come from $y_{12}y_{34} \leftrightarrow y_{23}y_{14}$. Finally, by matching powers of  $ \sigma$ and $\tau$ we find
\begin{equation}
    \overtilde{\mc{M}}_{000}^\CL(s,t) = \frac{1}{6} \left(\mc{M}_{000}^\CL(t,s) - 5 \mc{M}_{101}^\CL(t,s) + \frac{10}{3} \mc{M}_{020}^\CL(t,s) \right),
\end{equation}
\begin{equation}
    \overtilde{\mc{M}}^\CL_{101}(s,t) = \frac{1}{6} \left(-3\mc{M}^\CL_{000}(t,s) +3  \mc{M}^\CL_{101}(t,s) +2 \mc{M}^\CL_{020}(t,s) \right),
\end{equation}
\begin{equation}
    \overtilde{\mc{M}}^\CL_{020}(s,t) = \mc{M}_{000}^\CL(t,s) + \mc{M}_{101}^\CL(t,s) +  \frac13 \mc{M}^\CL_{020}(t,s) .
\end{equation}

We can identify which operators are exchanged in the different SU$(4)_R$-channels:
\begin{align}
    [0,0,0]&:\qquad T_{\mu \nu}^{(2)}\left(\tau = 2, \ell = 2\right),\quad  t^{(4)}\left(\tau = 8, \ell = 0\right) \\
    [1,0,1]&:\qquad J_{\mu}^{(2)}\left(\tau = 2, \ell = 1\right),\quad  J_{\mu}^{(4)}\left(\tau = 6, \ell = 1\right) \\
    [0,2,0]&:\qquad \mc{O}_2\left(\tau = 2, \ell = 0\right),\quad  T_{\mu\nu}^{(4)}\left(\tau = 4, \ell = 2\right)
\end{align}

Thus, defining 
\eqna{
g_{\tau,\ell}=\sum_{m=0}^{\infty}\frac{\mathcal Q^{5555}_{\tau,\ell,m}(t-10)}{s-\tau-2m}
}[]
we get the expansion 
\begin{align}
    \overtilde{\mc{M}}_{000}^\CL &= a_{8,0} g_{8,0} + a_{2,2} g_{2,2}  \\
    \overtilde{\mc{M}}_{101}^\CL&= a_{2,1} g_{2,1} + a_{6,1} g_{6,1}  \\
    \overtilde{\mc{M}}_{020}^\CL&= a_{2,0} g_{2,0} + a_{4,2} g_{4,2} 
\end{align}
with coefficients $a_{\tau, \ell}$: 
\begin{align}
    a_{2,2} &= \frac{1080}{c} \cdot \frac23 \, ,\\
    a_{8,0} &= \frac{1080}{c} \cdot \frac17 \, ,\\
    a_{2,1} &= \frac{1080}{c} \cdot \frac25\, , \\
    a_{6,1} &= \frac{1080}{c} \cdot \frac{3}{35} \,,\\
    a_{2,0} &= \frac{1080}{c} \cdot \frac65 \, ,\\ 
    a_{4,2} &= \frac{1080}{c} \cdot \frac{9}{35}\, .
\end{align}
\subsection{$\langle \CL_4\CL_4\bar{\CL}_2 \bar{\CL}_2\rangle$}
\eqna{
\overtilde{\CM}^\CO_{4422} =\frac{8}{c (s-2) (t-4) (-s-t+4)}
}
\begin{equation}
    \begin{aligned}
        \mc{M}^\CL_{4422} = \frac{60}{c}\left( \frac{15 s^2-230 s+888}{t-4}+\frac{4 (s-6) (3 s-20)}{t-6}+\frac{(s-6) (s-4)}{t-8} + t \leftrightarrow u\right)
    \end{aligned}
\end{equation}
Decomposing in Mack polynomials, we get that a KK-graviton with twist 4 is exchanged.

\subsection{$\langle \CL_4\CL_4\bar{\CL}_3 \bar{\CL}_3\rangle$}

\eqna{
\overtilde{\CM}^\CO_{4433} =& \frac{3}{c} \left(\frac{8 \sigma }{(s-4) (t-5) (-s-t+7)}+ \frac{8 \tau }{(s-4) (t-3) (-s-t+5)}\right.
\\ +& \left.\frac{4}{(s-2) (t-5) (-s-t+5)}\right)
}

\begin{equation}
\begin{aligned}
\mathcal{M}^{\mathcal{L}}_{4433} &= \frac{-90}{c}\biggl( \frac{-5 s^2+90 s-408}{t-3}-\frac{24\bigl(2 s^2-33 s+138\bigr)}{t-5} \\
&\quad -\frac{(s-6)(29 s-212)}{t-7} -\frac{2 (s-6)(s-4)}{t-9} + t \leftrightarrow u \biggr)
\end{aligned}
\end{equation}
Decomposing in Mack polynomials, we get that the following operators are exchanged in this channel:
\begin{equation}
    (\tau, \ell) = (3,0), (3,1), (3,2), (5,2), (7,1), (9,0).
\end{equation}

\subsection{$\langle \CL_4\CL_4\bar{\CL}_4 \bar{\CL}_4\rangle$}
\eqna{
\overtilde{\CM}^\CO_{4444} =& \frac{2}{c} \left(\frac{4 \sigma ^2}{(s-6) (t-6) (-s-t+10)}+\frac{16 \sigma  \tau }{(s-6) (t-4) (-s-t+8)} \right. \\
+&\frac{16 \sigma }{(s-4) (t-6) (-s-t+8)}+\frac{4 \tau ^2}{(s-6) (t-2) (-s-t+6)}\\
+& \left.\frac{16 \tau }{(s-4) (t-4) (-s-t+6)}+\frac{4}{(s-2) (t-6) (-s-t+6)}\right)
}
The Mellin amplitude for $\langle \mc{L}_{4} \mc{L}_{4}\bar{\mc{L}}_{4}\bar{\mc{L}}_{4} \rangle $ projected onto the singlet channel of SU$(4)_R$ is:
\begin{equation}
\begin{aligned}
    \mc{M}^\CL_{4444}=&\frac{3}{c}\left(  \frac{ \left(15 s^2-310 s+1608\right)}{t-2}+\frac{8\left(59 s^2-1118 s+5352\right)}{t-4}\right. \\
    &+ \left.\frac{6 \left(407 s^2-7062 s+31128\right)}{t-6}  +\frac{16 (s-6) (75 s-584)}{t-8}\right. \\
    &+ \left.\frac{71 (s-6) (s-4)}{t-10} + (t \leftrightarrow u) \right)
\end{aligned}
\end{equation}

Decomposing in Mack polynomials, we get that the following operators are exchanged in this channel:
\begin{equation}
    (\tau, \ell) = (2,0), (2,1), (2,2), (4,0), (4,1), (4,2), (6,0),(6,1),(6,2),(8,0),(8,1),(10,0).
\end{equation}

\section{Full multiplets}

\begin{figure}[H]
\centering
\begin{tikzpicture}
\node[rectangle, draw=black, very thick] (prim) at (0,0) {$\CO_p=[0;\lnsp0]^{[0,p,0]}_{p}$};

\node[rectangle, draw=black,inner sep=3pt] (glu) at (-1.4,-1.75) {$[1;\lnsp0]^{[0,p-1,1]}_{p+1/2}$};
\node[rectangle, draw=black,inner sep=3pt] (glub) at (1.4,-1.75) {$[0;\lnsp1]^{[1,p-1,0]}_{p+1/2}$};
\draw [->,>=stealth, semithick, shorten >=2pt] (prim) -- (glu) node[midway, fill=white, inner sep=1pt] {\footnotesize{$Q$}};
\draw [->,>=stealth, semithick, shorten >=2pt] (prim) -- (glub) node[midway, fill=white, inner sep=1pt] {\footnotesize{$\Qb$}};

\node[rectangle, draw=black] (W) at (-2.8,-3.5) {\parbox{1.85cm}{$[0;\lnsp0]^{[0,p-2,2]}_{p+1}$\\$[2;\lnsp0]^{[0,p-1,0]}_{p+1}$}};
\node[rectangle, draw=black] (Wb) at (2.8,-3.5) {\parbox{1.85cm}{$[0;\lnsp0]^{[2,p-2,0]}_{p+1}$\\$[0;\lnsp2]^{[0,p-1,0]}_{p+1}$}};
\draw [->,>=stealth, semithick, shorten >=2pt] (glu) -- (W) node[midway, fill=white, inner sep=1pt] {\footnotesize{$Q$}};
\draw [->,>=stealth, semithick, shorten >=2pt] (glub) -- (Wb) node[midway, fill=white, inner sep=1pt] {\footnotesize{$\Qb$}};

\node[rectangle, draw=black] (J) at (0,-3.5) {$[1;\lnsp1]^{[1,p-2,1]}_{p+1}$};
\draw [->,>=stealth, semithick, shorten >=2pt] (glub) -- (J) node[midway, fill=white, inner sep=1pt] {\footnotesize{$Q$}};
\draw [->,>=stealth, semithick, shorten >=2pt] (glu) -- (J) node[midway, fill=white, inner sep=1pt] {\footnotesize{$\Qb$}};

\node[rectangle, draw=black] (P) at (-4.2,-5.5) {$[1;\lnsp0]^{[0,p-2,1]}_{p+3/2}$};
\node[rectangle, draw=black] (Pb) at (4.2,-5.5) {$[0;\lnsp1]^{[1,p-2,0]}_{p+3/2}$};
\draw [->,>=stealth, semithick, shorten >=2pt] (W) -- (P) node[midway, fill=white, inner sep=.2pt] {\footnotesize{$Q$}};
\draw [->,>=stealth, semithick, shorten >=2pt] (Wb) -- (Pb) node[midway, fill=white, inner sep=0pt] {\footnotesize{$\Qb$}};

\node[rectangle, draw=black] (M) at (-1.4,-5.5) {\parbox{1.85cm}{$[0;\lnsp 1]^{[1,p-3,2]}_{p+3/2}$\\$[2;\lnsp 1]^{[1,p-2,0]}_{p+3/2}$}};
\node[rectangle, draw=black] (Mb) at (1.4,-5.5) {\parbox{1.85cm}{$[1;\lnsp 0]^{[2,p-3,1]}_{p+3/2}$\\$[1;\lnsp 2]^{[0,p-2,1]}_{p+3/2}$}};
\draw [->,>=stealth, semithick, shorten >=2pt] (W) -- (M) node[midway, fill=white, inner sep=.1pt] {\footnotesize{$\Qb$}};
\draw [->,>=stealth, semithick, shorten >=2pt] (Wb) -- (Mb) node[midway, fill=white, inner sep=.1pt] {\footnotesize{$Q$}};
\draw [->,>=stealth, semithick, shorten >=2pt] (J) -- (M) node[midway, fill=white, inner sep=.1pt] {\footnotesize{$Q$}};
\draw [->,>=stealth, semithick, shorten >=2pt] (J) -- (Mb) node[midway, fill=white, inner sep=.1pt] {\footnotesize{$\Qb$}};

\node[rectangle, draw=black] (L) at (-5.6,-8) {$\boldsymbol{\CL_p}=[0;\lnsp0]^{[0,p-2,0]}_{p+2}$};
\node[rectangle, draw=black] (Lb) at (5.6,-8) {$\boldsymbol{\bar{\CL}_p}=[0;\lnsp0]^{[0,p-2,0]}_{p+2}$};
\draw [->,>=stealth, semithick, shorten >=2pt] (P) -- (L) node[midway, fill=white, inner sep=1pt] {\footnotesize{$Q$}};
\draw [->,>=stealth, semithick, shorten >=2pt] (Pb) -- (Lb) node[midway, fill=white, inner sep=1pt] {\footnotesize{$\Qb$}};

\node[rectangle, draw=black] (T) at (0,-8) {\begin{minipage}{0.2\textwidth} \centering
$[0;\lnsp 0]^{[2,p-4,2]}_{p+2}$\\$[0;\lnsp 2]^{[0,p-3,2]}_{p+2}+\text{cc}$\\ $[2;\lnsp 2]^{[0,p-2,0]}_{p+2}$
\end{minipage}}; 
\draw [->,>=stealth, semithick, shorten >=2pt] (Mb) -- (T) node[midway, fill=white, inner sep=1pt] {\footnotesize{$Q$}};
\draw [->,>=stealth, semithick, shorten >=2pt] (M) -- (T) node[midway, fill=white, inner sep=1pt] {\footnotesize{$\Qb$}};

\node[rectangle, draw=black] (J2) at (-2.8,-8) {$[1;\lnsp 1]^{[1,p-3,1]}_{p+2}$};
\node[rectangle, draw=black] (J2b) at (2.8,-8) {$[1;\lnsp 1]^{[1,p-3,1]}_{p+2}$};

\draw [->,>=stealth, semithick, shorten >=2pt] (P) -- (J2) node[midway, fill=white, inner sep=1pt] {\footnotesize{$\Qb$}};
\draw [->,>=stealth, semithick, shorten >=2pt] (Pb) -- (J2b) node[midway, fill=white, inner sep=1pt] {\footnotesize{$Q$}};
\draw [->,>=stealth, semithick, shorten >=2pt] (M) -- (J2) node[midway, fill=white, inner sep=1pt] {\footnotesize{$Q$}};
\draw [->,>=stealth, semithick, shorten >=2pt] (Mb) -- (J2b) node[midway, fill=white, inner sep=1pt] {\footnotesize{$\Qb$}};

\node[rectangle, draw=black] (M2) at (-4.2,-10.5) {$[0;\lnsp 1]^{[1,p-3,0]}_{p+5/2}$};
\node[rectangle, draw=black] (M2b) at (4.2,-10.5) {$[1;\lnsp 0]^{[0,p-3,1]}_{p+5/2}$};

\node[rectangle, draw=black] (P2) at (-1.4,-10.5) {\parbox{1.85cm}{$[1;\lnsp 0]^{[2,p-4,1]}_{p+5/2}$\\$[1;\lnsp 2]^{[0,p-3,1]}_{p+5/2}$}};
\node[rectangle, draw=black] (P2b) at (1.4,-10.5) {\parbox{1.85cm}{$[0;\lnsp 1]^{[1,p-4,2]}_{p+5/2}$\\$[2;\lnsp 1]^{[1,p-3,0]}_{p+5/2}$}};

\draw [->,>=stealth, semithick, shorten >=2pt] (L) -- (M2) node[midway, fill=white, inner sep=1pt] {\footnotesize{$\Qb$}};
\draw [->,>=stealth, semithick, shorten >=2pt] (Lb) -- (M2b) node[midway, fill=white, inner sep=1pt] {\footnotesize{$Q$}};
\draw [->,>=stealth, semithick, shorten >=2pt] (J2) -- (M2) node[midway, fill=white, inner sep=1pt] {\footnotesize{$Q$}};
\draw [->,>=stealth, semithick, shorten >=2pt] (J2) -- (P2) node[midway, fill=white, inner sep=1pt] {\footnotesize{$\Qb$}};
\draw [->,>=stealth, semithick, shorten >=2pt] (T) -- (P2) node[midway, fill=white, inner sep=1pt] {\footnotesize{$Q$}};
\draw [->,>=stealth, semithick, shorten >=2pt] (T) -- (P2b) node[midway, fill=white, inner sep=1pt] {\footnotesize{$\Qb$}};
\draw [->,>=stealth, semithick, shorten >=2pt] (J2b) -- (P2b) node[midway, fill=white, inner sep=1pt] {\footnotesize{$Q$}};
\draw [->,>=stealth, semithick, shorten >=2pt] (J2b) -- (M2b) node[midway, fill=white, inner sep=1pt] {\footnotesize{$\Qb$}};

\node[rectangle, draw=black] (J2p) at (-2.8,-12.5) {\parbox{1.85cm}{$[0;\lnsp 0]^{[2,p-4,0]}_{p+3}$\\$[0;\lnsp 2]^{[0,p-3,0]}_{p+3}$}}; 
\node[rectangle, draw=black] (J2pb) at (2.8,-12.5) {\parbox{1.85cm}{$[0;\lnsp 0]^{[0,p-4,2]}_{p+3}$\\$[2;\lnsp 0]^{[0,p-3,0]}_{p+3}$}}; 

\node[rectangle, draw=black] (Jpn) at (0,-12.5) {$[1;\lnsp 1]^{[1,p-4,1]}_{p+3}$}; 

\draw [->,>=stealth, semithick, shorten >=2pt] (M2) -- (J2p) node[midway, fill=white, inner sep=1pt] {\footnotesize{$\Qb$}};
\draw [->,>=stealth, semithick, shorten >=2pt] (P2) -- (J2p) node[midway, fill=white, inner sep=1pt] {\footnotesize{$Q$}};
\draw [->,>=stealth, semithick, shorten >=2pt] (M2b) -- (J2pb) node[midway, fill=white, inner sep=1pt] {\footnotesize{$Q$}};
\draw [->,>=stealth, semithick, shorten >=2pt] (P2b) -- (J2pb) node[midway, fill=white, inner sep=1pt] {\footnotesize{$\Qb$}};
\node[rectangle, draw=black] (Mpp) at (-1.4,-14.5) {$[0;\lnsp 1]^{[1,p-4,0]}_{p+7/2}$};
\node[rectangle, draw=black] (Mppb) at (1.4,-14.5) {$[1;\lnsp 0]^{[0,p-4,1]}_{p+7/2}$};
\node[rectangle, draw=black] (top) at (0,-16.25) {$[0;\lnsp 0]^{[0,p-4,0]}_{p+4}$};

\draw [->,>=stealth, semithick, shorten >=2pt] (P2) -- (Jpn) node[midway, fill=white, inner sep=1pt] {\footnotesize{$\Qb$}};
\draw [->,>=stealth, semithick, shorten >=2pt] (P2b) -- (Jpn) node[midway, fill=white, inner sep=1pt] {\footnotesize{$Q$}};
\draw [->,>=stealth, semithick, shorten >=2pt] (J2p) -- (Mpp) node[midway, fill=white, inner sep=1pt] {\footnotesize{$\Qb$}};
\draw [->,>=stealth, semithick, shorten >=2pt] (Jpn) -- (Mpp) node[midway, fill=white, inner sep=1pt] {\footnotesize{$Q$}};
\draw [->,>=stealth, semithick, shorten >=2pt] (J2pb) -- (Mppb) node[midway, fill=white, inner sep=1pt] {\footnotesize{$Q$}};
\draw [->,>=stealth, semithick, shorten >=2pt] (Jpn) -- (Mppb) node[midway, fill=white, inner sep=1pt] {\footnotesize{$\Qb$}};
\draw [->,>=stealth, semithick, shorten >=2pt] (Mpp) -- (top) node[midway, fill=white, inner sep=1pt] {\footnotesize{$\Qb$}};
\draw [->,>=stealth, semithick, shorten >=2pt] (Mppb) -- (top) node[midway, fill=white, inner sep=1pt] {\footnotesize{$Q$}};
\end{tikzpicture} 
\caption{Kaluza-Klein modes supermultiplet for a half-BPS operators with protected dimension $\Delta=p$. We are denoting the operators as $[\ell, \bar{\ell}\lsp]^{[p_1,p_2,p_3]}_\Delta$, where $[\ell, \bar{\ell}\lsp]$ stands for the Lorentz representation, $[p_1,p_2,p_3]$ are the SU(4)$_R$ Dynkin labels and  $\Delta$ represents the conformal dimension. It is understood that operators with negative Dynkin labels do not survive for small $p$.}\label{fig:pMultiplet}
\end{figure}
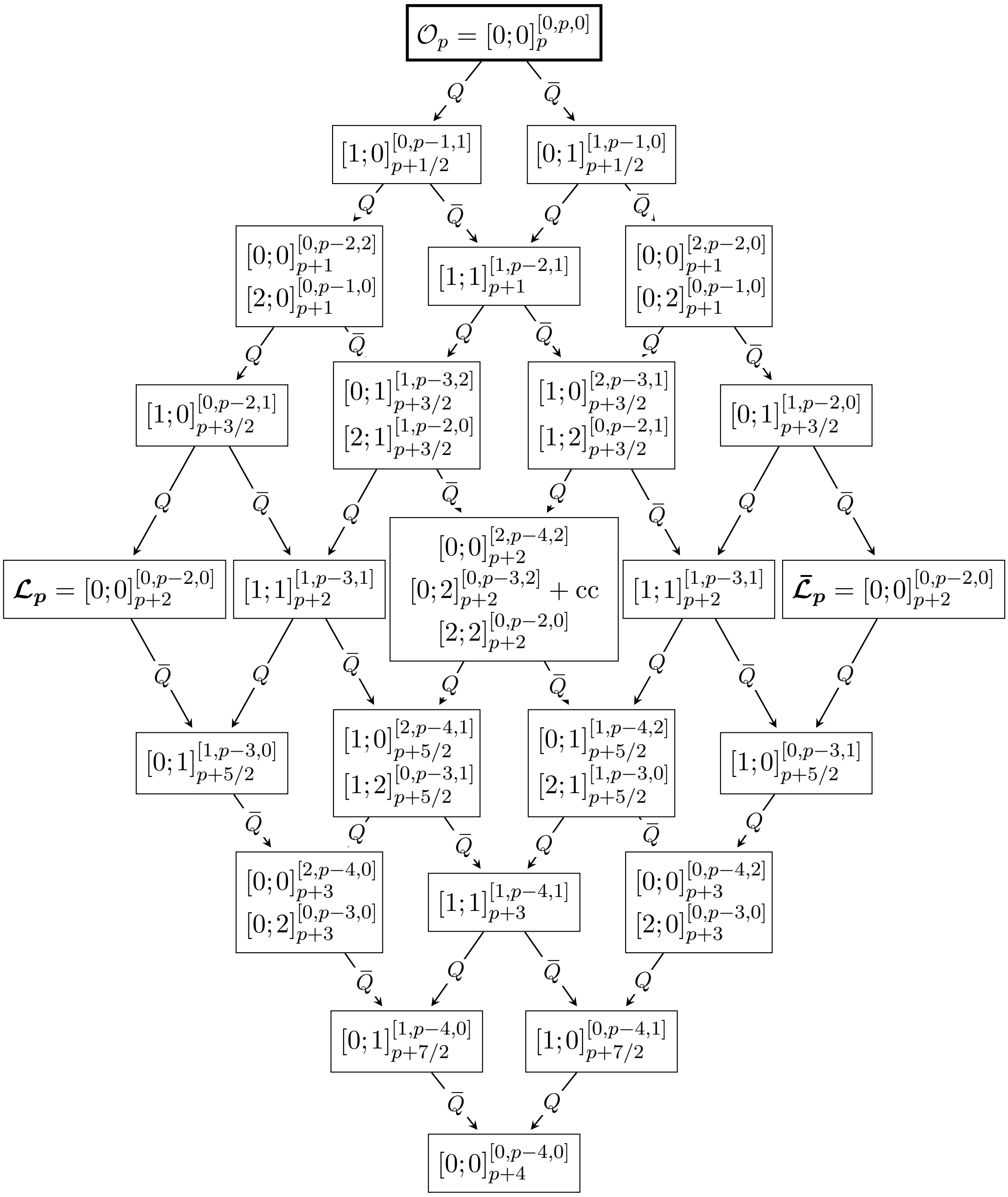
\section{Subleading-twist contact term} \label{appendix:subleadingContact}

As a consistency check, in this appendix we compute the anomalous dimensions for subleading triple-trace operators due to a single contact interaction. In this case the four-point function necessary to build our two-body interaction is
\eqna{
\langle O(P_1) O(P_2) O(P_3) O(P_4) \rangle &=D_{\Delta\Delta\Delta\Delta}\\
&\equiv \int \frac{1}{(-2P_1\cdot X)^\Delta (-2P_2\cdot X)^\Delta (-2P_3\cdot X)^\Delta (-2P_4\cdot X)^\Delta}\, ,
}[]
where $O$ is a generic scalar primary with dimension $\Delta$. For the leading twist, only the triple-trace operators corresponding to $[O^2 O]_{n=0, \ell}$ get an anomalous dimension~\cite{Fardelli:2025eun}
\eqna{
\gamma_{[O^2O]_{0,\ell}}&=\gamma_{[OO]_{0,0}} \left( 1+2(-1)^\ell \frac{\Gamma(2\Delta)\Gamma(\Delta+\ell)}{\Gamma(\Delta)\Gamma(2\Delta+\ell)} \right)\, ,
}[tripleContact]
where the double-trace anomalous dimension reads
\eqna{
\gamma_{[OO]_{n, \ell}}=\frac{\pi ^2 (n+1) (\Delta +n-1) (2 \Delta +n-3)}{ (\Delta -1)^2 (2 \Delta +2 n-3) (2 \Delta +2 n-1)}\delta_{\ell 0}.
}[]
The reason why only one triple-trace operator has a non-vanishing anomalous dimension can be intuitively understood considering the construction of triple-trace operators as double-trace of  double-trace. Since the only double-trace with an anomalous dimension is the spin-0 $O^2$ operator, the triple-trace must have this as a building block, leaving only the combination in~\eqref{tripleContact}. Similarly at subleading twist, we expect only two non-vanishing eigenstates, since the only possible building blocks are either $[OO]_{n=0, 0}$ or $[OO]_{n=1,0}$. 
Indeed we verified that the Hamiltonian corresponding to the contact term alone has only two non-vanishing eigenvalues and the corresponding eigenvectors are a linear combination of  $[[OO]_{1,0} O]_{0, \ell}$ and $[O^2 O]_{1,\ell}$. Once we have verified this, we can focus of the $2\times 2$ Hamiltonian block defined by
\eqna{
H_{ij}=\langle i| H| j\rangle \qquad \text{with} \qquad i \, , j=[[OO]_{1,0}O]_{0,\ell},\, [O^2O]_{1,\ell}\, .
}[] 
Denoting the corresponding Gram matrix as $G_{ij}=\langle i| j \rangle$, the anomalous dimensions are defined as
\eqna{
\gamma_{[OOO]_{n=1, \ell}}=\text{Eig} \left( G^{-\frac{1}{2}} H G^{-\frac{1}{2}}\right)\, .
}[]
We were able to find an analytic expression for 
\eqna{
\text{tr}\left( G^{-1}H\right)&=\frac{\pi ^2 (6 \Delta +1)}{(\Delta -1) \left(4 \Delta ^2-1\right)}-\frac{4 \pi ^2 (-1)^{\ell } \Gamma (2 \Delta -2) \Gamma (\ell +\Delta )}{\Gamma (\Delta ) \Gamma (\ell
   +2 \Delta +2)}[3 \Delta ^2 (\ell -1)\\
   &\quad\, +\Delta  (\ell^2 -2 \ell -1)-\ell  (\ell +1) ]\, ,\\
   \text{det}\left(G^{-1}H\right)&=\frac{32 \pi ^4 \Delta ^2 \Gamma (2 \Delta -2)^2 (2 \Delta +\ell +1) \Gamma (\ell +\Delta ) \Gamma (\ell
   +\Delta +1)}{ \Gamma (\Delta )^2 \Gamma (\ell +2 \Delta +2)^2}\Bigg(-3 \ell -4 \\
   &\quad -\frac{(\ell +1) \ell }{\Delta }+\frac{2 \Gamma (\Delta ) \Gamma (\Delta +1) (2 \Delta +\ell +1) \Gamma (\ell +2 \Delta +1)^2}{\Gamma (2
   \Delta +1) \Gamma (2 \Delta +2) \Gamma (\ell +\Delta ) \Gamma (\ell +\Delta +1)}\\
   &\quad +(-1)^\ell \left(\frac{\Gamma (\Delta +2) \Gamma (\ell +2 \Delta +1)}{\Gamma (2 \Delta +1) \Gamma (\ell +\Delta +1)}+\frac{(1-\Delta ) \Gamma (\Delta ) \Gamma (\ell +2 \Delta +2)}{\Gamma (2 \Delta +2) \Gamma (\ell +\Delta
   )}\right)\!\Bigg)\,.
}[]
The corresponding eigenvalues are simply given by
\eqna{
\lambda_{\pm}&=\frac{1}{2}\left(\text{tr}\left( G^{-1} H\right)\pm \sqrt{\text{tr}\left( G^{-1} H\right)^2-4\det\left( G^{-1} H\right)}\right)\, , \\
&\stackrel{\ell \gg 1}{\sim}\begin{cases} \gamma_{[OO]_{n=0,0}}\left(1+2\frac{(-1)^\ell}{\ell^\Delta}\frac{\Gamma(2\Delta-1)}{\Gamma(\Delta-1)}\right)\, ,\\
\gamma_{[OO]_{n=1,0}}\left( 1-\frac{(-1)^\ell}{\ell^\Delta}\frac{(2 \Delta +1) \Gamma (2 \Delta -1)}{\Gamma (\Delta -1)}\right)\, .
\end{cases}
}[]

\section{$10d$ symmetry in triple-trace sector} \label{appendix: 10d}

In this appendix we verify that for the triple-trace operators with twist 14 and spin 0 the quadratic Casimir of SO(10,2) does not commute with the Hamiltonian at order $1/c$:
\eqna{
\left[ H, C_{123}\right] \neq 0.
}[]

$H$ on these states is given by $\tilde{H}_0^{\rm sub}$ from (\ref{eq:Hsub triple}). Thus, we just need to construct the Casimir acting on triple-trace operators $\ket{\left[ \CL_2 \CL_2 \CL_2\right]_{1,0}}$ and $\ket{ \left[ \CL_3 \CL_3 \CL_2\right]_{0,0}}$. 
\eqna{
C_{123} = \sum_{i} C_i + \sum_{i<j} J_{\mathfrak{a}\mathfrak{b}}^{(i)} J^{\mathfrak{b}\mathfrak{a}(j)}
= \sum_{i<j} C_{ij} - \sum_{i} C_i = \sum_{i<j} C_{ij} + 72,
}[]
where we defined $C_{ij} = C_i + C_j + J_{\mathfrak{a}\mathfrak{b}}^{(i)} J^{\mathfrak{b}\mathfrak{a}(j)}$
and used that $C_i = \Delta(\Delta-d)+\ell(\ell+d-2) = -24$. Let's do it for any two-body operator $O = O_{12} + O_{13}+ O_{23}$.
Let us denote  
\begin{align}
    (P_\mu \mathcal{L}_2) (P^\mu \mathcal{L}_2) \mathcal{L}_2 &= \ket{\mu \mu 0 }_2\, , \qquad (P^2\mathcal{L}_2)\mathcal{L}_2\mathcal{L}_2=\ket{\square 00}_2
\end{align}
The normalized triple-trace spin 0 operator is then
\begin{align}
    [\mathcal{L}_2[\mathcal{L}_2\mathcal{L}_2]_{1,0}]_0=\sqrt{\frac{3}{22}}\frac{1}{16} \left( \ket{\mu \mu 0}_2-\frac{4}{3}\ket{\square 0 0}_2\right)
\end{align}
For the corresponding double trace operator instead
\begin{align}
    [\mathcal{L}_2\mathcal{L}_2]_{1,0}=\sqrt{\frac{3}{14}}\frac{1}{16} \left( \ket{\mu \mu}_2-\frac{4}{3}\ket{\square 0}_2\right)
\end{align}
For the other subleading twist operator we have in the singlet (summed over SO$(6)_R$ index $m$)
\begin{align}
    [\mathcal{L}_3^m\mathcal{L}_3^m]_{0 0}&=\frac{1}{\sqrt{12}} \ket{0 0}_3\, , \\
   [\mathcal{L}_3^m\mathcal{L}_3^m \mathcal{L}_2]_{0 0}&=\frac{1}{\sqrt{12}} \ket{0 0}_3\ket{0}_2\, ,  
\end{align}
Now let us build the diagonal components first
\eqna{
   & \langle [\mathcal{L}_2[\mathcal{L}_2\mathcal{L}_2]_{1,0}]|O|[\mathcal{L}_2[\mathcal{L}_2\mathcal{L}_2]_{1,0}]\rangle= \frac{3}{11 \cdot 2^9} \Bigg(\bra{\nu\nu0}O\ket{\mu \mu 0}-\frac{8}{3}\bra{\mu\mu 0}O\ket{\square 00}\\
    &\quad\, +\frac{16}{9}\bra{\square 00} O\ket{\square 00}\Bigg)=\frac{3}{11 \cdot 2^9}\Bigg( 4 \langle\nu | \mu \rangle \bra{\nu 0}O \ket{\mu 0}+\langle 0 | 0 \rangle \bra{\nu \nu}O \ket{\mu \mu}\\
    &\quad\, -\frac{8}{3}\cdot 2 \langle 0 | 0 \rangle \bra{\mu \mu}O \ket{\square 0}+\frac{16}{9}\left[ 4 \langle 0 | 0 \rangle \bra{\square 0}O \ket{\square 0} +\langle\square | \square \rangle \bra{0 0}O \ket{0 0} \right]\Bigg)
}[eq: diag elem]
Then 
\begin{align}
    \langle \nu | \mu \rangle =2\Delta \delta_{\mu \nu}\, , \qquad  \langle \square | \square \rangle =4 d\Delta(2+2\Delta -d)=32\Delta(\Delta-1)\,.
\end{align}
and we also want to use the fact that
\begin{align}
    O_0 \equiv \langle [\mathcal{L}_2\mathcal{L}_2]_{0,0}|O|[\mathcal{L}_2\mathcal{L}_2]_{0,0}\rangle &=\frac{1}{2}{}_2\langle 00| O| 00\rangle_2\, , \\
    \left(O_1\right)_{11} \equiv \langle [\mathcal{L}_2\mathcal{L}_2]_{1,0}|O|[\mathcal{L}_2\mathcal{L}_2]_{1,0}\rangle&=\frac{3}{7\cdot 2^9}\Bigg( \langle \nu\nu|O|\mu\mu\rangle -\frac{8}{3}\langle \mu\mu|O|\square 0\rangle+\frac{16}{9}\langle \square 0|O|\square 0\rangle \Bigg) 
\end{align}
where $[\mathcal{L}_2 \mathcal{L}_2]_{0,0}=\frac{1}{\sqrt{2}}|00\rangle_2$. We also have to consider descendants of $[\mathcal{L}_2\mathcal{L}_2]$: at level one it is only $|\mu 0\rangle$, at level two it is
\begin{align}
    |\eta\rangle=\frac{1}{8\sqrt{14}}(|\mu \mu\rangle +| \square 0 \rangle)
\end{align}
Since $|00\rangle,\, |\mu 0\rangle,\, |\eta \rangle $ belong to the same multiplet, they all have the same eigenvalue $O_0$. Moreover, at level two
\begin{align}
    1=| [\mathcal{L}_2\mathcal{L}_2]_{1,0}\rangle \langle [\mathcal{L}_2\mathcal{L}_2]_{1,0}|+|\eta \rangle \langle \eta|,
\end{align}
which implies
\eqna{
    \langle \nu \nu|O|\mu \mu \rangle&= \langle \nu \nu| \sum_{\psi=[\mathcal{L}_2\mathcal{L}_2]_{1,0}, \eta} |\psi\rangle\langle \psi|O \sum_{\psi=[\mathcal{L}_2\mathcal{L}_2]_{1,0}, \eta} |\psi\rangle\langle \psi|\mu \mu \rangle\\
    &= (O_1)_{11} \langle \nu \nu|[\mathcal{L}_2\mathcal{L}_2]_{1,0}\rangle \langle [\mathcal{L}_2\mathcal{L}_2]_{1,0}|\mu \mu\rangle +O_0 \langle \nu \nu| \eta \rangle  \langle  \eta|\mu\mu \rangle \\
    &= \left( \frac{3}{3584} (O_1)_{11}+\frac{1}{896} O_0 \right) (2\cdot 4 (2\Delta)^2)^2,
}[]
\eqna{
\langle\mu\mu|O|\square0\rangle &=(O_1)_{11}\langle\mu\mu|[\mathcal L_2\mathcal L_2]_{1,0}\rangle\langle[\mathcal L_2\mathcal L_2]_{1,0}|\square0\rangle+O_0\langle\mu\mu|\eta\rangle\langle\eta|\square0\rangle \\
 &=\Big(-\frac{1}{896}(O_1)_{11}+\frac{1}{896}O_0\Big)\big(2\cdot4(2\Delta)^2\big)\big(32\Delta(\Delta-1)\big),
}[]
\eqna{
\langle\square0|O|\square0\rangle &=(O_1)_{11}\langle\square0|[\mathcal L_2\mathcal L_2]_{1,0}\rangle\langle[\mathcal L_2\mathcal L_2]_{1,0}|\square0\rangle+O_0\langle\square0|\eta\rangle\langle\eta|\square0\rangle \\
&=\Big(\frac{1}{672}(O_1)_{11}+\frac{1}{896}O_0\Big)\big(32\Delta(\Delta-1)\big)^2.
}[]
Then (\ref{eq: diag elem}) becomes 
\eqna{
& \langle [\mathcal{L}_2[\mathcal{L}_2\mathcal{L}_2]_{1,0}]|O|[\mathcal{L}_2[\mathcal{L}_2\mathcal{L}_2]_{1,0}]\rangle = \frac{3}{11 \cdot 2^9} \Big[\,2\big(2\cdot4(2\Delta)^2\big)\,O_0+\Big(\frac{3}{3584}(O_1)_{11}+\frac{1}{896}O_0\Big) \\
&\times \big(2\cdot4(2\Delta)^2\big)^2 - \frac{16}{3}\Big(-\frac{1}{896}(O_1)_{11}+\frac{1}{896}O_0\Big)\big(2\cdot4(2\Delta)^2\big)\big(32\Delta(\Delta-1)\big)\\
&+ \frac{64}{9}\Big(\frac{1}{672}(O_1)_{11}+\frac{1}{896}O_0\Big)\big(32\Delta(\Delta-1)\big)^2+\frac{32}{9}\big(32\Delta(\Delta-1)\big)\,O_0\Big] =\frac{10\,O_0+11\,(O_1)_{11}}{7}.
}[]
For the off diagonal term 
\eqna{
    \langle [\mathcal{L}_2 [\mathcal{L}_2 \CL_2]_{1,0}]|O|[\mathcal{L}_3\mathcal{L}_3 \CL_2]_{0,0}\rangle &= \frac{1}{32\sqrt{22}}\langle 0 | 0\rangle_2\left({}_2\langle \mu \mu|O| 00\rangle_3-\frac{4\cdot 2}{3} {}_2\langle \square 0|O| 00\rangle_3 \right)\\
    &=\frac{1}{32 \sqrt{22}}(O_1)_{12} \sqrt{12}\left( {}_2\langle \mu \mu| [\mathcal{L}_2\mathcal{L}_2]_{1,0}\rangle -\frac{8}{3}{}_2\langle \square 0| [\mathcal{L}_2\mathcal{L}_2]_{1,0}\rangle \right)\\
    &=\sqrt{\frac{11}{7}}(O_1)_{12},
}[]
where $(O_1)_{12} \equiv \langle [\mathcal{L}_2 \CL_2]_{1,0}|O|[\mathcal{L}_3\mathcal{L}_3]_{0,0}\rangle,$ and in the second line we have used the fact that $\langle \eta|O| 0 0\rangle_3=0$ and
\eqna{
    \langle \mu \mu|[\mathcal{L}_2\mathcal{L}_2]_{1,0}\rangle&= \sqrt{\frac{3}{14}} \frac{1}{16} \langle \mu \mu |\nu \nu \rangle =\sqrt{\frac{3}{14}} \frac{1}{16} 2\cdot (2\Delta)^2 \delta_{\mu \nu} \delta^{\mu \nu}=16\sqrt{\frac{6}{7}}\\
        \langle \square 0|[\mathcal{L}_2\mathcal{L}_2]_{1,0}\rangle&= -\sqrt{\frac{3}{14}} \frac{1}{12} \langle \square  0 |\square 0 \rangle =-\sqrt{\frac{3}{14}} \frac{1}{12}  (32\Delta (\Delta-1))=-16\sqrt{\frac{6}{7}}
}[]
Finally, the other diagonal term is given by
\eqna{
\langle[\mathcal L_3\mathcal L_3\mathcal L_2]_{0,0}|O|[\mathcal L_3\mathcal L_3\mathcal L_2]_{0,0}\rangle &=\langle\mathcal L_2|\mathcal L_2\rangle\,\langle[\mathcal L_3\mathcal L_3]_{0,0}|O|[\mathcal L_3\mathcal L_3]_{0,0}\rangle+\frac{4}{12}\,\delta^{mn}\,\langle\mathcal L_3^m\mathcal L_2|O|\mathcal L_3^n\mathcal L_2\rangle \\
&=(O_1)_{22}+2\,O^{[0,1,0]},
}[]
where $m, n$ are SO(6) vector indices. Now we need to find $O^{[0,1,0]}$ for the 10d Casimir using (\ref{eq: casimir}, \ref{eq: casimir Q}) (no sum over $m$):
\eqna{
C^{[0,1,0]}_{12} &\equiv \bra{\CL_3^m \CL_2} C \ket{\CL_3^m \CL_2} \\
&= C^{(4,2)}_2 + C^{(6)}_2+ \bra{\CL_3^m} Q^{(1)} \ket{\CL_3^m}+\bra{\CL_2} Q^{(2)} \ket{\CL_2} + \bra{\CL_3^m \CL_2} Q_{\rm cross} \ket{\CL_3^m \CL_2}.
}
Since $\ket{\CL_3^m \CL_2}$ is a 4d primary with $\Delta = 9$, $\ell = 0$, $k = 1$, $$C^{(4,2)}_2 = \Delta(\Delta-4) + \ell (\ell+2)  = 45,$$ $$C^{(6)}_2 = k(k+4) = 5.$$ And from (\ref{eq:10dQ1}, \ref{eq:10dQ2}), we know that $$ \bra{\CL_p} Q^{(i)} \ket{\CL_p} = -24 - 2(p+2)(p-2).$$ We are left with $\bra{\CL_3^m \CL_2} Q_{\rm cross} \ket{\CL_3^m \CL_2}$. Let us split the $\mathfrak{a}=(+,-,M)$, where $M$ is now 10d with $M=(\mu, m)$ and all generators get split accordingly 
$$P_M=(P_\mu,\,p_m),\qquad K_M=(K_\mu,\,k_m),\qquad M_{MN}=(M_{\mu\nu},\,R_{mn},\,M_{\mu m}).$$
$\Phi$ is the 10d primary, so $k_m|\Phi\rangle=0$ and $M_{\mu m}|\Phi\rangle=0$, and

$$|\mathcal L_2\rangle=|\Phi\rangle,\qquad|\mathcal L_3^m\rangle=p^m|\Phi\rangle .$$
From 10d algebra 
\eqna{
K_M P_N|\Phi\rangle=2\cdot4\,\eta_{MN}|\Phi\rangle\quad\Rightarrow\quad k_n\,p_m|\mathcal L_2\rangle=8\,\delta_{nm}|\mathcal L_2\rangle .
}[]
The Casimir in these generators is
$$C=d(d-10)+\tfrac12M_{MN}M^{MN}-P_M K^M .$$
Using $D(D-10)=D(D-4)-6D$ we get
\eqna{
Q = -6D+M_{\mu m}M^{\mu m}-p_m k^m
}[]
Then splitting each generator in part acting on particle (1) + particle (2):
\eqna{
Q_{\rm cross}=2\,M^{(1)}_{\mu n}M^{(2)\mu n}-p^{(1)}_n\,k^{(2)n}-p^{(2)}_n\,k^{(1)n} .
}[]
Now acting on the state
\eqna{
Q_{\rm cross}\,|\mathcal L_3^m\rangle_1|\mathcal L_2\rangle_2=-p^{(2)}_n\,k^{(1)n}\,p^m_{(1)}|\Phi\rangle_1|\Phi\rangle_2=-8\,p^m_{(2)}|\Phi\rangle_1|\Phi\rangle_2=-8\,|\mathcal L_2\rangle_1|\mathcal L_3^m\rangle_2 ,
}[]
The double-trace state is symmetric under relabeling particles, so $|\mathcal L_3^m\mathcal L_2\rangle=\tfrac{1}{\sqrt2}\Big(|\mathcal L_3^m\rangle_1|\mathcal L_2\rangle_2+|\mathcal L_2\rangle_1|\mathcal L_3^m\rangle_2\Big)$, which implies 
\eqna{
\bra{\CL_3^m \CL_2} Q_{\rm cross} \ket{\CL_3^m \CL_2} = -8
}[]
All in all,
\eqna{
C^{[0,1,0]} = 45 + 5 - 34 - 24 -8 = -16.
}[]
And we arrive to the following 10d Casimir on triple-trace states with twist 14 and spin 0:
\eqna{
C_{123} \big|_{\tau=14, \ell=0}= \begin{pmatrix}\dfrac{10\,C_0+11\,(C_1)_{11}}{7}+72&\sqrt{\dfrac{11}{7}}\,(C_1)_{12}\\[10pt]\sqrt{\dfrac{11}{7}}\,(C_1)_{12}&(C_1)_{22}+2\,C^{[0,1,0]}+72\end{pmatrix} = \begin{pmatrix}68&-4\sqrt{22}\\-4\sqrt{22}&32\end{pmatrix}.
}[]
Here $C_0=-16$ from (\ref{eq: casimir eigenvalues}); $(C_1)_{11}=12$ and $(C_1)_{22}=-8$ from (\ref{eq: casimir diagonal}); $(C_1)_{12}=-4\sqrt{14}$ from (\ref{eq: casimir2}). And, indeed, for $\tilde{H}_0^{\rm sub}$ from (\ref{eq:Hsub triple})
\eqna{
[\tilde{H}_0^{\rm sub}, C_{123} \big|_{\tau=14, \ell=0}] = \frac{80\sqrt{22}}{c}\begin{pmatrix}0&1\\-1&0\end{pmatrix}\neq0 .
}

\bibliographystyle{JHEP}
\bibliography{refs}
\end{document}